\documentclass[10pt, aps, prd, amsmath, floats, floatfix, twocolumn, notitlepage,
superscriptaddress, nofootinbib, showpacs]{revtex4-1}
\allowdisplaybreaks
\usepackage{float}
\usepackage[utf8]{inputenc}
\usepackage[T1]{fontenc}
\usepackage{comment}
\usepackage{bm}
\usepackage{booktabs,longtable,array,multirow}
\usepackage[normalem]{ulem}
\usepackage{mathtools, amsmath, amssymb, amsfonts, mathrsfs, eucal, graphicx, tensor, csquotes, accents, commath, chngcntr, siunitx, multirow}
\usepackage[dvipsnames]{xcolor}
\usepackage[unicode]{hyperref}
\usepackage{orcidlink}
\hypersetup{colorlinks=true, citecolor=MidnightBlue,
            linkcolor=MidnightBlue, urlcolor=MidnightBlue, linktocpage=true}
\usepackage[normalem]{ulem}

\DeclareMathAlphabet{\mathpzc}{OT1}{pzc}{m}{it}

\definecolor{darkgreen}{rgb}{0.0, 0.6, 0.0}

\newcommand{\dd}{\mathrm{d}}
\newcommand{\xs}{x_*}
\newcommand{\ts}{t_*}
\newcommand{\rs}{r_*}
\newcommand{\thetas}{\theta_*}
\newcommand{\phis}{\phi_*}
\newcommand{\gs}{g_*}

\newcommand{\Ord}{\mathcal{O}}

\newcommand{\ep}{\epsilon}

\newcommand{\BITS}{Birla Institute of Technology and Science Pilani, Rajasthan, 333031, India}

\newcommand{\JHU}{William H. Miller III Department of Physics and Astronomy, Johns Hopkins University, 3400 North Charles Street, Baltimore, Maryland, 21218, USA}

\newcommand{\ICTS}{International Centre for Theoretical Sciences, Tata Institute of Fundamental Research, Bangalore 560089, India}

\labelformat{equation}{Eq.~(#1)} 
\labelformat{figure}{Fig.~#1} 
\labelformat{subfigure}{Fig.~\thefigure#1} 
\labelformat{table}{Table~#1} 

\begin{document}

\title{Robust Time-Domain Extraction of Quasinormal Modes and Tails in Nonseparable Perturbation Problems}

\author{Ankur Renduchintala \orcidlink{0009-0000-2305-2151}}
\email{rankur03.research@gmail.com}
\affiliation{\ICTS}
\affiliation{\BITS}

\author{Rajes Ghosh\orcidlink{0000-0002-1264-938X}}
\email{rghosh13@jh.edu}
\affiliation{\JHU}
\affiliation{\ICTS}

\author{Sajal Mukherjee}
\email{
sajal.mukherjee@pilani.bits-pilani.ac.in}
\affiliation{\BITS}

\author{Prayush Kumar~\orcidlink{0000-0001-5523-4603}}
\email{prayush@icts.res.in}
\affiliation{\ICTS}

\date{\today}

\begin{abstract}
Quasinormal modes (QNMs) of rotating black holes beyond general relativity are typically computed perturbatively in deviations from Kerr. Although the full perturbation equations around those backgrounds are generally nonseparable, expanding around Kerr yields separable equations that can be treated using frequency-domain methods. Time-domain evolutions, by contrast, require neither separability nor small deviations from Kerr. However, their extracted QNMs have so far been validated against frequency-domain results, which are unavailable whenever the perturbative treatment fails. We present a robust framework that overcomes this limitation. It combines a fourth-order-accurate (2+1)-dimensional evolution scheme, formulated directly in terms of a general stationary, axisymmetric, and asymptotically flat metric, with matrix-pencil spectral extraction and a suite of internal diagnostics. These include scree plots, modal energy fractions, and stability tests under variations of the fitting window and the number of modes. Together, they identify the number of QNMs supported by the signal, determine their frequencies, and provide calibrated uncertainty estimates without requiring external reference spectra. We validate the framework against Kerr QNMs and apply it to scalar perturbations of two nonseparable quadrupolar deformations of Schwarzschild and Kerr black holes, extending far beyond the linear regime. In this regime, the QNM shifts depart substantially from linear predictions and admixtures of modes emerge. Beyond the fundamental modes, we extract the first overtone, characterize late-time power-law tails, and show that the double-spiral structure associated with the transition from ringdown to the late-time tail, recently observed in binary-merger simulations, arises kinematically from the superposition of a single dominant QNM and a power-law tail. Finally, the extraction method and its diagnostics are not restricted to black-hole perturbations and can be applied to generic ringdown signals, including numerical-relativity waveforms.
\end{abstract}

\maketitle

\section{Introduction} 
\label{sec:introduction}
Black holes (BHs) provide one of the most remarkable laboratories for exploring strong-field regimes of gravity and testing fundamental aspects of gravitational physics. These opportunities have been markedly enhanced by the observation of gravitational waves (GWs) from merging BHs and their remnants~\cite{LIGOScientific:2016aoc, LIGOScientific:2016vlm, LIGOScientific:2020ibl, KAGRA:2021vkt}, which has opened a new era of precision tests of General Relativity (GR)~\cite{LIGOScientific:2016lio, LIGOScientific:2021sio, LIGOScientific:2026qni, LIGOScientific:2026oim}. In particular, the late-time ringdown signal offers a direct probe of the characteristic vibrational modes of the remnant~\cite{Regge:1957td, Vishveshwara:1970zz, Zerilli:1970se, Teukolsky:1973ha, Detweiler.1980, Berti:2025hly}. These damped oscillatory modes, known as quasi-normal modes (QNMs), are determined entirely by the properties of the underlying spacetime and encode key parameters of the remnant BH, such as its mass and spin~\cite{Cardoso:2019rvt, Maggio:2021ans, Isi:2021iql, Cotesta:2022pci}. Consequently, an accurate understanding of QNMs is essential not only for interpreting current GW observations but also for developing robust tests of GR and identifying signatures of potential beyond-GR physics~\cite{Isi:2019aib, Franchini:2023eda, Pacilio:2023mvk, Destounis:2023ruj, Baibhav:2023clw, Ghosh:2024het, Franchini:2025csk, Maenaut:2024oci, Crescimbeni:2024sam}.

In GR, scalar, vector, and gravitational perturbations of both Schwarzschild and Kerr BHs admit separable frequency-domain formulations, in which the perturbation equations decompose into radial and angular sectors~\cite{Regge:1957td, Edelstein:1970sk, Zerilli:1970se, Brill:1972xj, Teukolsky:1972my, Teukolsky:1973ha, Press:1973zz, Teukolsky:1974yv}. This separability endows the problem with a remarkably tractable mathematical structure and underlies the success of standard techniques, such as Leaver's method, for computing QNM spectra~\cite{Leaver:1985ax, Leaver:1990zz, Nollert:1993zz}. In generic beyond-GR theories, however, this structure is typically lost: the frequency-domain perturbation equations need not decouple into purely radial and angular equations, rendering the computation of QNMs substantially more challenging. A widely adopted approach in the literature is therefore to study these deviations perturbatively, treating the beyond-GR coupling parameters as small and retaining only the leading, typically linear, corrections. This perturbative framework has proven particularly effective for investigating QNMs across a broad range of modified-gravity theories, both in theory-specific studies~\cite{Cardoso:2009pk, Molina:2010fb, Blazquez-Salcedo:2016enn, Blazquez-Salcedo:2017txk, Blazquez-Salcedo:2020rhf, Blazquez-Salcedo:2020caw, Cano:2020cao, Cano:2021myl, Pierini:2021jxd, Wagle:2021tam, Srivastava:2021imr, Franchini:2021bpt, Hui:2021cpm, Pierini:2022eim, Li:2022pcy, Hussain:2022ins, Cano:2023tmv} and in theory-agnostic approaches aimed at characterizing generic departures from the GR spectrum~\cite{Franciolini:2018uyq, Cardoso:2019mqo, McManus:2019ulj, Kimura:2020mrh, Chen:2022ynz, Volkel:2022aca, Franchini:2022axs, Ghosh:2023etd, Lestingi:2026peq}.

A promising alternative is to work directly in the time domain~\cite{Krivan:1997hc, Pazos-Avalos:2004uyd, Doneva:2020nbb, Konoplya:2022pbc, Pedrotti:2024znu, Thomopoulos:2025nuf, Yang:2025hqk, DeSimone:2026mkz, Silva:2026jih, DeSimone:2026waz}. Exploiting stationarity and axisymmetry of the prescribed rotating background, the perturbation problem can be formulated as a $(2+1)$-dimensional wave equation, which can in turn be recast as a system of two coupled first-order evolution equations that are first order in time. This formulation is nonperturbative in the deviation from GR and does not rely on radial-angular separability. It therefore provides a powerful framework for studying the response of a BH to external perturbations even when the corresponding frequency-domain equations are nonseparable. Once the time-domain response has been computed, (dominant) QNMs can be extracted from the ringdown signal with standard techniques such as Prony's method~\cite{Prony1795, Berti:2007dg}. Moreover, the time-domain formulation gives access to the full response to a prescribed initial perturbation: the prompt response, the excitation of the quasinormal ringdown, and its eventual transition to the late-time tail~\cite{Krivan:1997hc, Pazos-Avalos:2004uyd, Doneva:2020nbb, Konoplya:2022pbc, Pedrotti:2024znu, Thomopoulos:2025nuf, Yang:2025hqk, DeSimone:2026mkz, Silva:2026jih, DeSimone:2026waz}. The $(2+1)$-dimensional approach has a long history for Kerr BHs, where it was developed to evolve the Teukolsky equation~\cite{Krivan:1997hc, Pazos-Avalos:2004uyd}. It has since been used to study numerous problems, including the spin-induced scalarization instability of Kerr BHs in scalar-Gauss-Bonnet gravity~\cite{Doneva:2020nbb} and, more recently, to compute scalar QNMs of rotating BHs beyond Kerr~\cite{Pedrotti:2024znu, DeSimone:2026mkz, DeSimone:2026waz}.

Despite its utility, such time-domain-extraction has some practical limitations. The extracted spectrum can depend sensitively on the choice of time window, on the number of modes included in the fit, and on numerical noise or contamination from the prompt response and the late-time tail. Determining how many QNMs a given signal genuinely supports is therefore nontrivial, and an inadequate fitting ansatz can yield poorly estimated, biased, or even spurious frequencies and damping times. Consequently, most applications of Prony's method to QNM extraction rely on an independent and more robust frequency-domain calculation to validate the modes identified in the time-domain signal (see Ref.~\cite{DeSimone:2026waz} for a recent example). Such reference calculations are effective where they exist. For genuinely nonseparable problems, however, frequency-domain techniques typically do not apply, and time-domain extraction has so far lacked an independent way to validate the modes it returns.

In this work, we address these limitations by extending time-domain QNM extraction, with a particular focus on scalar perturbations, to a broader class of BH spacetimes. Our approach advances existing methods in four key respects:
\begin{enumerate}
\item \emph{Generality of the background:} We formulate the framework for a general stationary, axisymmetric, and asymptotically flat (not necessarily circular) spacetime $g_{\mu\nu}(r,\theta)$, without assuming separability of the perturbation equations or small deviations from Kerr.

\item \emph{A fully specified, convergent discretization:} We employ a consistent fourth-order-accurate finite-difference stencil for all spatial derivatives. The rotation axis is treated using exact parity conditions, preserving fourth-order accuracy up to the poles. Near-horizon coefficients are continued with their exact asymptotic form (avoiding floating-point cancellation), while the radial boundaries are placed outside the domain of dependence of the extracted signal. This ensures that the computed waveform is free from boundary contamination, allowing its numerical accuracy to be assessed systematically through convergence tests.

\item \emph{Reference-independent spectral extraction:} We complement the matrix-pencil (Prony-type) method with a set of diagnostics designed to characterize the time-domain response and assess the internal consistency of the extracted spectrum. Scree plots of the singular values of the signal’s Hankel matrix provide an estimate of the number of distinct QNM components supported by the waveform. An energy-fraction diagnostic further quantifies the relative contribution of each extracted mode to the overall response. Combined with the stability of the extracted frequencies under variations in the fitting window and the number of modes, these diagnostics provide independent measures of spectral reliability and enable uncertainty estimates without requiring an external frequency-domain reference.

\item \emph{Nonperturbative applications to nonseparable backgrounds:} After validating the full numerical pipeline against Leaver’s method for Schwarzschild and Kerr BHs, we apply it to genuinely nonseparable perturbation problems, including backgrounds with finite, nonperturbative deviations from Kerr. These applications extend beyond the reach of existing perturbative frequency-domain approaches and address precisely the regime in which independent frequency-domain benchmarks are generally unavailable.
\end{enumerate}

In particular, we compute the scalar QNMs of the Schwarzschild- and Kerr-quadrupole metrics of Ref.~\cite{Ghosh:2023etd}, two nonseparable deformations of Schwarzschild and Kerr BHs, nonperturbatively in the dimensionless quadrupolar deformation parameter: up to $|\ep|=20$ for the former and $|\ep|=10$ for the latter, at most about half of the range allowed by the Lorentzian signature. Before doing so, we validate the full pipeline on 50 Kerr evolutions ($a/M=0$--$0.9$, $\ell=2$, all $m$), where it reproduces Leaver's values with relative errors of $10^{-6}$--$10^{-4}$, and we confirm at small deformations the linear-in-$\ep$ results of Ref.~\cite{Ghosh:2023etd}. At large deformations, the shifts depart strongly from the linear extrapolation; for rapidly rotating backgrounds, the damping rate even turns over as a function of $\ep$. The nonseparability also shows up directly in the signal, as admixed modes of neighboring $\ell$ families that only the convergence criterion of our extraction detects. Since the time-domain approach gives access to the full response, we further use the same evolutions to (i) extract the first overtone; (ii) measure the late-time tails, including the mode-coupling exponents in Kerr and in the deformed backgrounds, and test the Schwarzschild and Kerr results against the theoretical predictions~\cite{Price:1971fb,Gundlach:1993tp,Hod:1999rx,Burko:2010zj,Zenginoglu:2012us}; and (iii) study the ringdown-to-tail transition in phase space. For the latter, we show that the double-spiral structure recently identified in numerical-relativity (NR) waveforms~\cite{Rao:2026aps} is a kinematic consequence of a single damped oscillation superposed on a power-law tail, and that it persists for nonseparable, non-Kerr backgrounds.

The rest of the paper is organized as follows. In Sec.~\ref{sec:methodology}, we present the $(2+1)$-dimensional evolution scheme for a general stationary, axisymmetric background (Sec.~\ref{sec:21scheme}) and the matrix-pencil extraction with its reference-free diagnostics (Sec.~\ref{sec:extraction_details}). In Sec.~\ref{sec:res_qnm}, we validate the pipeline against Leaver's method for Kerr (Sec.~\ref{sec:res_convergence}), apply it to the Schwarzschild- and Kerr-quadrupole metrics (Sec.~\ref{sec:res_qmetric}), and extract the first overtone (Sec.~\ref{sec:res_overtone}). We then study the late-time tails (Sec.~\ref{sec:res_tails}) and the ringdown-to-tail transition in phase space (Sec.~\ref{sec:res_spirals}). We summarize our results and discuss possible extensions in Sec.~\ref{sec:discussion}. The appendices collect the inverse metric for a general coordinate map (Appendix-\ref{app:a}), the estimate of the initial pulse width (Appendix-\ref{app:b}), details of the matrix-pencil method (Appendix-\ref{app:c}), the eikonal (light-ring) estimate used for comparison (Appendix-\ref{app:d}), and analytical derivation of the ringdown-to-tail phase spirals (Appendix-\ref{app:e}).

\emph{Conventions:} We set $G=c=1$ and adopt the mostly-positive metric signature.

\section{Methodology} 
\label{sec:methodology}
In this section, we describe the two key ingredients of our framework in detail: the $(2+1)$-dimensional time-domain evolution of linear perturbations on a general stationary and axisymmetric background, and the extraction of QNM frequencies from the resulting waveforms. For illustration and simplicity, we focus on massless test scalar fields. The discretization, regularity and boundary conditions, and extraction described below carry over to any linear second-order hyperbolic system on such a background, including gravitational perturbation.
\subsection{(2+1)-scheme: Mathematical formulation} \label{sec:21scheme}
\emph{(i) The metric:}~Consider a general stationary and axisymmetric spacetime described by the metric $g_{\mu \nu}$, whose components depend on $\{r,\theta\}$ alone in a suitable set of Boyer-Lindquist (BL) type coordinates $x^\mu = \{t,r,\theta,\phi\}$:
\begin{equation} \label{eq:metric}
    g_{\mu \nu}(r, \theta) =
    \begin{pmatrix}
        g_{t t} &g_{r t} &g_{t \theta} &g_{t \phi} \\
        g_{r t} &g_{r r} &g_{r \theta} &g_{r \phi} \\
        g_{t \theta} &g_{r \theta} &g_{\theta \theta} &g_{\phi \theta} \\
        g_{t \phi} &g_{r \phi} &g_{\phi \theta} &g_{\phi \phi}
    \end{pmatrix}.
\end{equation}
By construction, it admits two Killing vectors $k \equiv \partial_t$ and $\eta \equiv \partial_\phi$. In general, such a spacetime need not be circular, i.e., the Frobenius integrability conditions $k \wedge \eta \wedge \dd k =0$ and $k \wedge \eta \wedge \dd\eta =0$ may not hold trivially~\cite{Wald:1984rg}. In the Killing-adapted BL coordinates, this implies that the metric may not be invariant under $\mathcal{R}:\, (t,\phi) \to (-t,-\phi)$. 

Interestingly, in vacuum GR, circularity is automatically enforced via the Einstein field equations~\cite{Kundt:1966zz, Carter:1973rla, Wald:1984rg, frolov1998black}. However, we aim to maintain maximal generality without imposing any specific field equations and thus, will not impose circularity a priori. Furthermore, we do not generally assume that the metric is a perturbative deformation of Kerr, thereby encompassing a broader class of geometries. However, we shall assume asymptotic flatness for simplicity.

The metric in \ref{eq:metric} may exhibit coordinate singularities. In particular, we are interested in spacetimes describing BHs with an outermost horizon at $r=r_+$, where certain metric components, such as $g_{rr}$, may diverge in the aforementioned BL coordinates $x^\mu$. To ensure the numerical framework remains well-behaved and stable throughout the computational grid (which will be discussed later), it is therefore useful to transform the metric to a new coordinate system $x^\mu \to \xs^\mu$. For the special case of the Kerr metric, one may choose $\xs^\mu=\{t,\rs,\theta,\phis\}$, where $\rs$ and $\phis$ are the familiar tortoise coordinates defined by
\begin{align} \label{eq:kerr_tortoise}
    {\rm Kerr}:\quad \dd\rs = \frac{r^2 + a^2}{\Delta} \dd r,\quad \dd\phis = \dd\phi + \frac{a}{\Delta} \dd r,
\end{align}
with $\Delta=r^2-2Mr+a^2$, where $M$ and $a$ denote the mass and spin parameters of the Kerr BH, respectively. In general, one may consider coordinate transformations of the form\footnote{The coordinate transformations introduced in~\ref{eq:gen_tortoise} are provided for illustrative purposes only. The $(2+1)$-scheme and the subsequent QNM extraction procedure are fully general and can accommodate any smooth, invertible coordinate transformation that preserves both Killing vectors.}:
\begin{equation} \label{eq:gen_tortoise}
    \begin{aligned} 
        &t \to \ts=t+F_t(r,\theta),\quad r \to \rs=\rs(r,\theta),\\ &\theta \to \thetas=\theta,\quad \phi \to \phis=\phi+F_\phi(r,\theta),
    \end{aligned}
\end{equation}
for some functions $F_t$, $r_*$ and $F_\phi$ of $(r,\theta)$ alone, which preserve the forms of both Killing vectors, i.e., $k \equiv \partial_t = \partial_{t_*}$ and $\eta \equiv \partial_\phi = \partial_{\phi_*}$. The gauge choice $\theta_*=\theta$ is made for algebraic simplicity (not a strict requirement): it keeps the rotation axis at $\theta_*=\{0,\pi\}$ for all $r_*$, so that the angular domain and the regularity conditions at the poles are the standard ones. It leads to additional simplicity if the metric $g_{\mu \nu}$ possesses any $\theta$-symmetry, such as the equatorial $\mathbb Z_2$-symmetry under $\theta \to \pi - \theta$, which is often present.

The components of the transformed inverse metric $\gs^{\mu\nu}$ are given in Appendix~\ref{app:a}. The map in \ref{eq:gen_tortoise} must satisfy two conditions. First, $\rs{}_{,r}\neq0$, so that it is invertible on every line of constant $\theta$ (Appendix-\ref{app:a}). Second, the hypersurfaces of constant $\ts$ must be spacelike, $-\gs^{\ts\ts}>0$ for all $r>r_+$, so that the field equation below can be solved for $\partial_{\ts}^2\Psi$ and evolved in $\ts$. For simplicity, we assume that the outermost horizon is regular Killing horizon located at a constant value of the radial coordinate, $r=r_+$. Note that if the horizon instead lies at $r=r_H(\theta)$, the stationary and axisymmetric change of radial coordinate
\begin{equation} \label{eq:rho_map}
    r \to \rho = r - r_H(\theta) + r_+
\end{equation}
places it at $\rho=r_+$ while preserving both Killing vectors and the form of \ref{eq:metric}, at the price of a generically nonzero $g_{\rho\theta}$. Thus, in what follows, $r$ denotes such a horizon-adapted radial coordinate. The function $r_H(\theta)$ is fixed by requiring that the surface $r=r_H(\theta)$ be null, $g^{rr}-2r_H'\,g^{r\theta}+(r_H')^2g^{\theta\theta}=0$, and must be smooth on the axis, $r_H'(0)=r_H'(\pi)=0$. In the adapted coordinate, the horizon conditions read
\begin{equation} \label{eq:horizon_cond}
    g^{rr}(r_+,\theta)=g^{r\theta}(r_+,\theta)=0 \qquad \text{for all } \theta .
\end{equation}
The first condition states that the surface $r=r_+$ is null. The second holds automatically for a Killing horizon, whose null generator $g^{\mu r}\partial_\mu\propto\partial_t+\Omega_H\partial_\phi$ has no $\theta$ component; here $\Omega_H$ is the angular velocity of the horizon. We then choose $\rs$ to diverge logarithmically at the horizon and grow as $r$ asymptotically,
\begin{equation} \label{eq:rstar_horizon}
    \rs{}_{,r} \simeq \frac{1}{2\kappa\,(r-r_+)} \;\; (r\to r_+), \qquad \rs{}_{,r} \to 1 \;\; (r\to\infty),
\end{equation}
where $\kappa$ is the surface gravity, which is constant over a Killing horizon with a bifurcation surface~\cite{Racz:1992wye}. The first condition maps the horizon to $\rs\to-\infty$ for all $\theta$, which is never reached by the computational grid defined later. Moreover, the near-horizon region, where the field oscillates as $e^{\pm I\omega \rs}$, will be resolved uniformly on the grid in $\rs$. The second condition makes $\rs$ the asymptotically flat radial coordinate (up to a logarithm), so that radiation propagates with unit speed in $\rs$ at large distances, as assumed in \ref{eq:sommerfeld} and \ref{eq:causal}. 

Also, because the horizon itself will never be a part of the computational grid defined later, horizon-penetrating choices of $F_t$ and $F_\phi$ are not strictly required. For Kerr, for instance, $F_\phi=0$ [i.e., $\phis=\phi$ unlike \ref{eq:kerr_tortoise}] is equally admissible, and the QNM frequencies do not depend on this choice.

\emph{(ii) Perturbation equation:}~On the transformed background $\gs^{\mu \nu}$, we study the evolution of a massless scalar field $\Psi(x_*^\mu)$ governed by the Klein-Gordon (KG) equation
\begin{equation} \label{eq:KG}
    \gs^{\mu \nu} \nabla^*_\mu \nabla^*_\nu \Psi \equiv \frac{1}{\sqrt{-\gs}}\, \partial_{x^\mu_*} \left[\sqrt{-\gs}\, \gs^{\mu \nu}\, \partial_{x^\nu_*} \Psi \right]= 0 .
\end{equation}
The axisymmetry of the background suggests decomposing the $\phis$-dependence of the field into azimuthal harmonics labeled by the integer $m$:
\begin{equation} \label{eq:psi_m}
    \Psi(\ts, \rs, \thetas, \phis) = \sum_{m = -\infty}^\infty \Phi_m(\ts, \rs, \thetas)\, e^{I\, m\, \phis}.
\end{equation}
To avoid confusion with the discrete index $i$ introduced later, we denote the imaginary unit by $I$. Since $\partial_{\ts}$ and $\partial_{\phis}$ are Killing vectors, the coefficients of \ref{eq:KG} are independent of $\ts$ and $\phis$, and different $m$ modes decouple. Substituting \ref{eq:psi_m} into \ref{eq:KG} gives for each $m$:
\begin{equation} \label{eq:KG_m}
\begin{aligned}
    &\gs^{\ts\ts}\partial_{\ts}^2\Phi_m + 2\gs^{\ts a}\partial_{\ts}\partial_a\Phi_m + \gs^{ab}\partial_a\partial_b\Phi_m \\
    &\; + b^{\ts}\partial_{\ts}\Phi_m + b^a\partial_a\Phi_m - m^2\gs^{\phis\phis}\,\Phi_m\\
    &\; + I\, m\left(2\gs^{\ts\phis}\partial_{\ts} + 2\gs^{a\phis}\partial_a + b^{\phis}\right)\Phi_m = 0,
\end{aligned}
\end{equation}
where the indices $a,b\in\{\rs,\thetas\}$ are summed over and
\begin{equation} \label{eq:b_def}
\begin{aligned}
    b^\mu &\equiv \frac{1}{\sqrt{-\gs}}\,\partial_a\!\left(\sqrt{-\gs}\,\gs^{a\mu}\right) = \partial_a \gs^{a\mu} + \gs^{a\mu} L_a,\\
    L_a &\equiv \partial_a \ln \sqrt{-\gs}.
\end{aligned}
\end{equation}
Each azimuthal mode can therefore be evolved independently, as a problem in the time $\ts$ and the two spatial coordinates $\{\rs,\thetas\}$, hence the name \emph{$(2+1)$-scheme}. If the background is equatorially symmetric, the even and odd parts of $\Phi_m$ under $\theta\to\pi-\theta$ also decouple.

\emph{(iii) Method of lines:}~Introducing $\Pi_m \equiv \partial_{\ts} \Phi_m$, \ref{eq:KG_m} becomes the first-order system
\begin{equation} \label{eq:sch_eval}
\begin{aligned}
    \partial_{\ts} \Phi_m &= \Pi_m, \\
    \partial_{\ts} \Pi_m &= \sum_{k=1}^{9} C_k(\xs^a)\, D_k[\Phi_m,\Pi_m] \equiv \mathcal{L}_m[\Phi, \Pi],
\end{aligned}
\end{equation}
where the nine field derivatives $D_k$ and their coefficients $C_k$ are listed in \ref{tab:evol}. The coefficients follow from \ref{eq:KG_m} upon dividing by $-\gs^{\ts\ts}>0$. For Kerr in the coordinates of \ref{eq:kerr_tortoise}, $C_6=C_8=C_9=0$. These terms are generally nonzero for non-circular metrics and for $\theta$-dependent maps $\rs(r,\theta)$ or $F_t(r,\theta)$, so we retain all nine.
\begin{table}[ht]
    \centering
    \setlength{\tabcolsep}{12pt}
    \begin{tabular}{ccc}
    \toprule
    $k$ & $D_k$ & $C_k\times(-\gs^{\ts \ts})$\\
    \midrule
    1 & $\Phi_m$ & $I\, m\,b^{\phis}-m^2\,\gs^{\phis \phis}$\\
    2 & $\partial_{\rs}\Phi_m$ & $b^{\rs}+2\,I\, m\,\gs^{\rs\phis}$\\
    3 & $\partial_{\thetas}\Phi_m$ & $b^{\thetas}+2\,I\, m\,\gs^{\thetas\phis}$\\
    4 & $\partial^2_{\rs}\Phi_m$ & $\gs^{\rs\rs}$\\
    5 & $\partial^2_{\thetas}\Phi_m$ & $\gs^{\thetas\thetas}$\\
    6 & $\partial_{\rs}\partial_{\thetas}\Phi_m$ & $2\, \gs^{\rs\thetas}$\\
    7 & $\Pi_m$ & $b^{\ts}+2\, I\, m\,\gs^{\ts \phis}$\\
    8 & $\partial_{\rs}\Pi_m$ & $2\, \gs^{\ts \rs}$\\
    9 & $\partial_{\thetas}\Pi_m$ & $2\, \gs^{\ts \thetas}$\\
    \bottomrule
    \end{tabular}
    \caption{Field derivatives $D_k$ and coefficients $C_k$ (multiplied by $-\gs^{\ts \ts}$, which is strictly positive in the domain of interest) entering the right-hand side of \ref{eq:sch_eval}, with $b^\mu$ and $L_a$ defined in \ref{eq:b_def}.
    }
    \label{tab:evol}
\end{table}

The first-order form of \ref{eq:sch_eval} is well suited to numerical evolution by the \emph{method of lines} (MOL): the spatial derivatives are discretized while the time $\ts$ is kept continuous. We use an $(N_r +1) \times (N_\theta+1)$ grid,
\begin{equation} \label{eq:grid}
\begin{aligned}
    &\rs^i = \rs^{\rm in}+i\, \delta \rs, \qquad\;\; \thetas^j = j\, \delta\thetas, \\
    &\delta\rs = \frac{\rs^{\rm out}-\rs^{\rm in}}{N_r},\qquad \delta\thetas=\frac{\pi}{N_\theta},
\end{aligned}
\end{equation}
with $i \in \{0,1,\ldots, N_r\}$ and $j \in \{0,1, \ldots, N_\theta\}$, so that both poles are grid points. We write $f_{i,j}\equiv f(\rs^i,\thetas^j)$ for any grid function. All spatial derivatives are approximated with fourth-order central differences (five-point stencils),
\begin{equation}
\begin{aligned}
    \partial_{\rs}^{n_1}\partial_{\thetas}^{n_2}f\Big|_{i,j}
    = &\frac{1}{(\delta r_*)^{n_1}(\delta\theta_*)^{n_2}}
      \sum_{p,q=-2}^{2} w^{(n_1)}_{p} w^{(n_2)}_{q} f_{i+p,j+q} \\
      &+ \Ord\!\left(\delta\rs^4,\delta\thetas^4\right),
\end{aligned}
    \label{eq:fd4}
\end{equation}
with $n_1,n_2\in\{0,1,2\}$ and the fourth-order weights
\begin{equation} \label{eq:fd4_weights}
    \begin{aligned}
    &w^{(0)}_{p}=\delta_{p0},\,\,
    w^{(1)}_{p}=\frac{c_p}{12},\,\,
    w^{(2)}_{p}=\frac{d_p}{12},\,\,
    c_{0}=0,\,\, c_{\pm1}=\pm 8,\\
    &c_{\pm2}=\mp 1,\,\,
    d_{0}=-30,\,\,d_{\pm1}=16,\,\, d_{\pm2}=-1 .
    \end{aligned}
\end{equation}
The single formula in \ref{eq:fd4} covers all five spatial derivatives in \ref{tab:evol}: $(n_1,n_2)=(1,0),(0,1),(2,0),(0,2)$, and $(1,1)$. The one-dimensional stencils are the standard five-point central differences~\cite{Fornberg1988}, with leading truncation errors $-h^4 f^{(5)}/30$ for the first derivative and $-h^4 f^{(6)}/90$ for the second, where $h$ is the grid spacing. Away from the edges of the grid, \ref{eq:fd4} uses two neighbors in each direction. The points closest to the poles and to the radial boundaries are treated in (v) and (vi) below.

As a result of this discretization, \ref{eq:sch_eval} reduces to a system of ordinary differential equations (ODEs) for the grid values,
\begin{equation} \label{eq:semi_discrete}
     \frac{\dd}{\dd \ts}
    \begin{pmatrix}
    \Phi_m^{i,j}\\
    \Pi_m^{i,j}
    \end{pmatrix}
    =
    \begin{pmatrix}
    \Pi_m^{i,j}\\
    \mathcal{L}_m^{i,j}[\Phi, \Pi]
    \end{pmatrix},
\end{equation}
where $\mathcal{L}_m^{i,j}$ is the right-hand side of \ref{eq:sch_eval} evaluated with \ref{eq:fd4} at the grid point $(i,j)$. This system is integrated in time as described in (vii), starting from the initial data of (viii).

\emph{(iv) Coefficients on the grid and the near-horizon region:}~The coefficients $C_k$ depend only on the grid point, so we compute them once, before the evolution. At each $\thetas^j$, we invert $\rs(r,\thetas^j)$ to obtain $r^{i,j}$, either by bisection when $\rs$ is known in closed form or by numerically integrating $\rs{}_{,r}$. We then evaluate $\gs^{\mu\nu}$, its first derivatives, and $L_a$ at $(r^{i,j},\thetas^j)$ and assemble $C_k^{i,j}$ according to \ref{tab:evol}. Any $D_k$ whose coefficient vanishes on the whole grid is dropped from the evolution.

Near the non-extremal horizon, $C_k$'s remain finite by the choice of $x^\mu_*$. In fact, via the near-horizon Taylor expansion, they approach their horizon values $C_k^{H}(\theta)$ exponentially in $\rs$, $C_k-C_k^H\propto r-r_+ \propto e^{2\kappa\rs}$ by \ref{eq:rstar_horizon}. In floating-point arithmetic, however, the near-horizon region requires care. We evaluate the $C_k$ coefficients directly only for $r\geq r_c\equiv r_+(1+\epsilon_c)$, with a small ``clamp'' $\epsilon_c=10^{-8}$. For $\rs<\rs^c\equiv\rs(r_c)$, we continue them using their exact asymptotic form,
\begin{equation} \label{eq:clamp}
\begin{aligned}
    C_k(\rs,\thetas) = \;&C_k^H(\thetas) \\
    &+ \left[C_k(\rs^c,\thetas)-C_k^H(\thetas)\right] e^{2\kappa(\rs-\rs^c)},
\end{aligned}
\end{equation}
where $C_k^H = 2C_k(r_c)-C_k\big(r_+(1+2\epsilon_c)\big)$ is the linear extrapolation (also known as the first-order Richardson extrapolation) in $(r-r_+)$ to the horizon. The coefficients are then accurate to $\sim\epsilon_c$, continuous at $\rs^c$, and decay to their horizon values at the correct rate. Freezing them at $C_k(\rs^c)$ instead would leave a spurious constant error of order $\epsilon_c$ throughout $\rs<\rs^c$.

\emph{(v) Regularity at the poles:}~At the poles, various terms in \ref{eq:sch_eval} may encounter coordinate singularities, and the evolution must instead be closed with the conditions that make $\Psi$ smooth on the rotation axis. These follow from a simple geometric observation. The points $(\thetas,\phis)$ and $(-\thetas,\phis+\pi)$ coincide, so a smooth field satisfies $\Phi_m(-\thetas)\,e^{I m (\phis+\pi)} = \Phi_m(\thetas)\,e^{I m\phis}$, and similarly about $\thetas=\pi$:
\begin{equation} \label{eq:parity}
\begin{aligned}
    \Phi_m(-\thetas) &= (-1)^m\,\Phi_m(\thetas), \\
    \Phi_m(\pi+\thetas) &= (-1)^m\,\Phi_m(\pi-\thetas).
\end{aligned}
\end{equation}
The same relations hold for $\Pi_m$. Here we have assumed that the axis is regular (no conical singularity) and that $F_\phi$, $F_t$, and $\rs$ are smooth functions on the axis. Two consequences follow:
\begin{itemize}
\item \emph{Pole values.} For $m\neq0$, $\Phi_m$ vanishes on the axis (regularity at poles), so we impose $\Phi_m=\Pi_m=0$ at $j=0$ and $j=N_\theta$. For $m=0$, $\Phi_0$ is even and therefore satisfies the Neumann condition $\partial_\theta\Phi_0=0$. We impose it with the fourth-order one-sided derivative $\partial_\theta f|_0\simeq(-25f_0+48f_1-36f_2+16f_3-3f_4)/(12\,\delta\thetas)$, which gives
\begin{equation} \label{eq:neumann}
    \Phi_{i,0} = \frac{48\Phi_{i,1}-36\Phi_{i,2}+16\Phi_{i,3}-3\Phi_{i,4}}{25},
\end{equation}
with the mirror-image expression at $j=N_\theta$ and identical conditions for $\Pi_0$.

\item \emph{Ghost points.} At $j=1$ and $j=N_\theta-1$, the five-point stencils in \ref{eq:fd4} require one value beyond the pole. \ref{eq:parity} supplies it exactly, for $f\in\{\Phi_m,\Pi_m\}$:
\begin{equation} \label{eq:ghosts}
    f_{i,-1} = (-1)^m f_{i,1}, \quad f_{i,N_\theta+1} = (-1)^m f_{i,N_\theta-1},
\end{equation}
These ghost values are used in all $\theta$-derivatives. Since \ref{eq:ghosts} is exact for smooth solutions, the angular stencils remain fourth-order accurate up to the poles, and no one-sided angular stencils are needed.
\end{itemize}

\emph{(vi) Radial boundaries and the causal domain:}~The radial coordinate has infinite range and must be truncated to $\rs\in[\rs^{\rm in},\rs^{\rm out}]$, with $-\infty<\rs^{\rm in}$ and $\rs^{\rm out}<\infty$. Near both ends, the solution consists of radiation leaving the domain: ingoing waves $\Phi_m\simeq f(\ts+\rs)$ near the horizon, and outgoing waves $\Phi_m\simeq f(\ts-\rs)$ at large $\rs$. We impose the corresponding first-order Sommerfeld conditions,
\begin{equation} \label{eq:sommerfeld}
    \left(\partial_{\ts}-\partial_{\rs}\right)\Phi_m\big|_{\rs^{\rm in}}=0, \qquad \left(\partial_{\ts}+\partial_{\rs}\right)\Phi_m\big|_{\rs^{\rm out}}=0,
\end{equation}
discretized with Mur's scheme~\cite{Mur1981}, which centers both derivatives at the midpoint between the last two grid points and the two time levels $\nu$ and $\nu+1$:
\begin{equation} \label{eq:mur}
\begin{aligned}
    \Phi_{0,j}^{\nu+1} &= \Phi_{1,j}^{\nu} - \mu\left(\Phi_{1,j}^{\nu+1}-\Phi_{0,j}^{\nu}\right),\\
    \Phi_{N_r,j}^{\nu+1} &= \Phi_{N_r-1,j}^{\nu} - \mu\left(\Phi_{N_r-1,j}^{\nu+1}-\Phi_{N_r,j}^{\nu}\right),
\end{aligned}
\end{equation}
where $\mu\equiv(\delta\rs-\delta\ts)/(\delta\rs+\delta\ts)$ and the superscript $\nu$ labels the time level $\ts=\nu\,\delta\ts$. The boundary values of $\Pi_m$ follow from \ref{eq:sommerfeld} with a second-order one-sided radial derivative,
\begin{equation} \label{eq:mur_pi}
\begin{aligned}
    \Pi_{0,j} &= \frac{-3\Phi_{0,j}+4\Phi_{1,j}-\Phi_{2,j}}{2\,\delta\rs}, \\
    \Pi_{N_r,j} &= \frac{-3\Phi_{N_r,j}+4\Phi_{N_r-1,j}-\Phi_{N_r-2,j}}{2\,\delta\rs}.
\end{aligned}
\end{equation}
On the two rows adjacent to the boundaries, $i=1$ and $i=N_r-1$, the five-point radial stencils do not fit. There, the radial weights in \ref{eq:fd4} are replaced by their second-order counterparts, $(w^{(1)}_{-1},w^{(1)}_0,w^{(1)}_{1})=(-\tfrac12,0,\tfrac12)$ and $(w^{(2)}_{-1},w^{(2)}_0,w^{(2)}_{1})=(1,-2,1)$, while the angular weights are unchanged.

The conditions in \ref{eq:sommerfeld} are only approximate. They neglect the backscattering of waves off the curvature potential at large $\rs$, as well as phase factors such as $e^{-Im\Omega_H\ts}$ in the near-horizon behavior of rotating backgrounds, where $\Omega_H$ is the angular velocity of the horizon. Moreover, both \ref{eq:mur} and the edge stencils are of lower order than the interior scheme. Rather than refining the boundary treatment, we place the boundaries outside the domain of dependence of the waveform. Let the initial pulse be centered at $\rs^0$, the waveform be recorded at $\rs^{\rm p}$ [see (ix)] up to $\ts=T$, and let $v_{\max}$ be the largest radial characteristic speed on the grid [see (vii)]. A disturbance reflected spuriously at the outer boundary reaches the probe no earlier than $\ts\simeq(2\rs^{\rm out}-\rs^0-\rs^{\rm p})/v_{\max}$, and similarly for the inner boundary. Choosing
\begin{equation} \label{eq:causal}
\begin{aligned}
    \rs^{\rm out} &\geq \tfrac12\left(v_{\max}T+\rs^0+\rs^{\rm p}\right)+\Delta_r, \\
    \rs^{\rm in} &\leq \tfrac12\left(\rs^0+\rs^{\rm p}-v_{\max}T\right)-\Delta_r,
\end{aligned}
\end{equation}
with a margin $\Delta_r$ larger than the half-width of the initial pulse, guarantees that neither the boundary conditions nor the second-order edge rows can influence the recorded signal for $\ts\leq T$. For example, $T=330M$, $\rs^0=15M$, $\rs^{\rm p}=200M$, $v_{\max}=1$, and $\Delta_r=30M$ give $\rs\in[-87.5M,\,302.5M]$, which we round outward to $[-88M,\,303M]$. The price is that the domain grows linearly with $T$, so the cost grows as $T^2$. This is modest for ringdown studies; for very long evolutions, hyperboloidal compactification~\cite{Zenginoglu2008} removes the outer boundary altogether.

\emph{(vii) Time integration and stability:}~We integrate \ref{eq:semi_discrete} with the classical fourth-order Runge-Kutta (RK4) method, with a fixed time step $\delta\ts$. The right-hand side is evaluated only at the interior points $1\leq i\leq N_r-1$, $1\leq j\leq N_\theta-1$. After each full step, the pole values are reset by the conditions of (v) and the radial boundary values by \ref{eq:mur} and \ref{eq:mur_pi}. The time step is limited by the Courant-Friedrichs-Lewy (CFL) condition~\cite{Courant1928}. The characteristic speeds follow from the principal part of \ref{eq:KG_m}. For each spatial direction $a\in\{\rs,\thetas\}$, they are the roots of
\begin{equation} \label{eq:char_speeds}
    \gs^{\ts\ts}\,v^2 - 2\,\gs^{\ts a}\,v + \gs^{aa} = 0 \qquad (\text{no sum over } a).
\end{equation}
Denoting by $v^a$ the larger root in magnitude at each grid point, we choose
\begin{equation} \label{eq:cfl}
    \delta\ts \leq C_{\rm CFL}\,\min_{i,j}\left[\left(\frac{v^{\rs}}{\delta\rs}\right)^2 + \left(\frac{v^{\thetas}}{\delta\thetas}\right)^2\right]^{-1/2},
\end{equation}
with a safety factor $C_{\rm CFL}<1$. We use $C_{\rm CFL}=0.5$, which leaves a comfortable margin, and round $\delta\ts$ down to a power of two so that all sample times are exactly representable. For Schwarzschild, $v^{\rs}=1$ and $v^{\thetas}=\sqrt{1-2M/r}/r\leq1/(3\sqrt3M)$, with the maximum attained at the light ring. With $\delta\rs=M/4$ and $N_\theta=24$, this gives $\delta\ts=M/16$.

\emph{(viii) Initial pulse:}~We initialize the field as a Gaussian pulse in $\rs$ with a prescribed angular profile,
\begin{equation} \label{eq:initial_data}
\begin{aligned}
    \Phi_m(0,\xs^a) &= Y_{\ell m}(\thetas)\, e^{-(\rs-\rs^0)^2/(2\sigma^2)}, \\
    \Pi_m(0,\xs^a) &= \partial_{\rs}\Phi_m(0,\xs^a),
\end{aligned}
\end{equation}
where $Y_{\ell m}(\thetas)\equiv Y_{\ell m}(\thetas,0)$ is the polar part of the spherical harmonic. This profile satisfies \ref{eq:parity} and the pole conditions of (v) automatically. The choice $\Pi_m=\partial_{\rs}\Phi_m$ makes the pulse purely ingoing, $\Phi_m=f(\ts+\rs)$, wherever the background is approximately flat. The pulse then scatters off the potential barrier and excites the ringdown with no separate outgoing copy of the initial data. By contrast, a time-symmetric choice $\Pi_m(0)=0$ splits the pulse into equal ingoing and outgoing halves. 

The pulse width $\sigma$ controls the frequency content of the pulse, which extends up to $\omega \sim 1/\sigma$. The ringdown is excited most efficiently, relative to the prompt response, when this content overlaps the fundamental QNM frequency, which for separable problems is set by the height of the effective potential barrier, $\Re(\omega_0) \approx \sqrt{V_{\rm max}}$~\cite{Albuquerque2026}. In the absence of a radial potential, we estimate the barrier from the angular part of the operator acting on the initial $Y_{\ell m}$ profile, $V_{\rm max} \approx 
\max_r\,\, \ell(\ell+1)\, C_5(r, \pi/2)$, and set $\sigma = 1/\sqrt{V_{\rm max}}$. See Appendix-\ref{app:b} for more details. The extracted frequencies do not depend on this choice; only the mode amplitudes do. 

For a nonseparable background, $Y_{\ell m}$ is not an angular eigenfunction\footnote{In this case $\ell$ is no longer preserved by the evolution, unlike $m$, which is fixed by the Killing symmetry $\partial_{\phis}$. We label a QNM of the nonseparable problem by the indices $(\ell,m,n)$ of the Kerr (or Schwarzschild) mode to which it connects continuously as the deviation from Kerr is switched off. Equivalently, $\ell$ identifies the dominant spherical-harmonic component of the mode's angular profile. The $Y_{\ell m}$ profile of the initial data and of the projection in \ref{eq:projection} serves only to excite and select predominantly this family; it affects the mode amplitudes, not the frequencies.}. The initial data therefore excite predominantly the $(\ell,m)$ mode family, together with weaker contributions from other $\ell' \neq \ell$ with the same $m$. Different $m$ are never mixed due to spacetime axisymmetry.

\emph{(ix) Waveform extraction:}~At every output time, we record the full angular profile $\Phi_m(\ts,\rs^{\rm p},\thetas^j)$ at the probe radius $\rs^{\rm p}$. A distant probe separates the ringdown cleanly from the prompt response. From the extracted profile, we define the waveform as the projection
\begin{equation} \label{eq:projection}
    \Phi_{\ell m}(\ts) = 2\pi\int_0^\pi \Phi_m(\ts,\rs^{\rm p},\thetas)\, Y_{\ell m}(\thetas)\,\sin\thetas\,\dd\thetas,
\end{equation}
evaluated with Simpson's rule on the $\thetas$ grid, with $Y_{\ell m}$ normalized such that $\int|Y_{\ell m}|^2\,\dd\Omega=1$. The QNM frequencies are properties of the background and do not depend on how the waveform is defined. The projection, however, maximizes the amplitude of the targeted $(\ell,m)$ family and, unlike recording $\Phi_m$ at a single angle $\thetas=\theta_{\rm p}$, cannot miss a mode because $\theta_{\rm p}$ happens to lie on a node of its angular profile. For instance, $Y_{2,\pm1}$ vanishes at $\thetas=\pi/2$, so an equatorial probe records no $\ell=2$, $|m|=1$ signal.

\emph{(x) Summary of the algorithm:}~For a given stationary, axisymmetric, and asymptotically flat BH metric, the (2+1)-scheme can be performed as follows.
\begin{enumerate}
\item Specify $g_{\mu\nu}(r,\theta)$, the horizon radius $r_+$, and the coordinate map in \ref{eq:gen_tortoise}, with $\rs$ satisfying \ref{eq:rstar_horizon}. Check that $-\gs^{\ts\ts}>0$ and $\rs{}_{,r}\neq0$ for $r>r_+$.
\item Choose $(\ell,m)$, $\rs^0$, $\sigma$, $\rs^{\rm p}$, and $T$, and set the radial domain from \ref{eq:causal}, the resolution $(\delta\rs,N_\theta)$, and $\delta\ts$ from \ref{eq:cfl}.
\item Compute $C_k^{i,j}$ on the grid, using \ref{eq:clamp} below $\rs^c$.
\item Set the initial data from \ref{eq:initial_data}.
\item Advance \ref{eq:semi_discrete} with RK4, using \ref{eq:fd4} in the interior, the ghost values of \ref{eq:ghosts} next to the poles, the pole conditions of (v), and \ref{eq:mur} and \ref{eq:mur_pi} at the radial boundaries.
\item Record $\Phi_m$ at $\rs^{\rm p}$ and project with \ref{eq:projection}.
\item Extract the QNMs as described in Sec.~\ref{sec:extraction_details}. Repeat with a refined grid (e.g., $\delta\rs\to\delta\rs/2$ and $N_\theta\to4 N_\theta/3$) to estimate the discretization error.
\end{enumerate}

\begin{table}[t]
    \centering
    \small
    \setlength{\tabcolsep}{4pt}
    \begin{tabular}{lc}
    \toprule
    Quantity & Value \\
    \midrule
    Radial resolution, $\delta\rs$ & $M/4$\\
    Angular grid, $N_\theta$ & $24$\\
    Finite differences & 4th order, \ref{eq:fd4}\\
    Time step, $\delta\ts$ & $M/16$ ($C_{\rm CFL}=0.5$)\\
    Pulse centre, $\rs^0$ & $15M$\\
    Pulse width, $\sigma$ & $1/\sqrt{V_{\max}}$ (App.~\ref{app:b})\\
    Probe radius, $\rs^{\rm p}$ & $200M$\\
    Evolution time, $T$ & $330M$\\
    Radial domain ($\Delta_r=30M$) & $[-88M,\,303M]$\\
    Waveform & $Y_{\ell m}$ projection, \ref{eq:projection}\\
    Sampling interval, $\Delta \ts=K\,\delta\ts$ & $M/4$ ($K=4$)\\
    Window start, $t_0$ & $220M,\,221M,\ldots,289M$\\
    Window end, $t_{\rm end}$ & $318M$\\
    Number of modes, $P$ & $4,6,\ldots,12$\\
    Plateau length, $W$ & $8$\\
    Tolerance, $\varepsilon_{\rm tol}$ & $2\times10^{-5}$\\
    \bottomrule
    \end{tabular}
    \caption{Default simulation and extraction parameters.}
    \label{tab:setup}
\end{table}

\begin{figure*}[t]
    \centering
    \includegraphics[width=0.8\textwidth]{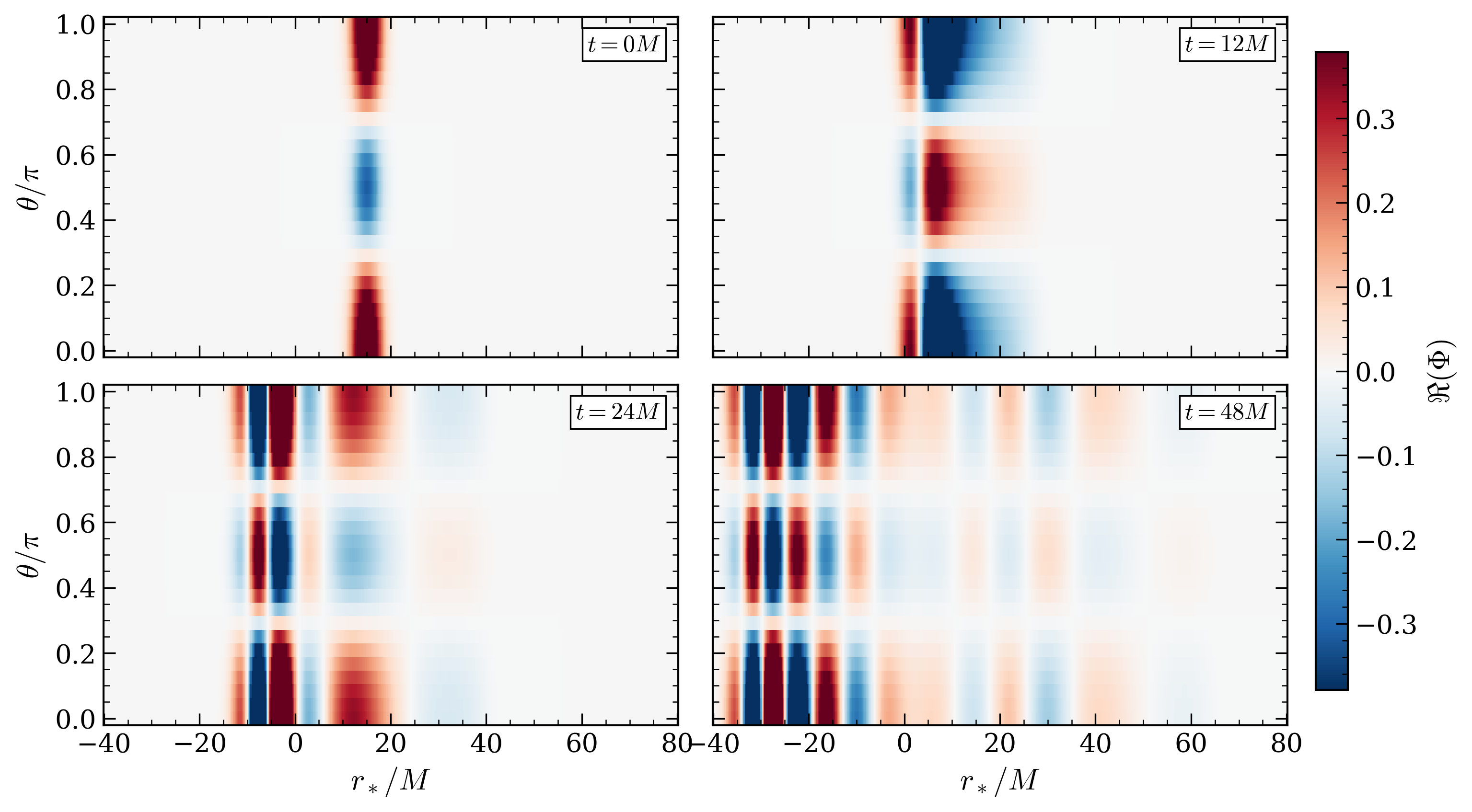}
    \caption{Evolution of the field $\Phi_0(t,\rs,\theta)$ on the $(\rs,\theta)$ grid for Schwarzschild, $\ell=2$, $m=0$, at $t=0$, $12$, $24$, and $48M$ (only $-40M\le\rs\le80M$ of the computational domain is shown). At $t=0$ the initial data of \ref{eq:initial_data} form an ingoing Gaussian pulse centred at $\rs^0=15M$ with the angular profile of $Y_{20}$: positive near the poles, negative near the equator. By $t=12M$ the pulse has reached the potential barrier near $\rs\approx1.5M$; part of it continues towards the horizon ($\rs\to-\infty$), and part is scattered outwards. At later times the barrier region rings at the QNM frequency and emits damped wave trains both inwards and outwards; the outgoing train is what the probe at $\rs^{\rm p}=200M$ records as the ringdown of \ref{fig:waveformplot}. Because the background is spherically symmetric, the angular nodes stay at $\cos^2\theta=1/3$ ($\theta/\pi\approx0.30$ and $0.70$) at all times. In a nonseparable background they would not, since other $\ell$-modes are excited. The color scale is saturated at $60\%$ of the initial maximum, so that the weaker scattered signal is visible.}
    \label{fig:snapshots}
\end{figure*}
\subsection{Simulation setup and QNM extraction} \label{sec:extraction_details}
\begin{figure}[t]
    \centering
    \includegraphics[width=\columnwidth]{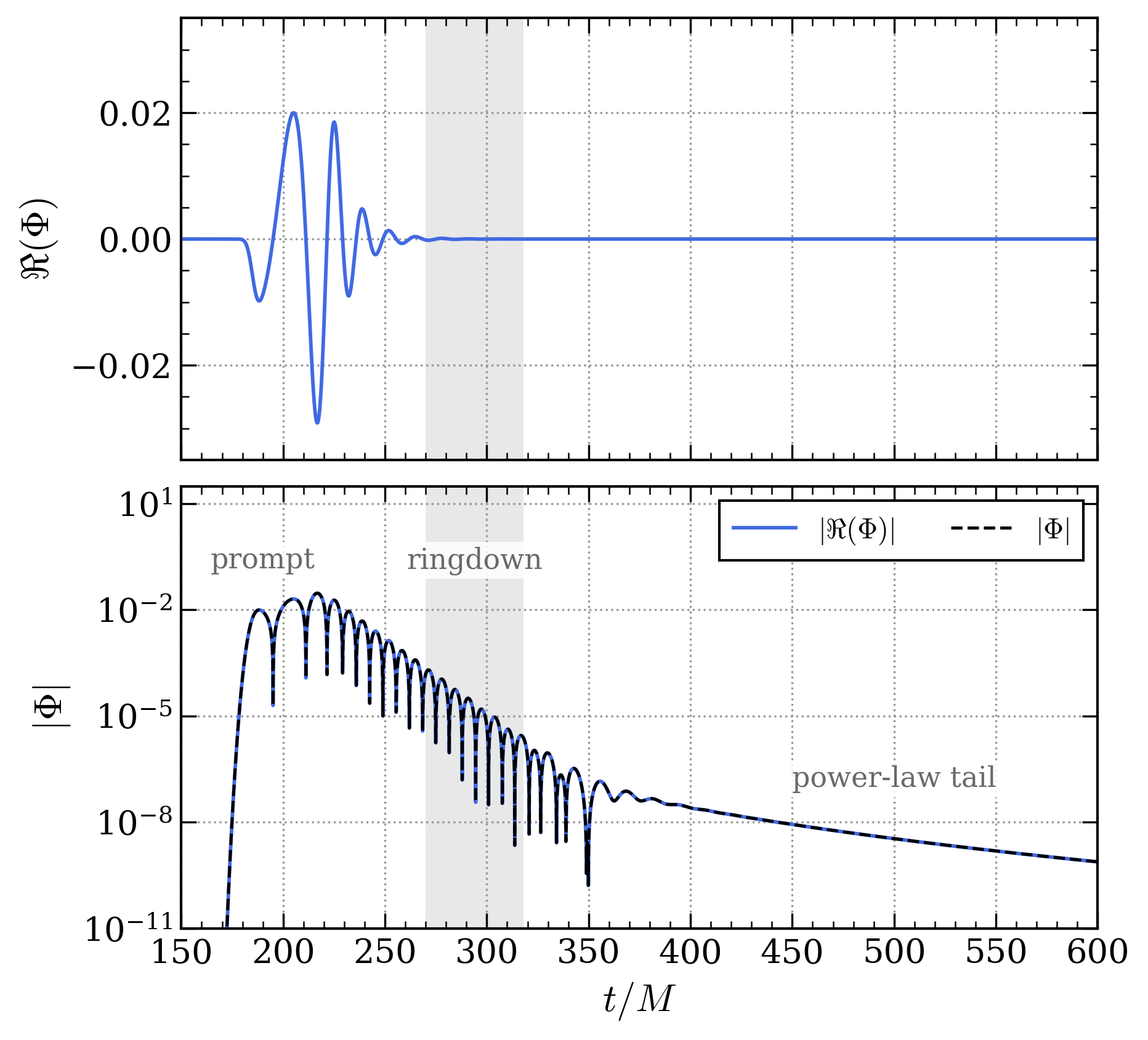}
    \caption{Waveform $\Phi_{20}(\ts=t)$ at $\rs^{\rm p}=200M$ for Schwarzschild, $\ell=2$, $m=0$, on linear (top) and logarithmic (bottom) scales. The prompt response is followed by the quasinormal ringing and the power-law tail. The shaded band marks the QNM extraction window.}
    \label{fig:waveformplot}
\end{figure}

\emph{(i) Simulation setup:}~Unless stated otherwise, all runs use the parameters of \ref{tab:setup}. The ingoing pulse, centred at $\rs^0=15M$, reaches the potential barrier ($\rs\approx1.5M$ for the $\ell=2$ scalar perturbation of Schwarzschild), where part of it is transmitted towards the horizon and part is scattered outwards. The scattered signal then travels out to the probe at $\rs^{\rm p}=200M$, see \ref{fig:snapshots}. A typical waveform (see, for example, \ref{fig:waveformplot}) has three stages: a prompt response, which follows the shape of the initial pulse; the quasinormal ringing, an exponentially damped oscillation that dominates for several tens of oscillation periods; and the late-time power-law tail. The ringdown spans more than five orders of magnitude in amplitude before the tail takes over. The QNMs are extracted from this ringdown window, $\ts\in[t_0,t_{\rm end}]$, with $t_0\geq220M$ and $t_{\rm end}=318M$. The window ends well before the tail becomes comparable to the ringdown at the probe radius, and within the causally clean interval $\ts\le T$ [see (vi) of Sec.~\ref{sec:21scheme}].

\emph{(ii) The ringdown model:}~After the prompt response has passed the probe, the field there is dominated by the poles (QNMs) of the Green's function. Each contributes a damped sinusoid $e^{-I\omega_k\ts}$, with $\Im(\omega_k)<0$ for a stable BH. We sample the waveform at $N$ equally spaced times\footnote{We denote $t_{*0} \equiv t_0$ to simplify notations. We also abuse notations and use $n$ to label both overtones and samples. But they never appear together in the same equation and the context separates them easily.},
\begin{equation} \label{eq:samples}
    s_n \equiv \Phi_{\ell m}(t_{0}+n\,\Delta t_*), \qquad n=0,1,\ldots,N-1,
\end{equation}
and model it as a superposition of $P$ damped sinusoids,
\begin{equation} \label{eq:waveformAnsatz}
    s_n = \sum_{k=1}^{P} A_k\, z_k^{\,n} + \epsilon_n, \qquad z_k\equiv e^{-I\omega_k\Delta t_*},
\end{equation}
where $A_k$ are complex amplitudes and $\epsilon_n$ is a ``noise'' term, which includes numerical truncation and round-off errors, residual prompt response, and the slowly varying tail. Note, in practice $P$ is even, because generic initial data excite each mode together with its mirror partner with $\Re(\omega)<0$. 

The simulation output, at intervals $\delta\ts=M/16$, is downsampled by a factor $K$ to $\Delta \ts=K\,\delta\ts$. Two conditions fix $\Delta \ts$. It must resolve the oscillations: the logarithm in \ref{eq:omega_from_z} below is single-valued only if $|\Re(\omega_k)|\,\Delta \ts<\pi$. It must also not be so small that the $z_k$ crowd together near $1$, which makes them hard to separate (Appendix~\ref{app:c}). 
The choice $\Delta \ts=M/4$ ($K=4$) satisfies both comfortably.

\emph{(iii) Hankel matrices and their rank:}~The key property of a damped sinusoid is that shifting it by one sample multiplies it by a constant, $z_k^{n+1}=z_k\,z_k^n$. A sum of $P$ such terms therefore obeys a linear recurrence of order $P$: every sample is a fixed linear combination of the $P$ preceding ones. This is Prony's observation~\cite{Prony1795}. To exploit it without choosing the recurrence by hand, we arrange the samples in the $N_1\times N_2$ Hankel matrices
\begin{equation} \label{eq:hankel}
\begin{aligned}
    &(\mathbf{H}_0)_{ij}=s_{i+j},\qquad (\mathbf{H}_1)_{ij}=s_{i+j+1},\\
    &0\leq i<N_1,\qquad 0\leq j<N_2,
\end{aligned}
\end{equation}
with $N_2=\lfloor N/2\rfloor$ and $N_1=N-N_2$. Each column of $\mathbf{H}_0$ is a copy of the signal delayed by one more sample, and $\mathbf{H}_1$ is $\mathbf{H}_0$ advanced by one sample. In the ``no-noise'' ($\epsilon_n=0$) case, substituting \ref{eq:waveformAnsatz} gives the factorization
\begin{equation} \label{eq:vandermonde_fact}
    \mathbf{H}_0 = \mathbf{Z}_L\,\mathbf{A}\,\mathbf{Z}_R^{T},\qquad
    \mathbf{H}_1 = \mathbf{Z}_L\,\mathbf{A}\,\mathbf{\Lambda}\,\mathbf{Z}_R^{T},
\end{equation}
where $(\mathbf{Z}_L)_{ik}=z_k^{\,i}$ and $(\mathbf{Z}_R)_{jk}=z_k^{\,j}$ are Vandermonde matrices of sizes $N_1\times P$ and $N_2\times P$, $\mathbf{A}={\rm diag}(A_1,\ldots,A_P)$, and $\mathbf{\Lambda}={\rm diag}(z_1,\ldots,z_P)$ is the one-step evolution operator. For distinct $z_k$ and $N_{1,2}\geq P$, both Vandermonde matrices have full column rank, so $\mathbf{H}_0$ has rank exactly $P$, however large the matrix. \emph{The rank of the Hankel matrix counts the number of independent damped sinusoids in the signal.}

\emph{(iv) Singular value decomposition and the scree plot:}~To measure this rank in the presence of $\epsilon_n$, we use the singular value decomposition (SVD),
\begin{equation} \label{eq:svd}
    \mathbf{H}_0 = \mathbf{U}\,\mathbf{\Sigma}\,\mathbf{V}^\dagger, \qquad \mathbf{\Sigma}={\rm diag}(\varsigma_1\geq\varsigma_2\geq\cdots\geq0),
\end{equation}
where $\mathbf{U}$ and $\mathbf{V}$ have orthonormal columns, and $\varsigma_j$'s are the singular values. The SVD splits the matrix into rank-one pieces, $\mathbf{H}_0=\sum_j\varsigma_j\,\mathbf{u}_j\mathbf{v}_j^\dagger$, ordered by size. These pieces are mutually orthogonal in the Frobenius inner product, so their squared norms add: $\sum_j\varsigma_j^2=\|\mathbf{H}_0\|_F^2$. Since all entries on the $n$-th anti-diagonal of $\mathbf{H}_0$ equal $s_n$, $\|\mathbf{H}_0\|_F^2=\sum_n\mathcal{M}_n|s_n|^2$, where $\mathcal{M}_n$ is the length of that anti-diagonal, i.e., the number of times $s_n$ appears in the matrix. Hence, $\varsigma_j^2$ is the share of this weighted signal energy carried by the $j$-th SVD component. These components are not individual QNMs: damped sinusoids are not mutually orthogonal, and each singular vector is in general a combination of them. The energy of each QNM is instead measured by the energy fractions of (vi).

For a signal that is exactly a sum of $P$ damped sinusoids, $\varsigma_{j>P}=0$. With noise, the trailing singular values instead settle on a floor set by the size of $\epsilon_n$ (Appendix~\ref{app:c}). Truncating the SVD after $P$ terms gives the closest rank-$P$ matrix to $\mathbf{H}_0$ (the Eckart-Young theorem~\cite{eckart1936}). This truncation removes, in the least-squares sense, everything that cannot be described by $P$ damped sinusoids.

\begin{figure}[t]
    \centering
    \includegraphics[width=\columnwidth]{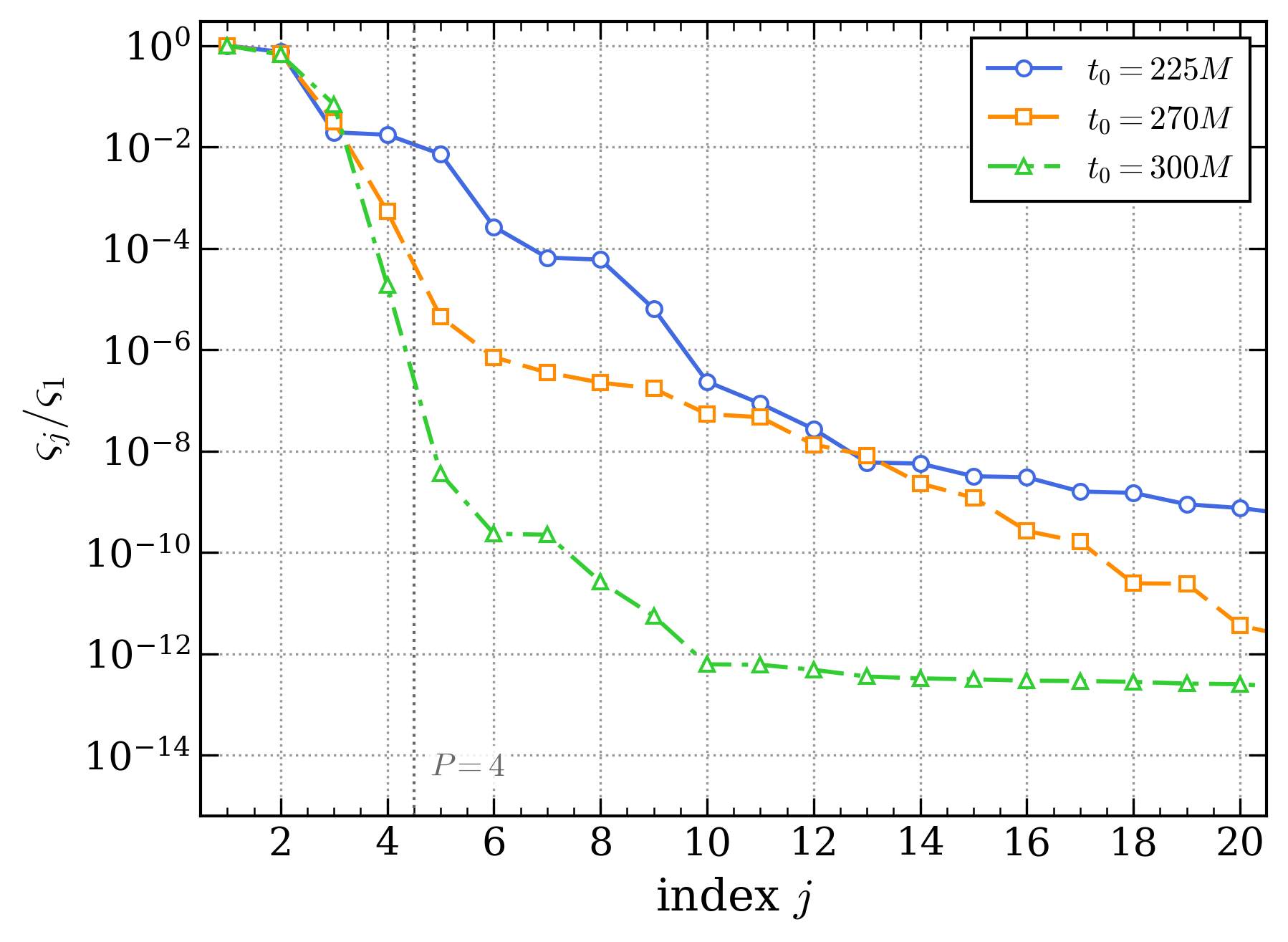}
    \caption{Scree plot for Schwarzschild, $\ell=2$, $m=0$: normalized singular values $\varsigma_j/\varsigma_1$ of $\mathbf{H}_0$ for the ringdown window of \ref{fig:waveformplot}. The dotted vertical line at $j=4.5$ separates the $P=4$ retained singular values ($j \le 4$) from the discarded ones ($j>4$). The paired values reflect QNMs and their mirror modes; the flat floor is set by numerical noise.}
    \label{fig:screeplot}
\end{figure}

The \emph{scree plot}, $\varsigma_j/\varsigma_1$ on a logarithmic scale against $j$ (see, for example, \ref{fig:screeplot}), makes this visible. The leading singular values fall off steeply, one pair per QNM, and then flatten onto the noise floor. The number of singular values above the floor is the number of modes the signal supports, and fixes a first estimate of $P$. For the Schwarzschild $\ell=2$, $m=0$ waveform of \ref{fig:waveformplot}, with the window starting at $t_0=270M$, $\varsigma_j/\varsigma_1=1,\ 0.70,\ 3.2\times10^{-2},\ 5.3\times10^{-4}$, followed by a cliff to $\lesssim5\times10^{-6}$. There are two dominant values of comparable size (the fundamental mode and its mirror), two weaker values, and the noise floor. At this late start the two weaker components are purely damped ($\Re\,\omega\approx0$) and absorb the slowly varying tail. At earlier starts they instead model the first overtone and the prompt response together. Either way, the fundamental mode is unaffected, which is why $P=4$ suffices here.

\emph{(v) The matrix pencil:}~Given $P$, the frequencies follow from the \emph{matrix pencil} $\mathbf{H}_1-\lambda\mathbf{H}_0$. By \ref{eq:vandermonde_fact},
\begin{equation} \label{eq:pencil}
    \mathbf{H}_1-\lambda\,\mathbf{H}_0 = \mathbf{Z}_L\,\mathbf{A}\,\big(\mathbf{\Lambda}-\lambda\, {\bf 1}\big)\,\mathbf{Z}_R^{T},
\end{equation}
whose rank drops from $P$ to $P-1$ precisely when $\lambda=z_k$: the one-step shift $\mathbf{H}_0\to\mathbf{H}_1$ acts on the $k$-th mode as multiplication by $z_k$. Restricting the pencil to the $P$-dimensional dominant subspace found by the SVD turns this into an ordinary $P\times P$ eigenvalue problem (Appendix~\ref{app:c}):
\begin{equation} \label{eq:reduced_pencil}
    \hat{\mathbf{Z}} \equiv \mathbf{\Sigma}_P^{-1}\,\mathbf{U}_P^\dagger\,\mathbf{H}_1\,\mathbf{V}_P, \qquad {\rm eig}\big(\hat{\mathbf{Z}}\big)=\{z_1,\ldots,z_P\},
\end{equation}
where $\mathbf{U}_P$, $\mathbf{V}_P$, and $\mathbf{\Sigma}_P$ keep the first $P$ singular vectors and values. Inverting $z_k=e^{-I\omega_k\Delta \ts}$ gives the complex frequencies,
\begin{equation} \label{eq:omega_from_z}
    \omega_k = \frac{I}{\Delta \ts}\,\ln z_k\implies
    \Re(\omega_k)=-\frac{\arg z_k}{\Delta \ts},\,\,
    \Im(\omega_k)=\frac{\ln|z_k|}{\Delta \ts},
\end{equation}
where $\ln$ is the principal branch, $\arg z_k\in(-\pi,\pi]$. The phase of $z_k$ is the phase advance of the mode over one sampling interval, and its modulus the amplitude decay per interval, so a damped mode lies inside the unit circle, $|z_k|<1$. The principal branch returns the correct $\Re(\omega_k)$ only if $|\Re(\omega_k)|\Delta \ts<\pi$, which is the sampling condition of (ii).

With the $z_k$ fixed, the model of \ref{eq:waveformAnsatz} is linear in the amplitudes: the $N$ samples give $N$ equations
\begin{equation} \label{eq:amplitudes}
    \sum_{k=1}^{P} z_k^{\,n}\,A_k = s_n,\qquad n=0,1,\ldots,N-1,
\end{equation}
for only $P$ unknowns $A_k$. Since $N\gg P$, the system is overdetermined, and we solve it by linear least squares, i.e.\ we choose the $A_k$ that minimize $\sum_n|s_n-\sum_kA_kz_k^{\,n}|^2$. The relative residual of this fit,
\begin{equation} \label{eq:residual}
    \rho\equiv\left[\frac{\sum_n|s_n-\sum_kA_kz_k^{\,n}|^2}{\sum_n|s_n|^2}\right]^{1/2},
\end{equation}
is the fraction of the signal (in the $L^2$-norm over the samples) that the $P$ fitted modes leave unexplained. A small $\rho$ shows that the model reproduces the data, but not that every fitted mode is physical: spurious modes can also lower $\rho$ by fitting noise. This is why we rely on the diagnostics of (vi) rather than on $\rho$ alone.

The matrix pencil differs from the original Prony method~\cite{Prony1795} in how it handles noise. Prony's method first estimates the coefficients of the order-$P$ linear recurrence obeyed by $s_n$ (Appendix~\ref{app:c}) by least squares, and then finds the $z_k$ as the roots of the corresponding polynomial. All the noise in the samples enters the recurrence coefficients, and polynomial roots are very sensitive to small changes of the coefficients. The matrix pencil instead first projects the data onto the $P$-dimensional dominant subspace found by the SVD, which removes the noise components outside that subspace, and only then solves a small, well-conditioned eigenvalue problem. As a result, it is markedly less sensitive to noise, with estimation errors close to the statistical lower bound for this problem~\cite{hua1990matrix}.

\emph{(vi) Extraction diagnostics:}~The procedure above returns $P$ complex frequencies for any input. Without an independent reference (like frequency-domain QNMs using Leaver's method), in general, we need internal criteria to decide which of them are physical QNMs and how accurate they are. We use the following four diagnostics.
\begin{itemize}
\item \emph{Scree plot.} It fixes the candidate number of modes, as described in (iv). A clear gap between the singular values that carry signal and the noise floor indicates that the model of \ref{eq:waveformAnsatz} is appropriate. A gradual decline without a gap indicates contamination by non-exponential components, such as the tail or the prompt response.
\item \emph{Energy fractions.} A QNM that is physically present should carry a non-negligible part of the radiated energy. For a scalar field, the energy flux through a distant sphere is proportional to $|\partial_{\ts}\Phi|^2$, so we assign each mode the energy it radiates through the probe during the window $T_w=(N-1)\Delta \ts$:
\begin{equation} \label{eq:energy}
\begin{aligned}
    E_k &= \int_0^{T_w}\Big|\frac{\dd}{\dd t}\big(A_k e^{-I\omega_k \ts}\big)\Big|^2\dd \ts\\
        &= |A_k|^2|\omega_k|^2\,\frac{1-e^{-2|\Im(\omega_k)|T_w}}{2|\Im(\omega_k)|},
\end{aligned}
\end{equation}
and define the energy fraction $f_k\equiv E_k/\sum_jE_j$. The finite-window factor matters for nearly undamped spurious modes, whose energy would otherwise diverge as $1/|\Im(\omega_k)|$. Physical modes carry most of the energy and are stable under the variations below. Modes fitted to noise have small $f_k$ and move erratically. Modes with $\Im(\omega_k)\geq0$ (growing or undamped) are discarded as unphysical. Because damped sinusoids are not mutually orthogonal, over the finite window or even over an infinite one, the cross terms between modes do not vanish, and the $E_k$ need not add up to the energy of the fitted signal. The $f_k$ therefore serve to rank the modes, not to partition the energy.

\begin{figure}[!ht]
    \centering
    \includegraphics[width=\columnwidth]{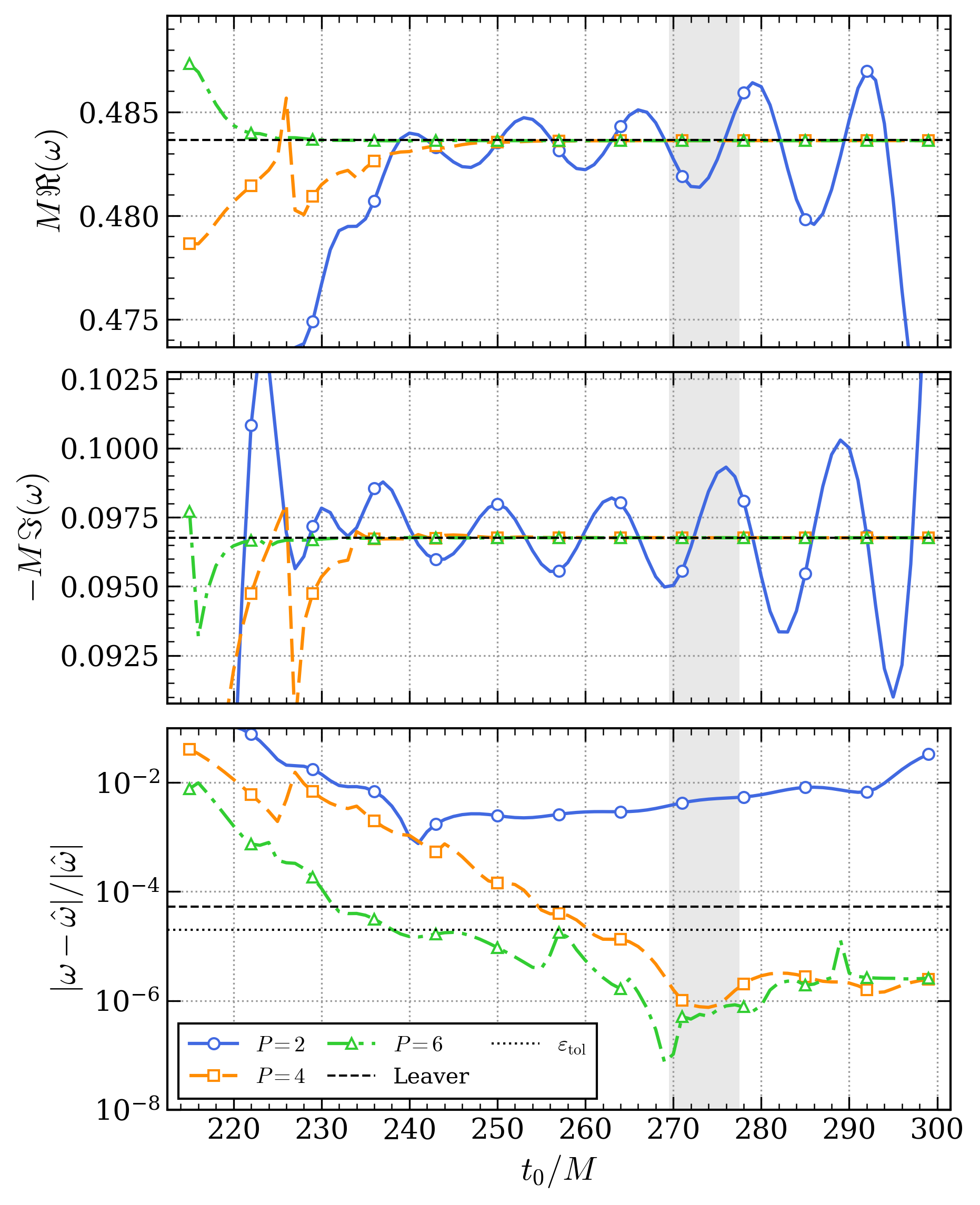}
    \caption{Stability of the extracted fundamental mode under the window start $t_0$, for the Schwarzschild $\ell=2$, $m=0$ waveform of \ref{fig:waveformplot}. For each start $t_0$ (step $1M$) and a fixed window end $t_{\rm end}=318M$, the matrix pencil is applied with $P=2$, $4$, or $6$ modes, and the most energetic physical mode is recorded. Each curve therefore connects the results of independent fits, one per integer $t_0/M$; the open markers, drawn every $7M$, only distinguish the curves.
    \emph{Top and middle:} $\Re(\omega)$ and $-\Im(\omega)$ against $t_0$; the dashed line is Leaver's value.
    \emph{Bottom:} $|\omega(t_0)-\hat\omega|/|\hat\omega|$, the modulus of the complex deviation from the plateau estimate $\hat\omega$ relative to $|\hat\omega|$, on a logarithmic scale. The dotted line is the tolerance $\varepsilon_{\rm tol}=2\times10^{-5}$, and the dashed line is the same deviation for Leaver's value.
    For early starts all curves drift, because overtones and the prompt response are still present in the window. With $P=2$ (the fundamental mode and its mirror only) the frequency never settles; it oscillates about the true value at the $10^{-3}$ level. With $P=4$ and $P=6$ the drift dies away and both curves settle on the same value.
    The grey band is the plateau selected for the accepted model order $P=4$: the segment of $W=8$ consecutive starts, $t_0=270$--$277M$, over which $\omega(t_0)$ varies least. The plateau estimate is the mean over the band, $\hat\omega=0.4836179-0.0967591\,I$. The plateau spread is the standard deviation of the $P=4$ curve along the vertical axis inside the band, $(\sigma_{\rm R},\sigma_{\rm I})=(3.9,3.7)\times10^{-7}$. Inside the band, $P=6$ agrees with $P=4$ to $\sim10^{-6}$, below $\varepsilon_{\rm tol}$, so both conditions of the convergence criterion are met. The plateau estimate, $\hat\omega$, and the choice of $P$ are obtained without any reference value. Leaver's frequency is shown only as an external check. It differs from $\hat\omega$ by $5.3\times10^{-5}$, almost entirely in $\Re(\omega)$. This offset is the same for every $t_0$ and every $P$, so the extraction diagnostics cannot detect it. It is caused by the angular truncation error (see \ref{tab:convergence}, which quotes $\delta_{R,I}$).
    }
    \label{fig:stability}
\end{figure}

\item \emph{Stability under the window start.} A QNM frequency is a property of the background and does not depend on when the fit begins: moving the window start from $t_{0}$ to $t_{0}+\delta$ only multiplies $A_k$ by $e^{-I\omega_k\delta}$. In practice, an early start lets faster-decaying components (overtones, prompt response) bias the fit, while a late start reduces the signal relative to the noise floor. The extracted fundamental mode therefore drifts for small $t_0$, scatters for large $t_0$, and is flat in between (\ref{fig:stability}).

We make ``flat'' quantitative as follows. For fixed $P$ and a fixed window end, each start $t_0$ gives one matrix-pencil fit and hence one fundamental-mode frequency $\omega(t_0)$. We scan $t_0^{(i)}=t_0^{(1)}+(i-1)\,M$ in steps of $1M$. Here, $i$ labels 70 individual window start time $t^{(i)}_0 \in [t_0^{(1)}=220M,\cdots,289M]$, as quoted in \ref{tab:setup}. For every \emph{segment} (labeled by $j=1,\cdots,63$) of $W=8$ consecutive starts, $i=j,\ldots,j+W-1$, we compute the standard deviations
\begin{equation}\label{eq:plateau_spread}
    \begin{aligned}
    &\sigma_{\rm R}^{(j)}=\left[\frac1W\sum_{i=j}^{j+W-1}\left\{\Re\,\omega_i-\langle\Re\,\omega \rangle\right\}^2\right]^{1/2},\\
    &\sigma_{\rm I}^{(j)}=\left[\frac1W\sum_{i=j}^{j+W-1}\left\{\Im\,\omega_i-\langle\Im\,\omega\rangle\right\}^2\right]^{1/2},
    \end{aligned}
\end{equation}
where $\omega_i\equiv\omega(t_0^{(i)})$ and $\langle \cdot \rangle$ denotes the mean over the segment. The \emph{plateau} is the segment with the smallest $\sigma_{\rm R}^{(j)}+\sigma_{\rm I}^{(j)}$. Its mean $\hat\omega$ is the estimate, and $(\sigma_{\rm R},\sigma_{\rm I})$ of that segment is the \emph{plateau spread}. No reference frequency enters this construction.

The spread is not a statistical error. Neighbouring windows differ by $1M$ out of several tens of $M$ of data, so the $W$ frequencies in a segment are strongly correlated, and their deviations from the mean follow a smooth curve rather than random scatter. The spread instead measures how much the estimate changes when the window start is moved. A small spread means that the dependence on $t_0$ has died away over a span of $(W-1)M$, which is the defining property of a QNM. Because the plateau is chosen as the segment with the smallest spread, the spread tends to underestimate the sensitivity to the window. For this reason the uncertainty we finally report also includes the change under $P\to P+2$ (see below). For the Schwarzschild example of \ref{fig:stability}, the spread falls from $\sim10^{-3}$ for segments starting at $t_0=220M$ to $\sim10^{-4}$ at $240M$ and $4\times10^{-7}$ on the plateau ($t_0=270$--$277M$).

\item \emph{Convergence in the number of modes.} Too small a $P$ leaves real components unmodelled, and they bias the fundamental mode. Too large a $P$ adds components that fit noise, but if the fundamental mode is real it does not change. We therefore increase $P$ in steps of two (mode pairs) and accept the smallest $P$ for which (a) the plateau spread is small, $(\sigma_{\rm R}^2+\sigma_{\rm I}^2)^{1/2}<\varepsilon_{\rm tol}|\hat\omega_P|$, and (b) the plateau value is unchanged when two more modes are added, $|\hat\omega_P-\hat\omega_{P+2}|<\varepsilon_{\rm tol}|\hat\omega_P|$. Condition (a) rejects a $P$ for which $\omega$ still drifts with $t_0$. Condition (b) catches a plateau that is flat but biased, which happens when an unmodelled component decays at nearly the same rate as the fundamental mode, so that its bias hardly changes with $t_0$. We use $\varepsilon_{\rm tol}=2\times10^{-5}$. The uncertainty is quoted separately for the real and imaginary parts as
\begin{equation} \label{eq:unc}
\begin{aligned}
    \delta(\Re\,\omega)&=\max\big(\sigma_{\rm R},\,|\Re\,\hat\omega_P-\Re\,\hat\omega_{P+2}|\big),\\
    \delta(\Im\,\omega)&=\max\big(\sigma_{\rm I},\,|\Im\,\hat\omega_P-\Im\,\hat\omega_{P+2}|\big),
\end{aligned}
\end{equation}
i.e., the larger of the sensitivity to the window start and the sensitivity to the model order. It measures the extraction only: the discretisation error of the evolution is common to every window and every $P$. For Kerr, we test them against Leaver's method in Sec.~\ref{sec:results}. Condition (b) is what makes the procedure robust for nonseparable backgrounds, where the $Y_{\ell m}$ projection also involves mode-mixing with $\ell \neq \ell'$ families, and a $P$ that sufficed for Kerr can be too small.
\end{itemize}
Taken together, these diagnostics provide a frequency and an error bar without reference to a frequency-domain calculation.

\emph{(vii) Summary of the extraction:}~For each waveform:
\begin{enumerate}
\item Sample the ringdown window at $\Delta t_*$ [\ref{eq:samples}], build $\mathbf{H}_0$ and $\mathbf{H}_1$ [\ref{eq:hankel}], and compute the SVD of $\mathbf{H}_0$.
\item Inspect the scree plot to obtain a candidate $P$.
\item For each $P$ and each $t_0$, compute the frequencies from \ref{eq:reduced_pencil} and \ref{eq:omega_from_z}, the amplitudes by least squares, and the energy fractions from \ref{eq:energy}. Discard modes with $\Im(\omega_k)\geq0$, and identify the fundamental mode as the most energetic one with $\Re(\omega_k)>0$.
\item Find the plateau in $t_0$ and accept the smallest converged $P$. Report the plateau mean and its uncertainty.
\item Confirm convergence with a finer grid, e.g., $N_\theta\to4N_\theta/3$ and $\delta\rs\to\delta\rs/2$.
\end{enumerate}
\section{Results and Applications} 
\label{sec:results}
We now apply the framework of Sec.~\ref{sec:methodology} to three classes of problems. First, we validate the full pipeline (evolution and extraction) against Leaver's method for Schwarzschild and Kerr BHs, where exact frequency-domain values are available (Sec.~\ref{sec:res_kerr}). Second, we compute the scalar QNMs of two nonseparable deformations of Schwarzschild and Kerr, at small and at large deformation (Sec.~\ref{sec:res_qmetric}), and assess how far the first overtone can be followed (Sec.~\ref{sec:res_overtone}). Finally, we use the same evolutions to study the late-time tails (Sec.~\ref{sec:res_tails}) and the transition from the ringdown to the tail in phase space (Sec.~\ref{sec:res_spirals}). Unless stated otherwise, all runs use the parameters of \ref{tab:setup}, all frequencies are given in units of $M^{-1}$, and the frequency, its uncertainty and the number of modes $P$ are obtained with the reference-free procedure of Sec.~\ref{sec:extraction_details}. Leaver's values are used only for comparison, never as input to the extraction.

We generally use three measures to describe the extracted frequencies. They answer different questions and should not be confused.

\emph{(i) Relative errors.} For the separable backgrounds, Schwarzschild and Kerr, Leaver's continued-fraction method gives the QNM frequencies to essentially arbitrary precision. We use them as a reference $\omega^{\rm ref}$ and define the relative errors
\begin{equation} \label{eq:rel_err}
    \delta_{\rm R}\equiv\frac{|\Re(\omega)-\Re(\omega^{\rm ref})|}{|\Re(\omega^{\rm ref})|},\qquad
    \delta_{\rm I}\equiv\frac{|\Im(\omega)-\Im(\omega^{\rm ref})|}{|\Im(\omega^{\rm ref})|}.
\end{equation}
We emphasize that $\omega^{\rm ref}$ plays no role in the extraction itself. The fitting window, the number of modes $P$, the selected frequency, and its uncertainty are all fixed by the reference-free diagnostics of Sec.~\ref{sec:extraction_details}. Only afterwards is the result compared with $\omega^{\rm ref}$. In particular, agreement with Leaver's value is not used to decide whether an extraction is acceptable, to choose among candidate windows, or to tune any parameter. The comparison is a test of the complete pipeline, evolution and extraction together, under exactly the conditions that apply to the nonseparable backgrounds, where no reference exists. For the same reason, $\delta_{\rm R}$ and $\delta_{\rm I}$ measure the \emph{total} error. This includes the discretization error of the evolution, which the internal diagnostics cannot detect (see Sec.~\ref{sec:res_kerr}).

\emph{(ii) Extraction uncertainties.} The uncertainties $\delta(\Re\,\omega)$ and $\delta(\Im\,\omega)$ in \ref{eq:unc} are absolute and are obtained without any reference. They quantify how well the frequency is determined by the given signal: its stability over the plateau and under changes of $P$. They do not include the discretization error of the evolution. A difference from Leaver's value larger than $\delta(\Re\,\omega)$ or $\delta(\Im\,\omega)$ therefore does not indicate a failure of the extraction. It indicates an error already present in the signal, which must be estimated separately by refining the grid. For the nonseparable backgrounds, these uncertainties and the resolution study of \ref{tab:budget} are our only error estimates. The validation on Kerr shows how they relate to the true error. 

We call an uncertainty \emph{reliable} if it covers the error it is meant to describe, i.e., if the true value lies within the quoted error bar. With a reference value available, this can be tested directly through the ratio of the true error to the uncertainty. A ratio at or below unity means that the error bar contains the true value. A ratio well above unity means that the uncertainty is overconfident: the quoted precision is better than the actual one, and differences of the size of the error bar may then be wrongly read as significant. A very small ratio is not desirable either, since the error bar then hides precision that the result actually has. The ideal is a ratio of order unity that rarely exceeds it, as expected of a $1\sigma$ error bar. This test matters because, for the nonseparable backgrounds, the uncertainty is the only statement of accuracy available. Two cases must be distinguished. Because $\delta(\Re\,\omega)$ and $\delta(\Im\,\omega)$ describe the extraction only, the ratio tests them directly only when the discretization error is small in comparison. For the fundamental mode this is not the case: its residual error is dominated by the angular truncation (Sec.~\ref{sec:res_convergence}), so a ratio above unity reflects the resolution, not the extraction. For the first overtone the extraction error dominates (Sec.~\ref{sec:res_overtone}), and the ratio provides a direct test of its uncertainty.

\emph{(iii) Relative shifts.} To describe the effect of a deformation, we compare with the undeformed spacetime: Schwarzschild, or Kerr with the same spin, with frequency $\omega^{\rm K}$. The relative shifts are
\begin{equation} \label{eq:rel_shift}
    \Delta_{\rm R}\equiv\frac{\Re(\omega)-\Re(\omega^{\rm K})}{\Re(\omega^{\rm K})},\qquad
    \Delta_{\rm I}\equiv\frac{|\Im(\omega)|-|\Im(\omega^{\rm K})|}{|\Im(\omega^{\rm K})|}.
\end{equation}
Unlike \ref{eq:rel_err}, these are signed and describe physics rather than error. $\Delta_{\rm R}>0$ means a higher oscillation frequency, and $\Delta_{\rm I}>0$ a more strongly damped mode, independently of the sign convention for $\Im(\omega)$. We take $\omega^{\rm K}$ from Leaver's method. Using instead our own extracted value at $\ep=0$ changes the shifts by at most the $\ep=0$ errors of \ref{tab:kerr}, which are negligible on the scale of the shifts reported below.

\subsection{QNM extractions: fundamental modes and first overtones}\label{sec:res_qnm}
For the purpose of illustration, all backgrounds considered in this subsection are circular, with $g_{\mu\nu}$ block-diagonal in $(t,\phi)$ and $(r,\theta)$. We evolve them with $F_t=F_\phi=0$ and a tortoise coordinate that depends on $r$ only, $\rs=\rs(r)$, so that $\ts=t$ and $\phis=\phi$. In this case $\gs^{\rs\thetas}=\gs^{\ts\rs}=\gs^{\ts\thetas}=\gs^{a\phis}=0$, and \ref{tab:evol} reduces to six nonzero coefficients:
\begin{equation} \label{eq:Ck_circular}
\begin{aligned}
    C_1&=-\frac{m^2g^{\phi\phi}}{-g^{tt}},\quad
    C_4=\frac{(\rs{}_{,r})^2\,g^{rr}}{-g^{tt}},\quad
    C_5=\frac{g^{\theta\theta}}{-g^{tt}},\\
    C_2&=\frac{\partial_r\!\left(\sqrt{-g}\,g^{rr}\rs{}_{,r}\right)}{\sqrt{-g}\,(-g^{tt})},\quad
    C_7=\frac{2Im\,g^{t\phi}}{-g^{tt}},\\
    C_3&=\frac{\partial_\theta\!\left(\sqrt{-g}\,g^{\theta\theta}\right)}{\sqrt{-g}\,(-g^{tt})},\qquad
    C_6=C_8=C_9=0,
\end{aligned}
\end{equation}
written in terms of the original BL components and evaluated at $r=r(\rs)$. The examples below differ only in these six functions. The rest of the scheme (grid, stencils, pole and boundary conditions, time integration, and extraction) is identical for all of them.
\subsubsection{Verification for Kerr} \label{sec:res_convergence}
\label{sec:res_kerr}
\emph{(i) Evolution equation:}~For Kerr, with $\Sigma=r^2+a^2\cos^2\theta$ and the tortoise coordinate (but $\phis=\phi$) of \ref{eq:kerr_tortoise}, \ref{eq:Ck_circular} gives
\begin{equation} \label{eq:Ck_kerr}
\begin{aligned}
    C_1&=-m^2\,\frac{\Delta-a^2\sin^2\theta}{\mathcal{A}\sin^2\theta},\quad
    C_2=\frac{2r\Delta}{\mathcal{A}},\quad C_3=\frac{\Delta\cot\theta}{\mathcal{A}},\\
    C_4&=\frac{(r^2+a^2)^2}{\mathcal{A}},\qquad C_5=\frac{\Delta}{\mathcal{A}},\qquad C_7=-\frac{4IMma\,r}{\mathcal{A}},
\end{aligned}
\end{equation}
with $\mathcal{A}\equiv(r^2+a^2)^2-a^2\Delta\sin^2\theta$. They have the features:
\begin{itemize}
\item \emph{Finiteness at the horizon.} The individual components $-g^{tt}$ and $\gs^{\rs\rs}$ both diverge as $\Delta^{-1}$, but $C_k$'s do not. As $r\to r_+$, they approach $C_1\to m^2\Omega_H^2$, $C_2,C_3,C_5\to0$, $C_4\to1$, and $C_7\to-2Im\Omega_H$, with $\Omega_H = a/(2M r_+)$ the angular velocity of the horizon. The near-horizon equation is then $\partial_t^2\Phi=\partial_{r_*}^2\Phi-2Im\Omega_H\partial_t\Phi+m^2\Omega_H^2\Phi$, so the field behaves as $e^{-I(\omega-m\Omega_H)r_*}$.
\item \emph{Frame dragging.} All $C_k$ depend on the spin through $\Delta$, $\mathcal{A}$, and $r_+$, but only through $a^2$, with the single exception of $C_7$, which is proportional to $a\,m$. The equation is therefore invariant under $(a,m)\to(-a,-m)$, and $C_7$ alone distinguishes co-rotating from counter-rotating modes, lifting the $\pm m$ degeneracy of Schwarzschild.
\item \emph{Schwarzschild limit.} For $a=0$, \ref{eq:Ck_kerr} reduces to $C_1=-m^2f/(r^2\sin^2\theta)$, $C_2=2f/r$, $C_3=f\cot\theta/r^2$, $C_4=1$, and $C_5=f/r^2$ with $f=1-2M/r$. This is the form used in Appendix~\ref{app:b}, which leads to the Regge-Wheeler equation once $\Phi_m=Y_{\ell m}\psi/r$.
\end{itemize}
Since KG equation on Kerr is separable, Leaver's method can be used for the QNM extraction. However, it serves as a non-trivial test of our $(2+1)$-scheme, with Schwarzschild ($a=0$) as the special case.

\begin{figure}[t]
    \centering
    \includegraphics[width=\columnwidth]{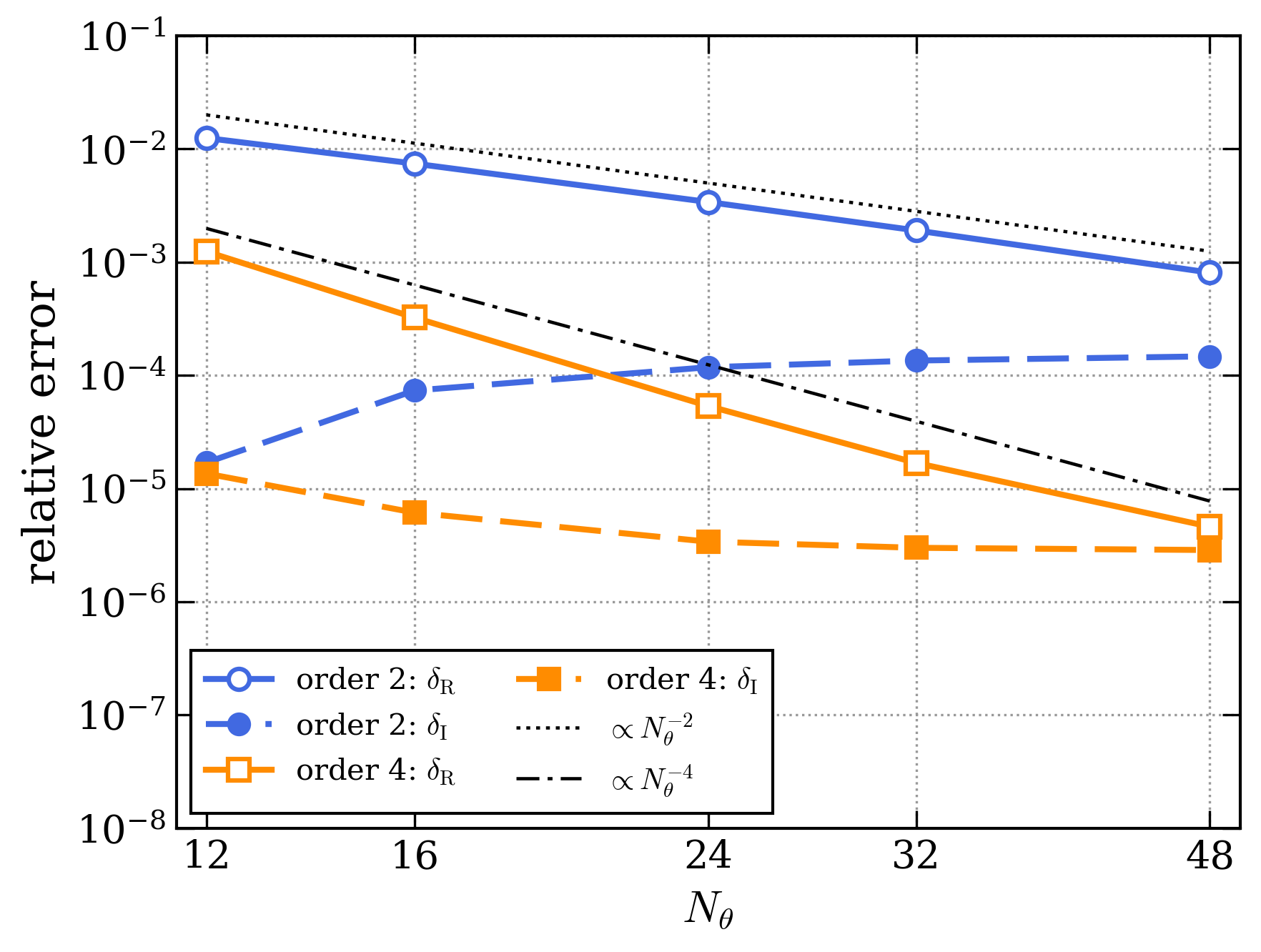}
    \caption{Relative errors of \ref{tab:convergence} against $N_\theta$: $\Re(\omega)$ (solid lines, open markers) and $\Im(\omega)$ (dashed lines, filled markers) for second-order (blue) and fourth-order (orange) stencils. The thin black lines are the slopes $N_\theta^{-2}$ (dotted) and $N_\theta^{-4}$ (dash-dotted), drawn just above the corresponding $\Re(\omega)$ curves. The errors in $\Im(\omega)$ follow a different trend because the angular truncation error acts essentially as a small change of the angular eigenvalue $\ell(\ell+1)$, i.e., of the height of the potential barrier. This shifts $\Re(\omega)$ but leaves $\Im(\omega)$, which is set by the curvature of the barrier, almost unchanged. $\delta_{\rm I}$ is therefore dominated by $N_\theta$-independent errors.}
    \label{fig:convergence}
\end{figure}

\emph{(ii) Convergence of the discretization:}~We first evolve the Schwarzschild ($a=0$) $\ell=2$, $m=0$ mode at fixed $\delta\rs=M/4$ and increasing angular resolution, with both the fourth-order scheme of \ref{eq:fd4} and its second-order counterpart. The results are shown in \ref{tab:convergence} and \ref{fig:convergence}. We choose $m=0$ because it is the most demanding case for the angular grid: $Y_{20}$ does not vanish on the axis, and the pole values are fixed by the one-sided Neumann condition \ref{eq:neumann} rather than set to zero.
\begin{itemize}
\item \emph{Second order:} the error in $\Re(\omega)$ falls as $N_\theta^{-2}$, from $1.2\times10^{-2}$ at $N_\theta=12$ to $8\times10^{-4}$ at $N_\theta=48$.
\item \emph{Fourth order:} it falls as $N_\theta^{-4}$, from $1.2\times10^{-3}$ to $4.6\times10^{-6}$, about $175$ times smaller than at second order for $N_\theta=48$. The error in $\Im(\omega)$ settles at $\approx3\times10^{-6}$, the combined floor of the extraction and radial/temporal discretization.
\item \emph{Radial and temporal resolution:} halving $\delta\rs$ or $\delta\ts$ changes the result by less than $10^{-7}$, so the angular grid dominates the error budget.
\end{itemize}
The cost grows linearly with $N_\theta$. At the default $N_\theta=24$, the fourth-order scheme is about 60 times more accurate in $\Re(\omega)$ than the second-order one, for 1.7 times the cost.

\begin{table}[t]
    \centering
    \small
    \setlength{\tabcolsep}{5pt}
    \resizebox{\columnwidth}{!}{%
    \begin{tabular}{cccccc}
    \toprule
     & & \multicolumn{2}{c}{2nd order} & \multicolumn{2}{c}{4th order}\\
    \cmidrule(lr){3-4}\cmidrule(lr){5-6}
    $N_\theta$ & $\delta\thetas$ & $\delta_{\rm R}$ & $\delta_{\rm I}$ & $\delta_{\rm R}$ & $\delta_{\rm I}$\\
    \midrule
    12 & $\pi/12$ & $1.2\times10^{-2}$ & $1.7\times10^{-5}$ & $1.2\times10^{-3}$ & $1.4\times10^{-5}$\\
    16 & $\pi/16$ & $7.4\times10^{-3}$ & $7.3\times10^{-5}$ & $3.2\times10^{-4}$ & $6.1\times10^{-6}$\\
    24 & $\pi/24$ & $3.4\times10^{-3}$ & $1.2\times10^{-4}$ & $5.4\times10^{-5}$ & $3.4\times10^{-6}$\\
    32 & $\pi/32$ & $1.9\times10^{-3}$ & $1.4\times10^{-4}$ & $1.7\times10^{-5}$ & $3.0\times10^{-6}$\\
    48 & $\pi/48$ & $8.1\times10^{-4}$ & $1.5\times10^{-4}$ & $4.6\times10^{-6}$ & $2.9\times10^{-6}$\\
    \bottomrule
    \end{tabular}}
    \caption{Relative errors as defined in \ref{eq:rel_err} of the Schwarzschild $\ell=2$, $m=0$ fundamental mode for second- and fourth-order finite differences at $\delta\rs=M/4$. The reference is Leaver's value, $M\omega^{\rm ref}=0.4836439-0.0967588\,I$.}
    \label{tab:convergence}
\end{table}

This convergence study also explains the residual offset from Leaver's value in \ref{fig:stability}. Two distinct errors enter an extracted frequency. The first is the \emph{discretization error}. The finite-difference evolution solves a discrete approximation of \ref{eq:KG_m}, whose solution rings at a slightly shifted frequency, $\omega_h=\omega+\mathcal{O}(\delta\thetas^4,\delta\rs^4)$. This shift is already present in the waveform before any fit is made. The second is the \emph{extraction error}, i.e., how accurately the matrix pencil recovers the frequency that the waveform actually contains.

The diagnostics of Sec.~\ref{sec:extraction_details} are sensitive only to the second. They compare fits of the \emph{same} waveform with different window starts and different $P$. All of these fits see the same discretized signal and therefore agree on $\omega_h$, however far $\omega_h$ is from $\omega$. For the Schwarzschild example, the plateau spread is $4\times10^{-7}$, and $P=4$ and $P=6$ agree to $10^{-6}$, yet $\hat\omega$ differs from Leaver's value by $5.4\times10^{-5}$ in $\Re(\omega)$. This offset is the fourth-order entry of \ref{tab:convergence} at $N_\theta=24$. It decreases to $4.6\times10^{-6}$ at $N_\theta=48$, roughly consistent with the factor $2^4$ expected for a fourth-order scheme. Hence it is the angular truncation error of the evolution, not a failure of the extraction. It is largest for $m=0$, because $Y_{20}$ does not vanish on the axis and its pole values are set by the one-sided condition \ref{eq:neumann}; for $|m|=1$ and $2$ it is smaller by factors of about $5$ and $30$ (\ref{tab:kerr}).

The reference-free uncertainty $\delta(\omega)$ therefore bounds the extraction error only. The discretization error must be estimated separately, by repeating the evolution on a refined grid (step 5 of Sec.~\ref{sec:extraction_details}~(vii)). For the nonseparable backgrounds, where no reference value exists, this is done in \ref{tab:budget}.

\begin{table*}[t]
    \centering
    \small
    \setlength{\tabcolsep}{4.5pt}
    \begin{tabular}{rrc|llcc|ll|cc}
    \toprule
     & & & \multicolumn{4}{c|}{extracted} & \multicolumn{2}{c|}{Leaver} & & \\
    $a/M$ & $m$ & $P$ & $M\Re(\omega)$ & $-M\Im(\omega)$ & $10^6M\delta(\Re\,\omega)$ & $10^6M\delta(\Im\,\omega)$ & $M\Re(\omega^{\rm ref})$ & $-M\Im(\omega^{\rm ref})$ & $\delta_{\rm R}$ & $\delta_{\rm I}$\\
    \midrule
    0.0 & $0$ & 4 & 0.4836179 & 0.0967591 & 0.4 & 0.4 & 0.4836439 & 0.0967588 & $5.4\times10^{-5}$ & $3.4\times10^{-6}$\\
        & $\pm1$ & 4 & 0.4836379 & 0.0967591 & 0.4 & 0.4 & 0.4836439 & 0.0967588 & $1.2\times10^{-5}$ & $2.9\times10^{-6}$\\
        & $\pm2$ & 4 & 0.4836430 & 0.0967591 & 0.4 & 0.4 & 0.4836439 & 0.0967588 & $1.9\times10^{-6}$ & $2.8\times10^{-6}$\\
    \midrule
    0.3 & $-2$ & 4 & 0.4441677 & 0.0962999 & 0.5 & 0.5 & 0.4441684 & 0.0962992 & $1.5\times10^{-6}$ & $7.5\times10^{-6}$\\
        & $-1$ & 4 & 0.4644294 & 0.0961942 & 0.7 & 0.5 & 0.4644340 & 0.0961936 & $1.0\times10^{-5}$ & $6.0\times10^{-6}$\\
        & $0$ & 4 & 0.4865065 & 0.0960587 & 0.5 & 0.4 & 0.4865328 & 0.0960584 & $5.4\times10^{-5}$ & $3.2\times10^{-6}$\\
        & $1$ & 4 & 0.5106470 & 0.0959257 & 0.2 & 0.3 & 0.5106525 & 0.0959257 & $1.1\times10^{-5}$ & $8.0\times10^{-8}$\\
        & $2$ & 4 & 0.5369788 & 0.0958388 & 0.6 & 0.5 & 0.5369792 & 0.0958385 & $7.5\times10^{-7}$ & $2.8\times10^{-6}$\\
    \midrule
    0.6 & $-2$ & 4 & 0.4131463 & 0.0952033 & 0.6 & 1.3 & 0.4131465 & 0.0952044 & $5.0\times10^{-7}$ & $1.1\times10^{-5}$\\
        & $-1$ & 4 & 0.4507222 & 0.0945660 & 0.6 & 0.8 & 0.4507287 & 0.0945652 & $1.4\times10^{-5}$ & $8.3\times10^{-6}$\\
        & $0$ & 4 & 0.4959121 & 0.0934821 & 1.4 & 0.7 & 0.4959386 & 0.0934809 & $5.4\times10^{-5}$ & $1.4\times10^{-5}$\\
        & $1$ & 4 & 0.5507933 & 0.0921922 & 0.5 & 0.5 & 0.5507988 & 0.0921911 & $9.9\times10^{-6}$ & $1.2\times10^{-5}$\\
        & $2$ & 4 & 0.6173630 & 0.0912459 & 0.5 & 0.3 & 0.6173637 & 0.0912454 & $1.1\times10^{-6}$ & $5.9\times10^{-6}$\\
    \midrule
    0.9 & $-2$ & 6 & 0.3877988 & 0.0937885 & 0.8 & 1.8 & 0.3877995 & 0.0937902 & $1.8\times10^{-6}$ & $1.8\times10^{-5}$\\
        & $-1$ & 4 & 0.4414001 & 0.0916580 & 4.5 & 2.5 & 0.4414063 & 0.0916543 & $1.4\times10^{-5}$ & $4.0\times10^{-5}$\\
        & $0$ & 4 & 0.5147499 & 0.0864109 & 2.5 & 4.6 & 0.5147790 & 0.0864066 & $5.6\times10^{-5}$ & $5.1\times10^{-5}$\\
        & $1$ & 4 & 0.6218178 & 0.0771842 & 5.0 & 8.0 & 0.6218286 & 0.0771749 & $1.7\times10^{-5}$ & $1.2\times10^{-4}$\\
        & $2$ & 4 & 0.7816294 & 0.0692941 & 9.0 & 4.6 & 0.7816383 & 0.0692893 & $1.1\times10^{-5}$ & $6.9\times10^{-5}$\\
    \bottomrule
    \end{tabular}
    \caption{The $\ell=2$ fundamental modes of Kerr. All runs use the default grid of \ref{tab:setup} ($N_\theta=24$, $\delta r_*=M/4$). Columns 4--7 give the frequencies extracted with the reference-free procedure, using the number of modes $P$ selected by the convergence criterion, and their absolute extraction uncertainties \ref{eq:unc}, made dimensionless with $M$ and multiplied by $10^6$. Columns 8--9 give Leaver's values, and the last two columns the relative errors \ref{eq:rel_err}. To compare the uncertainties with the errors, multiply $\delta_{\rm R}$ and $\delta_{\rm I}$ by $|\Re(\omega)|\approx0.4$--$0.8$ and $|\Im(\omega)|\approx0.07$--$0.1$, respectively. For $a=0$ the exact frequencies do not depend on $m$ at all, by spherical symmetry. The small differences between the extracted values for $m=0$, $\pm1$, and $\pm2$ are the angular truncation error of the evolution, which depends on $|m|$ through the behavior of $Y_{\ell m}$ near the axis (see the text). Runs with $\pm m$ are identical, because for $a=0$ the coefficients $C_k$ depend on $m$ only through $m^2$. For $a>0$ all five values of $m$ are listed. The remaining spins, $a/M=0.1,\ldots,0.8$, are shown in \ref{fig:kerr_validation}.}
    \label{tab:kerr}
\end{table*}

\begin{figure}[t]
    \centering
    \includegraphics[width=\columnwidth]{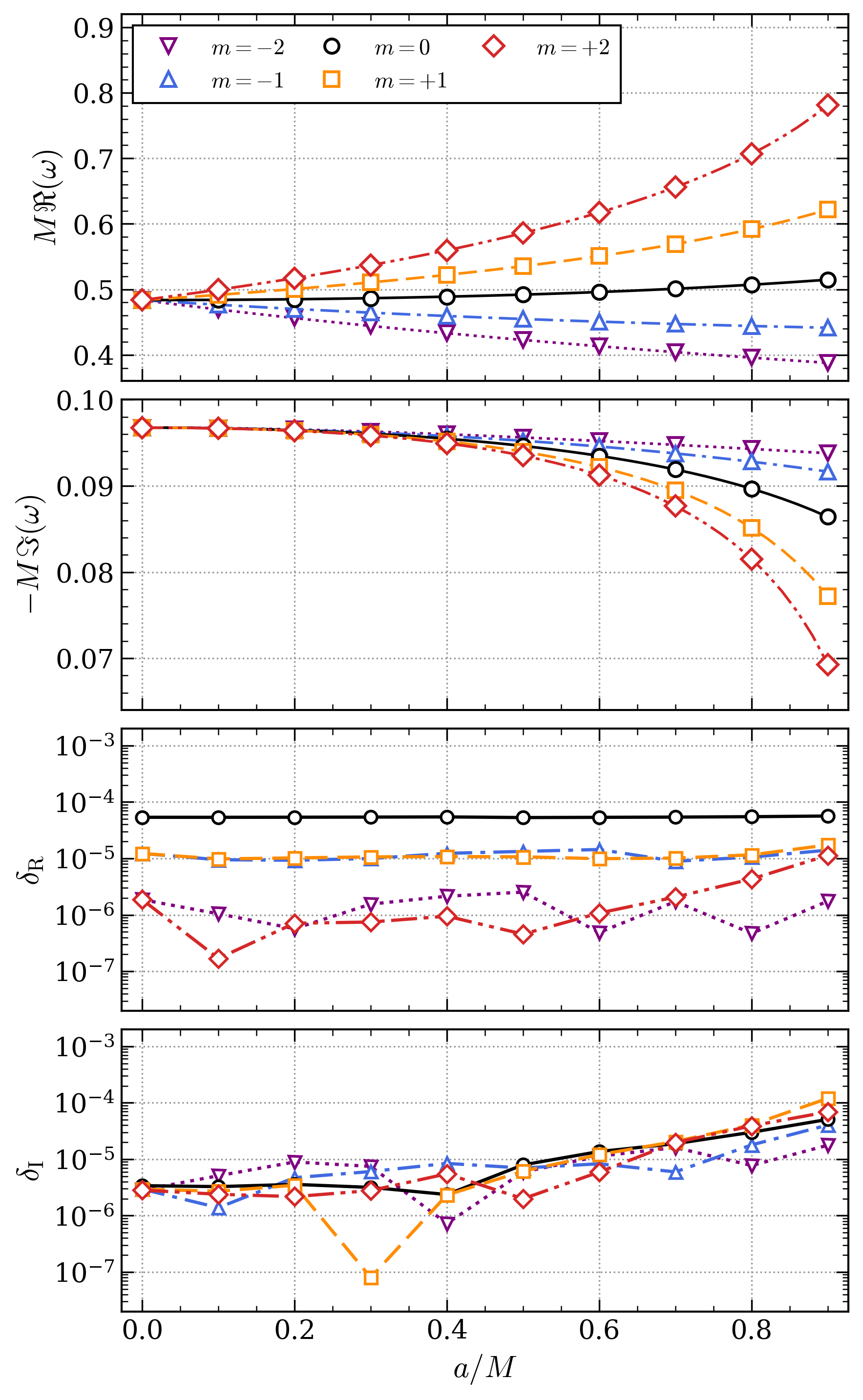}
    \caption{Kerr, $\ell=2$, for all 50 evolutions. \emph{First and second panels:} $M\Re(\omega)$ and the damping rate $-M\Im(\omega)$ against spin; markers are the values extracted from the $(2+1)$ evolutions, and lines of the same color and style are Leaver's. \emph{Third and fourth panels:} relative errors $\delta_{\rm R}$ and $\delta_{\rm I}$ of \ref{eq:rel_err}. Each $m$ has a fixed color, line style and marker.}
    \label{fig:kerr_validation}
\end{figure}

\emph{(iii) Rotating case:}~We next extract the $\ell=2$ fundamental modes for $a/M\in\{0,0.1,\ldots,0.9\}$ and all $m\in\{-2,\ldots,2\}$, 50 evolutions with identical settings. \ref{tab:kerr} lists a representative subset together with Leaver's values, and \ref{fig:kerr_validation} shows all of them. The results are as follows.
\begin{itemize}
\item \emph{Mode selection:} in every fit the fundamental mode is identified as the most energetic mode with $\Re(\omega)>0$, using the energy fractions of \ref{eq:energy}. At the plateau, the fundamental mode and its mirror carry essentially all of the energy: $0.50$ each for $a=0$, $m=0$, and $0.76$ and $0.24$ for $a=0.6$, $m=2$. The remaining components selected by the scree plot are purely damped ($\Re(\omega)\simeq0$); they model the slowly varying tail and carry less than $10^{-5}$ of the energy. In the $m<0$ sectors, the counter-rotating $(\ell,m)$ mode is the weaker member of the pair: it carries $24\%$ of the energy at $a=0.6$ and only $3\%$ at $a=0.9$, the rest being in the mirror of the co-rotating mode. It is nevertheless recovered with the same accuracy (\ref{tab:kerr}).
\item \emph{Choice of $P$:} in 49 of the 50 cases the convergence criterion selects $P=4$, i.e., the fundamental mode and its mirror plus two purely damped components that absorb the tail. The counter-rotating mode at $a=0.9$, $m=-2$ requires $P=6$.
\item \emph{Overall accuracy:} the largest relative errors are $5.6\times10^{-5}$ in $\Re(\omega)$ and $1.2\times10^{-4}$ in $\Im(\omega)$, with medians $1.0\times10^{-5}$ and $6.0\times10^{-6}$.
\item \emph{Dependence on $m$:} the errors in $\Re(\omega)$ are ordered by $|m|$, about $10^{-6}$ for $|m|=2$ (for $a \lesssim 0.6$, but rising to $~10^{-5}$ at $a = 0.9$), $10^{-5}$ for $|m|=1$, and $5\times10^{-5}$ for $m=0$. This is the ordering expected from the angular truncation error. It is largest for $m=0$, whose profile does not vanish on the axis, and smallest for $|m|=2$, which vanishes there quadratically.
\item \emph{Dependence on spin:} the error in $\Im(\omega)$ grows with spin, to $(2$--$12)\times10^{-5}$ at $a=0.9$. There the modes oscillate faster, and the near-horizon region, where $C_7$ varies most rapidly, becomes more demanding.
\end{itemize}
The absolute extraction uncertainties are below $2\times10^{-6}$ for $a\le0.6$ and reach $9\times10^{-6}$ at $a=0.9$. For $\Im(\omega)$ they are comparable to the actual errors, which they bound in about half of the runs. For $\Re(\omega)$ they are smaller than the actual errors in most runs (40 of 50), because the error in $\Re(\omega)$ is dominated by the angular truncation of the evolution (e.g., an absolute error of $2.6\times10^{-5}$ for $m=0$). This truncation error is common to all windows and all $P$, so the reference-free uncertainty cannot detect it, as discussed above.

\subsubsection{Nonseparable examples: Schwarzschild and Kerr-quadrupole metrics}\label{sec:res_qmetric}
\emph{(i) The metrics and their evolution equations:}~As genuinely nonseparable test cases, we consider the two quadrupolar deformations introduced in Ref.~\cite{Ghosh:2023etd}. However, unlike Ref.~\cite{Ghosh:2023etd}, we generally do not restrict ourselves to small deformations and work non-perturbatively in the (dimensionless) quadrupolar deformation parameter $\epsilon$. The \emph{Schwarzschild-quadrupole} metric is~\cite{Ghosh:2023etd},
\begin{equation} \label{eq:schwquad}
\begin{aligned}
    &g_{tt}=-f_S\,(1+H),\,\, g_{rr}=\frac{1-H}{f_S},\\
    &g_{\theta\theta}=\frac{g_{\phi\phi}}{\sin^2\theta}=r^2(1-H),\\
    &H\equiv\ep f_1P_2(\cos\theta),\,\, f_1=2f_S\Big(\frac{M}{r}\Big)^3,
\end{aligned}
\end{equation}
with $f_S=1-2M/r$ and $P_2$ the Legendre polynomial of order 2. Its horizon, $r_+=2M$, and its tortoise coordinate, $\rs{}_{,r}=1/f_S$, are those of Schwarzschild, because $H$ vanishes on the horizon. With $\sqrt{-g}=r^2\sin\theta\,(1-H)\sqrt{1-H^2}$, \ref{eq:Ck_circular} gives 
\begin{equation} \label{eq:Ck_schwquad}
\begin{aligned}
    &C_1=-\frac{m^2}{\sin^2\theta}\,C_5,\, \, C_2=f_S\,C_4\left[\frac2r-\frac{H\,\partial_rH}{1-H^2}\right],\\ 
    &C_3=C_5\left[\cot\theta-\frac{H\,\partial_\theta H}{1-H^2}\right],\,\, C_4=\frac{1+H}{1-H},\,\, C_5=\frac{f_S}{r^2}\,C_4,
\end{aligned}
\end{equation}
and $C_7=0$. These reduce to the Schwarzschild coefficients for $\ep=0$. Three features are worth noting:
\begin{itemize}
\item \emph{Nonseparability.} The quadrupolar deformation $\ep$ enters all coefficients through $H(r,\theta)$, so the angular operator $C_5[\partial_\theta^2+\cot\theta\,\partial_\theta]+C_1$ no longer factorizes into pure radial and angular pieces. This radial-angular coupling is present already at linear order in $\ep$, as expanding $C_4=1+2H+\mathcal{O}(\ep^2)$ shows that the coupling is proportional to $P_2(\cos\theta)$.
\item \emph{Characteristic speed.} The radial characteristic speed defined in \ref{eq:char_speeds}, $\sqrt{C_4}=\sqrt{(1+H)/(1-H)}$, differs from unity near the hole. For example, with $\ep=20$, it reaches $1.8$ on the axis at $r=8M/3$. The time step of \ref{eq:cfl} uses the local speed and accounts for this automatically. For the radial domain, using this maximum $v_{\rm max}$ in \ref{eq:causal} would be sufficient but overly conservative ($\rs^{\rm out}\approx435M$), since signals travel faster than unity (coordinate speed) only over a few $M$. We instead keep the domain obtained with $v_{\max}=1$ and verify that the margin $\Delta_r$ covers the difference. A signal crossing the fast region gains at most $\int(1-1/\sqrt{C_4})\,\dd\rs\approx4.4M$ per crossing ($\ep=20$, on the axis), so a spurious reflection, which crosses it at most twice, gains $\lesssim9M$. This is well within the delay of $2\Delta_r=60M$ that the margin adds to any reflection.
\item \emph{Sign of $\ep$.} The spatial part of the KG operator depends on $H$ only through $H^2$, i.e., it is even in $\ep$. The asymmetry between $+\ep$ and $-\ep$ enters only through the coefficient of $\partial_t^2$. The ratio of the two is $C_4$, the square of the local radial characteristic speed. Regions with $H>0$ therefore propagate waves faster and regions with $H<0$ slower. As we shall see, this is why the QNM shifts, antisymmetric in $\ep$ at linear order (\ref{tab:slopes}), become asymmetric at large $|\ep|$ (\ref{tab:schwquad}).
\end{itemize}

Similarly, following Ref.~\cite{Ghosh:2023etd}, the \emph{Kerr-quadrupole} metric deforms the Kerr metric $g^{\rm K}_{\mu\nu}$ as,
\begin{equation} \label{eq:kerrquad}
    g_{tt}=g^{\rm K}_{tt}(1+H_{\rm K}),\quad g_{\alpha \alpha}=g^{\rm K}_{\alpha \alpha}(1-H_{\rm K}),\quad g_{t\phi}=g^{\rm K}_{t\phi},
\end{equation}
for $\alpha \in\{r,\theta,\phi\}$, with $H_{\rm K}\equiv\ep f_2P_2(\cos\theta)$ and $f_2=2(\Delta/r^2)(M/r)^3$. Note that, in the limit $a \to 0$, the above metric reduces to Schwarzschild-quadrupole metric in \ref{eq:schwquad}. The horizon and the tortoise coordinate of the Kerr-quadrupole metric are again those of Kerr. The inverse metric components entering \ref{eq:Ck_circular} are
\begin{equation} \label{eq:kerrquad_inverse}
\begin{aligned}
    g^{rr}&=\frac{\Delta}{\Sigma(1-H_{\rm K})},\qquad g^{\theta\theta}=\frac{1}{\Sigma(1-H_{\rm K})},\\
    g^{tt}&=\frac{g_{\phi\phi}}{\mathcal{D}},\qquad g^{t\phi}=-\frac{g_{t\phi}}{\mathcal{D}},\qquad g^{\phi\phi}=\frac{g_{tt}}{\mathcal{D}},
\end{aligned}
\end{equation}
with $\mathcal{D}\equiv g_{tt}g_{\phi\phi}-g_{t\phi}^2=-\Delta\sin^2\theta-H_{\rm K}^2\,g^{\rm K}_{tt}g^{\rm K}_{\phi\phi}$ and $\sqrt{-g}=\Sigma\,(1-H_{\rm K})\sqrt{-\mathcal{D}/\Delta}$. The resulting $C_k$ are too long to be illuminating, but they share the structure of \ref{eq:Ck_kerr} and \ref{eq:Ck_schwquad}. In particular, $C_7\neq0$ for $m\neq0$, and because $H_{\rm K}\propto\Delta$ vanishes on the horizon, the horizon limits are those of Kerr: $C_4\to1$ and $C_7\to-2Im\Omega_H$, independently of $\ep$.

The metric keeps its Lorentzian signature outside the horizon as long as $(1\pm H)>0$, i.e., for $|\ep|<1/\max_{r>r_+}f_{1,2}$. This gives $|\ep|<37.9$ for the Schwarzschild-quadrupole metric, and $|\ep|<36.0$, $30.2$, and $19.7$ for the Kerr-quadrupole metric with $a/M=0.3$, $0.6$, and $0.9$. In all calculations below we use
\begin{equation*}
    \begin{aligned}
        &|\ep|\le20 \ \ \text{(Schwarzschild-quadrupole)},\\ &|\ep|\le10 \ \ \text{(Kerr-quadrupole, } a/M=0.3,\,0.6,\,0.9\text{)},
    \end{aligned}
\end{equation*}
i.e., at most about half of the theoretically allowed bound for each background. Over these ranges, the backgrounds are regular (i.e., curvature scalars are finite) and support a single unstable equatorial light ring for each sense of rotation and no stable one, and its radius and orbital frequency vary smoothly with $\ep$ (Appendix-\ref{app:d}). 

\begin{table}[t]
    \centering
    \small
    \setlength{\tabcolsep}{4pt}
    \resizebox{\columnwidth}{!}{%
    \begin{tabular}{ccccc}
    \toprule
    $m$ & method & $\dd\Re(\omega)/\dd\ep$ & $\dd\Im(\omega)/\dd\ep$ & rel.\ diff.\\
    \midrule
    2 & $(2+1)$          & $-3.19163\times10^{-3}$ & $1.57857\times10^{-3}$ & \multirow{2}{*}{$1.0\times10^{-5}$}\\
      & \ref{eq:linear_eps} & $-3.19163\times10^{-3}$ & $1.57860\times10^{-3}$ & \\
    \midrule
    0 & $(2+1)$          & $\phantom{-}3.19565\times10^{-3}$ & $-1.58084\times10^{-3}$ & \multirow{2}{*}{$1.3\times10^{-3}$}\\
      & \ref{eq:linear_eps} & $\phantom{-}3.19163\times10^{-3}$ & $-1.57860\times10^{-3}$ & \\
    \bottomrule
    \end{tabular}}
    \caption{Linear response of the $\ell=2$ fundamental mode of the Schwarzschild-quadrupole metric, $\dd\omega/\dd\ep$ at $\ep=0$, from the $(2+1)$ evolution of the exact metric and from the perturbative frequency-domain equation \ref{eq:linear_eps}. The agreement of the slopes confirms independently, with a nonperturbative $(2+1)$ evolution of the exact metric, that the linearized framework of Ref.~\cite{Ghosh:2023etd} correctly captures the QNM response at linear order in $\ep$.}
    \label{tab:slopes}
\end{table}

\emph{(ii) Small deformations and comparison with Ref.~\cite{Ghosh:2023etd}:}~Although our current method works non-perturbatively, small $\ep$ regime nevertheless provides us with a useful verification of the perturbative frequency-domain analysis of  Ref.~\cite{Ghosh:2023etd}, which provides an independent computation of the scalar QNMs at linear order in $\ep$. For example, projecting the KG equation on Schwarzschild-quadrupole background onto $Y_{\ell m}$ and dropping the $\mathcal{O}(\ep^2)$ couplings to $\ell\pm2$ gives
\begin{equation} \label{eq:linear_eps}
    \frac{\dd^2u_{\ell m}}{\dd\rs^2}+\left[\omega^2\{1-\ep f_1 (3A_{\ell m}-1)\}-V_S\right]u_{\ell m}=0,
\end{equation}
where $V_{S}$ is the corresponding Schwarzschild effective potential (see Appendix-\ref{app:b}), $\rs$ is the familiar tortoise coordinate for Schwarzschild BHs, and $A_{\ell m}=Q_{\ell m}^2+Q_{\ell+1 m}^2$, with $Q_{\ell m}=\sqrt{(\ell^2-m^2)/(4\ell^2-1)}$~\cite{Ghosh:2023etd}. The QNMs of this equation can be easily obtained using Leaver's method. For $\ell=2$, \ref{tab:slopes} compares the slopes $\dd\omega/\dd\ep$ at $\ep=0$ obtained in two independent ways. The first uses the $(2+1)$ evolutions of the exact metric at $\pm \ep$, with the central difference $[\omega(\ep)-\omega(-\ep)]/(2\ep)$ and $\ep=0.25$. The second uses the linear-in-$\ep$ equation \ref{eq:linear_eps}. We show $m=0$ and $m=2$ only, for brevity and to avoid cluttering the figures. In fact, since the $C_k$ depend on $m$ only through $m^2$, the results for $\pm m$ are identical.

For $m=2$ the two slopes agree to $1\times10^{-5}$ (relative). For $m=0$ the agreement is $1.3\times10^{-3}$. This is not a disagreement in the physics but a numerical effect: each $m=0$ evolution carries the angular truncation offset discussed in Sec.~\ref{sec:res_kerr} ($\approx2.6\times10^{-5}$ in $\Re(\omega)$). This offset nearly cancels in $\omega(\ep)-\omega(-\ep)$, but not exactly, because it depends weakly on $\ep$. The remainder, $\sim2\times10^{-6}$, is amplified by the division by $2\ep=0.5$.

\begin{figure}[t]
    \centering
    \includegraphics[width=\columnwidth]{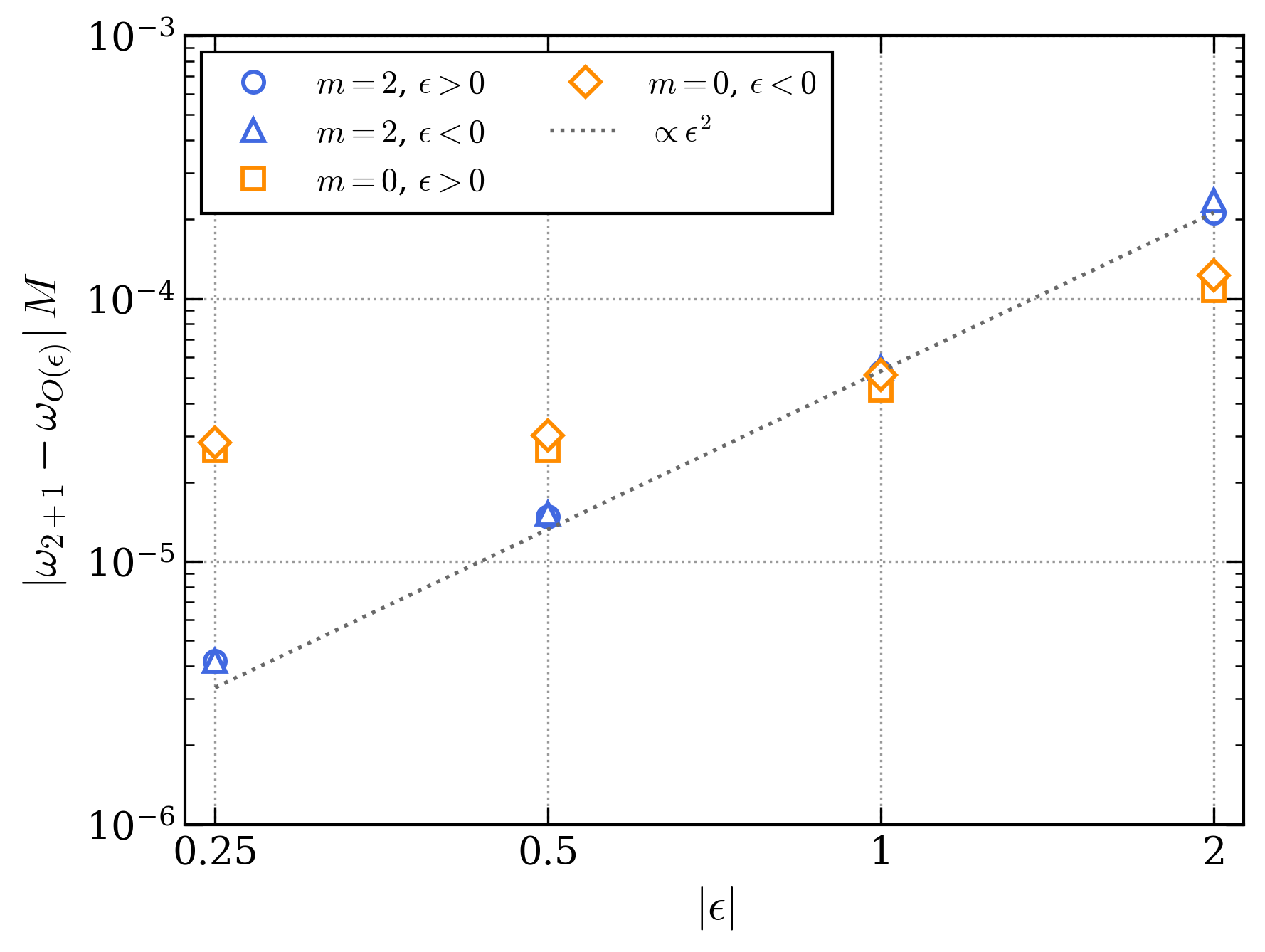}
    \caption{Difference between the $(2+1)$ frequency for the exact Schwarzschild-quadrupole metric and the frequency of the linearized equation \ref{eq:linear_eps}, for $m=2$ (blue) and $m=0$ (orange), $\ep>0$ and $\ep<0$. The dotted line is $\propto\ep^2$, confirming that \ref{eq:linear_eps} is accurate to $\mathcal{O}(\ep)$, as expected from Ref.~\cite{Ghosh:2023etd}. Together with the large-$\ep$ results discussed below, this marks the range of deformations over which the linearized description of Ref.~\cite{Ghosh:2023etd} remains quantitatively reliable.}
    \label{fig:small_eps}
\end{figure}

\ref{fig:small_eps} shows the difference between the full and the linearized frequencies at finite $\ep$. For $m=2$ it grows as $\ep^2$. Since \ref{eq:linear_eps} is exact to $\mathcal{O}(\ep)$ by construction~\cite{Ghosh:2023etd}, an $\mathcal{O}(\ep^2)$ difference is precisely the size of the terms it omits. The difference therefore reflects these higher-order terms. For $m=0$, the curve levels off at $\sim3\times10^{-5}$ at smaller $|\ep|$ and the same $\ep^2$ growth is instead visible at larger $|\ep|$.

\begin{figure}[t]
    \centering
    \includegraphics[width=\columnwidth]{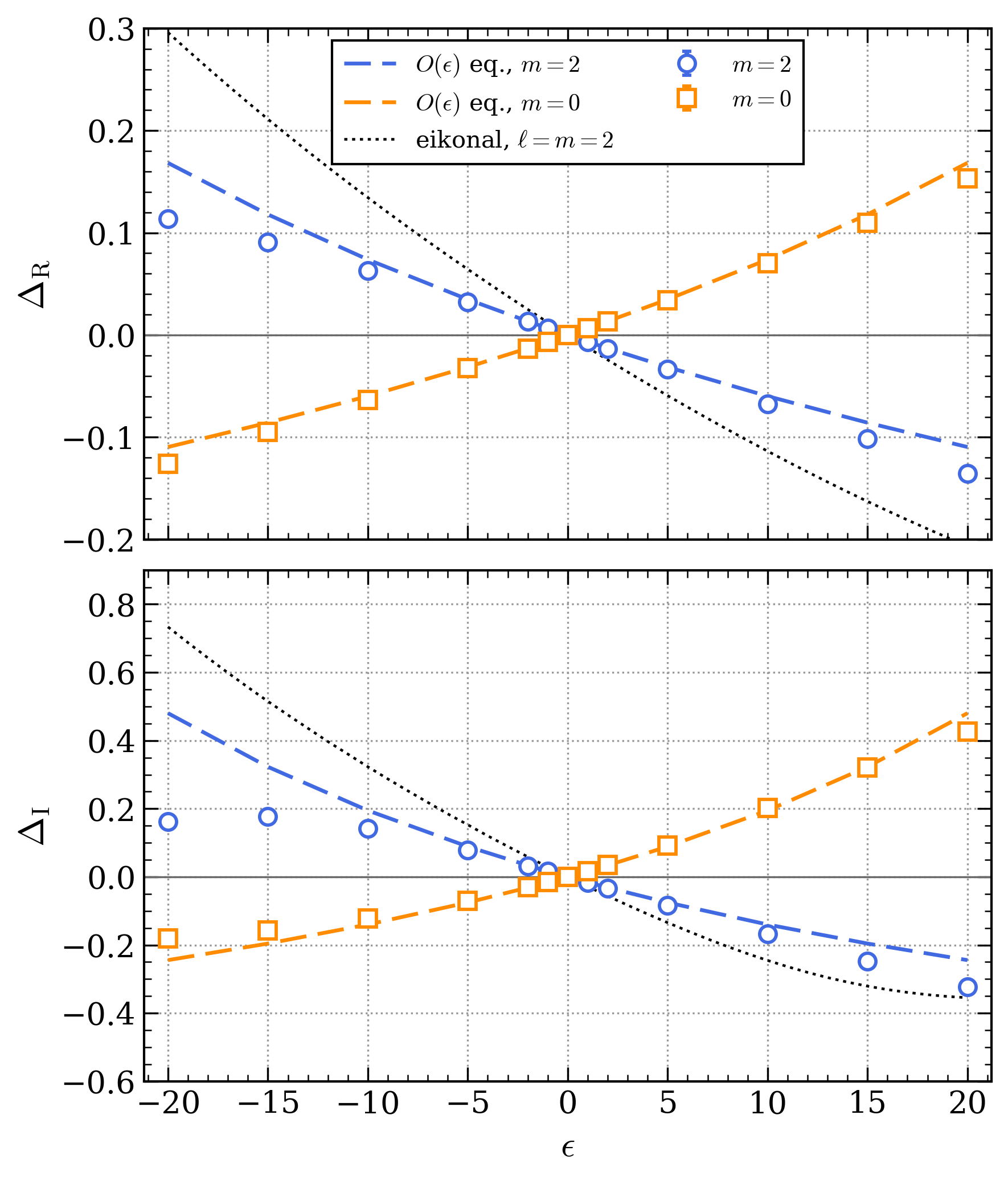}
    \caption{Relative shifts $\Delta_{\rm R}$ (top) and $\Delta_{\rm I}$ (bottom) of the $\ell=2$ fundamental mode of the Schwarzschild-quadrupole metric. Markers: values extracted from the $(2+1)$ evolution of the exact metric, with uncertainties smaller than the markers. Dashed lines of the same color: linearized equation \ref{eq:linear_eps}, solved at each $\ep$. Black dotted line: eikonal estimate for $\ell=m=2$ as discussed in Ref.~\cite{Ghosh:2023etd}.}
    \label{fig:schwquad}
\end{figure}

\emph{(iii) Large deformations of Schwarzschild:}~\ref{tab:schwquad} and \ref{fig:schwquad} show the $\ell=2$ fundamental modes for $|\ep|\le20$. The shifts from Schwarzschild ($\ep=0$) are expectedly large: for $m=2$, $\Re(\omega)$ changes by $+11.4\%$ at $\ep=-20$ and by $-13.5\%$ at $\ep=+20$, and the damping rate by $+16\%$ and $-32\%$. The extraction uncertainties nevertheless remain below $8\times10^{-6}$ for every $\ep$.

Two features distinguish the nonperturbative regime. First, the linearized equation \ref{eq:linear_eps} remains close to the full result for $m=0$ over the whole range. For $m=2$ at $\ep<0$ ($\ep >0$), however, it overestimates (underestimates) the shift of the damping rate quite significantly. The eikonal (Appendix-\ref{app:d}) estimate reproduces the sign of the trends but not their size, as expected for a low $\ell=m=2$. Second, the number of dominantly excited modes grows with $|\ep|$. The convergence criterion selects $P=4$ near $\ep=0$ but $P=6$--$10$ at large $|\ep|$, which clearly goes beyond the domain of Ref.~\cite{Ghosh:2023etd}.

\begin{figure}[t]
    \centering
    \includegraphics[width=\columnwidth]{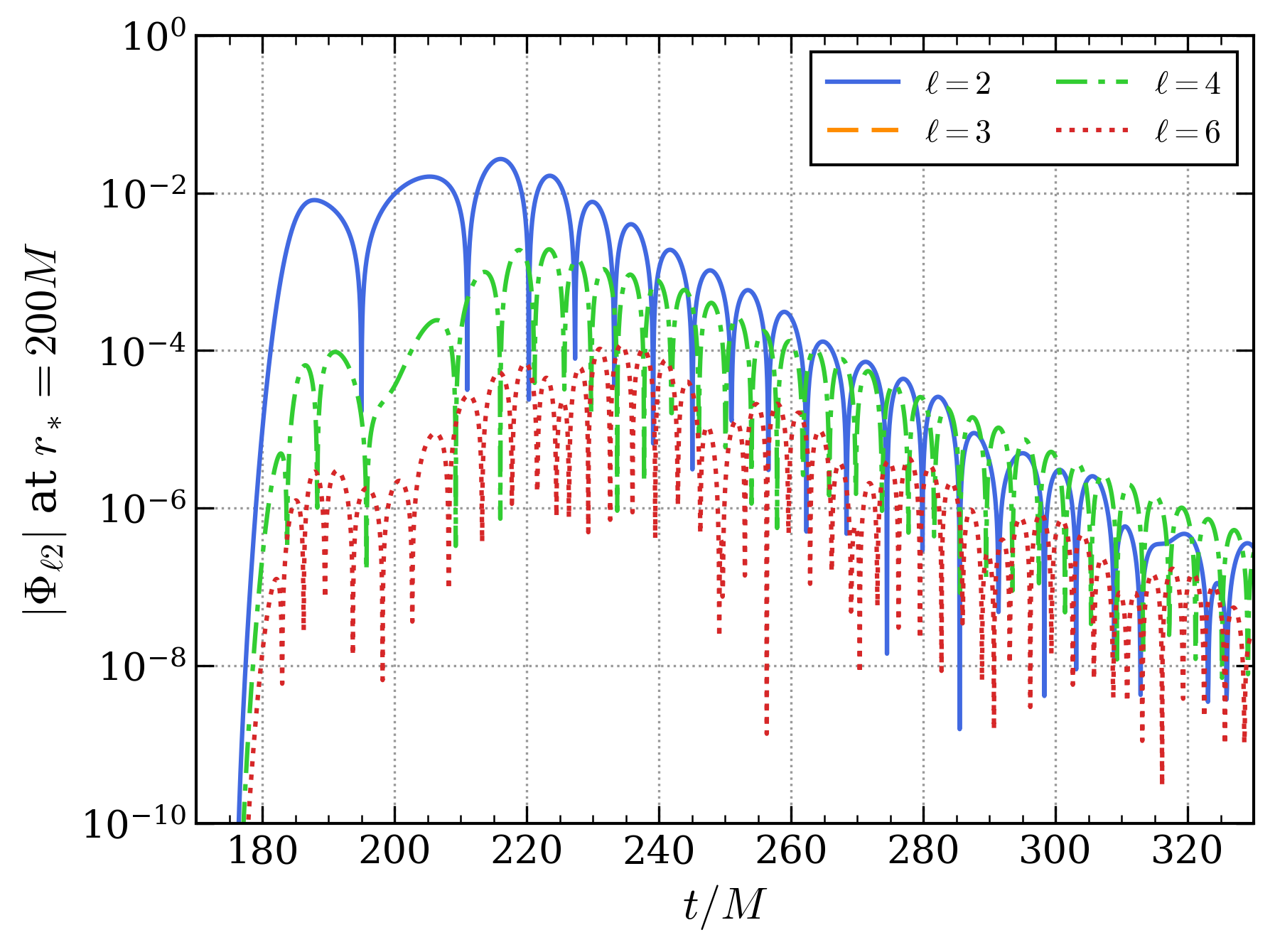}
    \caption{Multipole content (projections $|\Phi_{\ell2}|$ onto $\ell=2,3,4,6$) of the field at $\rs^{\rm p}=200M$ for the Schwarzschild-quadrupole metric with $\ep=-20$, $m=2$, excited by a pure $Y_{22}$ pulse. The deformation transfers power into $\ell=4$ and $\ell=6$; $\ell=3$ is not excited due to equatorial symmetry.}
    \label{fig:mode_content}
\end{figure}

\ref{fig:mode_content} shows how the nonseparability redistributes the field among multipoles in the most extreme case, $\ep=-20$, $m=2$. The coupling $\propto P_2(\cos\theta)$ connects $\ell$ to $\ell\pm2$ at fixed $m$, so a pure $Y_{22}$ pulse excites $\ell=4$ and, at second order, $\ell=6$. Odd $\ell$ remain at the round-off level ($\lesssim10^{-12}$ relative), as required by equatorial symmetry: $H$ and $Y_{22}$ are both even under $\theta\to\pi-\theta$, so only multipoles with $\ell+m$ even are generated.
Conversely, the $\ell=2$ projection contains, besides the fundamental pair, a weaker pair at $\pm0.7926-0.0815\,I$, with about $6\%$ of the fundamental amplitude. It continues the Schwarzschild $\ell=4$ mode $0.8674-0.0964\,I$. Its frequency decreases with $-\ep$ while that of the $\ell=2$ mode increases. This admixed mode decays more slowly than the fundamental ($|\Im(\omega)|=0.082$ against $0.112$), so it is not removed by starting the window later.

The convergence criterion of Sec.~\ref{sec:extraction_details} handles it as follows. With $P=4$, the second pair absorbs the admixed mode only approximately, the fundamental mode drifts with $t_0$ (plateau spread $1.5\times10^{-3}$); condition (a) in (vi) of \ref{sec:extraction_details} rejects it, as well as $P=6$, whose spread $3\times10^{-5}$ still exceeds $\varepsilon_{\rm tol}|\hat\omega|\approx1.1\times10^{-5}$. With $P=8$ the plateau is flat to $3\times10^{-6}$, but the estimate still changes by $1.4\times10^{-5}$ when a further pair, consistent with the $\ell=6$ family, is added. Only condition (b) detects this, and the criterion therefore selects $P=10$, with $\omega=0.538664-0.112452\,I$ and an uncertainty of $2\times10^{-6}$. A $P$ that suffices for Kerr would thus give a biased result here without any visible drift: this is the situation for which condition (b) was introduced.

\begin{table*}[t]
    \centering
    \small
    \setlength{\tabcolsep}{4.5pt}
    \resizebox{\textwidth}{!}{%
    \begin{tabular}{r|cllcccc|cllcccc}
    \toprule
     & \multicolumn{7}{c|}{$m=2$} & \multicolumn{7}{c}{$m=0$}\\
    $\ep$ & $P$ & $M\Re(\omega)$ & $-M\Im(\omega)$ & $10^6M\delta(\Re\,\omega)$ & $10^6M\delta(\Im\,\omega)$ & $\Delta_{\rm R}$ & $\Delta_{\rm I}$ & $P$ & $M\Re(\omega)$ & $-M\Im(\omega)$ & $10^6M\delta(\Re\,\omega)$ & $10^6M\delta(\Im\,\omega)$ & $\Delta_{\rm R}$ & $\Delta_{\rm I}$\\
    \midrule
    $-20$ & 10 & 0.538664 & 0.112452 & 2.4 & 1.7 & $+11.4\%$ & $+16.2\%$ & 8 & 0.422716 & 0.079334 & 1.4 & 2.0 & $-12.6\%$ & $-18.0\%$\\
    $-15$ & 8  & 0.527578 & 0.113844 & 2.6 & 3.6 & $+9.1\%$ & $+17.7\%$ & 8 & 0.437854 & 0.081600 & 0.4 & 0.6 & $-9.5\%$ & $-15.7\%$\\
    $-10$ & 6  & 0.514140 & 0.110422 & 4.2 & 5.9 & $+6.3\%$ & $+14.1\%$ & 6 & 0.452817 & 0.084947 & 1.9 & 2.0 & $-6.4\%$ & $-12.2\%$\\
    $-5$  & 6  & 0.499312 & 0.104275 & 0.8 & 1.6 & $+3.2\%$ & $+7.8\%$ & 6 & 0.467978 & 0.089884 & 0.1 & 0.1 & $-3.2\%$ & $-7.1\%$\\
    $-2$  & 6  & 0.489986 & 0.099868 & 0.7 & 0.7 & $+1.3\%$ & $+3.2\%$ & 6 & 0.477286 & 0.093763 & 0.8 & 0.4 & $-1.3\%$ & $-3.1\%$\\
    $-1$  & 4  & 0.486826 & 0.098331 & 1.8 & 4.9 & $+0.66\%$ & $+1.6\%$ & 4 & 0.480438 & 0.095226 & 2.7 & 7.2 & $-0.66\%$ & $-1.6\%$\\
    $0$   & 4  & 0.483643 & 0.096759 & 0.8 & 0.4 & --- & --- & 4 & 0.483618 & 0.096759 & 0.8 & 0.4 & --- & ---\\
    $1$   & 4  & 0.480445 & 0.095172 & 1.2 & 1.8 & $-0.66\%$ & $-1.6\%$ & 4 & 0.486831 & 0.098388 & 2.5 & 7.5 & $+0.66\%$ & $+1.7\%$\\
    $2$   & 4  & 0.477222 & 0.093576 & 2.9 & 7.8 & $-1.3\%$ & $-3.3\%$ & 6 & 0.490076 & 0.100084 & 0.7 & 0.8 & $+1.3\%$ & $+3.4\%$\\
    $5$   & 6  & 0.467495 & 0.088707 & 1.2 & 0.5 & $-3.3\%$ & $-8.3\%$ & 6 & 0.500042 & 0.105674 & 3.8 & 5.7 & $+3.4\%$ & $+9.2\%$\\
    $10$  & 6  & 0.451115 & 0.080638 & 1.5 & 0.3 & $-6.7\%$ & $-16.7\%$ & 6 & 0.517627 & 0.116307 & 7.3 & 5.0 & $+7.0\%$ & $+20.2\%$\\
    $15$  & 6  & 0.434646 & 0.072860 & 1.0 & 1.0 & $-10.1\%$ & $-24.7\%$ & 10 & 0.536810 & 0.127748 & 0.03 & 0.03 & $+11.0\%$ & $+32.0\%$\\
    $20$  & 6  & 0.418151 & 0.065551 & 1.1 & 3.8 & $-13.5\%$ & $-32.3\%$ & 10 & 0.557912 & 0.138064 & 0.2 & 0.07 & $+15.4\%$ & $+42.7\%$\\
    \bottomrule
    \end{tabular}}
    \caption{The $\ell=2$ fundamental modes of the Schwarzschild-quadrupole metric \ref{eq:schwquad}. $P$ is the selected number of modes, $\delta(\Re\,\omega)$ and $\delta(\Im\,\omega)$ are the absolute extraction uncertainties, and $\Delta_{\rm R}$, $\Delta_{\rm I}$ are the relative shifts \ref{eq:rel_shift} from the Schwarzschild value $0.4836439-0.0967588\,I$ ($\Delta_{\rm I}>0$: more strongly damped).}
    \label{tab:schwquad}
\end{table*}

\emph{(iv) Deformations of Kerr:}~For the Kerr-quadrupole metric, we compute the $\ell=m=2$ mode for $a=0.3$, $0.6$, and $0.9$ and $|\ep|\le10$, sampling $a=0.9$ in unit steps in $\ep$. At $\ep=0$ the extracted frequencies reproduce Leaver results to $9\times10^{-7}$, $1.4\times10^{-6}$, and $1.3\times10^{-5}$. \ref{tab:kerrquad_slopes} gives the linear response at $\ep=0$, which is the quantity accessible to perturbative frequency-domain calculations~\cite{Ghosh:2023etd}. Central differences with steps $0.5$ and $1$ agree to three significant digits. The sensitivity to the deformation grows with spin: per unit $\ep$, $\Re(\omega)$ decreases by $0.73\%$, $0.86\%$, and $1.07\%$, and the damping rate by $2.0\%$, $2.6\%$, and $4.6\%$, for $a=0.3$, $0.6$, and $0.9$.

\begin{table}[t]
    \centering
    \small
    \setlength{\tabcolsep}{4pt}
    \resizebox{\columnwidth}{!}{%
    \begin{tabular}{ccccc}
    \toprule
    $a/M$ & $M\,\dd\Re(\omega)/\dd\ep$ & $M\,\dd\Im(\omega)/\dd\ep$ & $\dd\ln\Re(\omega)/\dd\ep$ & $\dd\ln|\Im(\omega)|/\dd\ep$\\
    \midrule
    0.3 & $-3.909\times10^{-3}$ & $1.901\times10^{-3}$ & $-0.00728$ & $-0.0198$\\
    0.6 & $-5.280\times10^{-3}$ & $2.404\times10^{-3}$ & $-0.00855$ & $-0.0264$\\
    0.9 & $-8.336\times10^{-3}$ & $3.183\times10^{-3}$ & $-0.01066$ & $-0.0459$\\
    \bottomrule
    \end{tabular}}
    \caption{Linear response of the $\ell=m=2$ fundamental mode of the Kerr-quadrupole metric \ref{eq:kerrquad} at $\ep=0$. The derivatives are obtained from the $(2+1)$ evolutions of the exact metric by central differences, $[\omega(\ep)-\omega(-\ep)]/(2\ep)$ with $\ep=0.5$; $\ep=1$ gives the same values to three significant digits. Columns 2 and 3 give the absolute slopes, made dimensionless with $M$. The positive sign of $\dd\Im(\omega)/\dd\ep$ means that $\Im(\omega)<0$ moves towards zero, i.e., the mode becomes less damped as $\ep$ increases. Columns 4 and 5 give the fractional changes of the oscillation frequency and of the damping rate per unit $\ep$, i.e., the slopes of the relative shifts $\Delta_{\rm R}$ and $\Delta_{\rm I}$ of \ref{eq:rel_shift} at $\ep=0$, with $\dd\ln|\Im(\omega)|/\dd\ep=(\dd\Im(\omega)/\dd\ep)/\Im(\omega)$. For example, at $a=0.9$ a unit increase of $\ep$ lowers $\Re(\omega)$ by $1.07\%$ and the damping rate by $4.6\%$. The reference values at $\ep=0$ are the Kerr frequencies listed in \ref{tab:kerrquad}. These slopes are the quantities that a linear-in-$\ep$ frequency-domain calculation~\cite{Ghosh:2023etd} would provide. For $a\to0$, the slopes connect smoothly to the Schwarzschild-quadrupole values of \ref{tab:slopes}.}
    \label{tab:kerrquad_slopes}
\end{table}

\begin{figure}[t]
    \centering
    \includegraphics[width=\columnwidth]{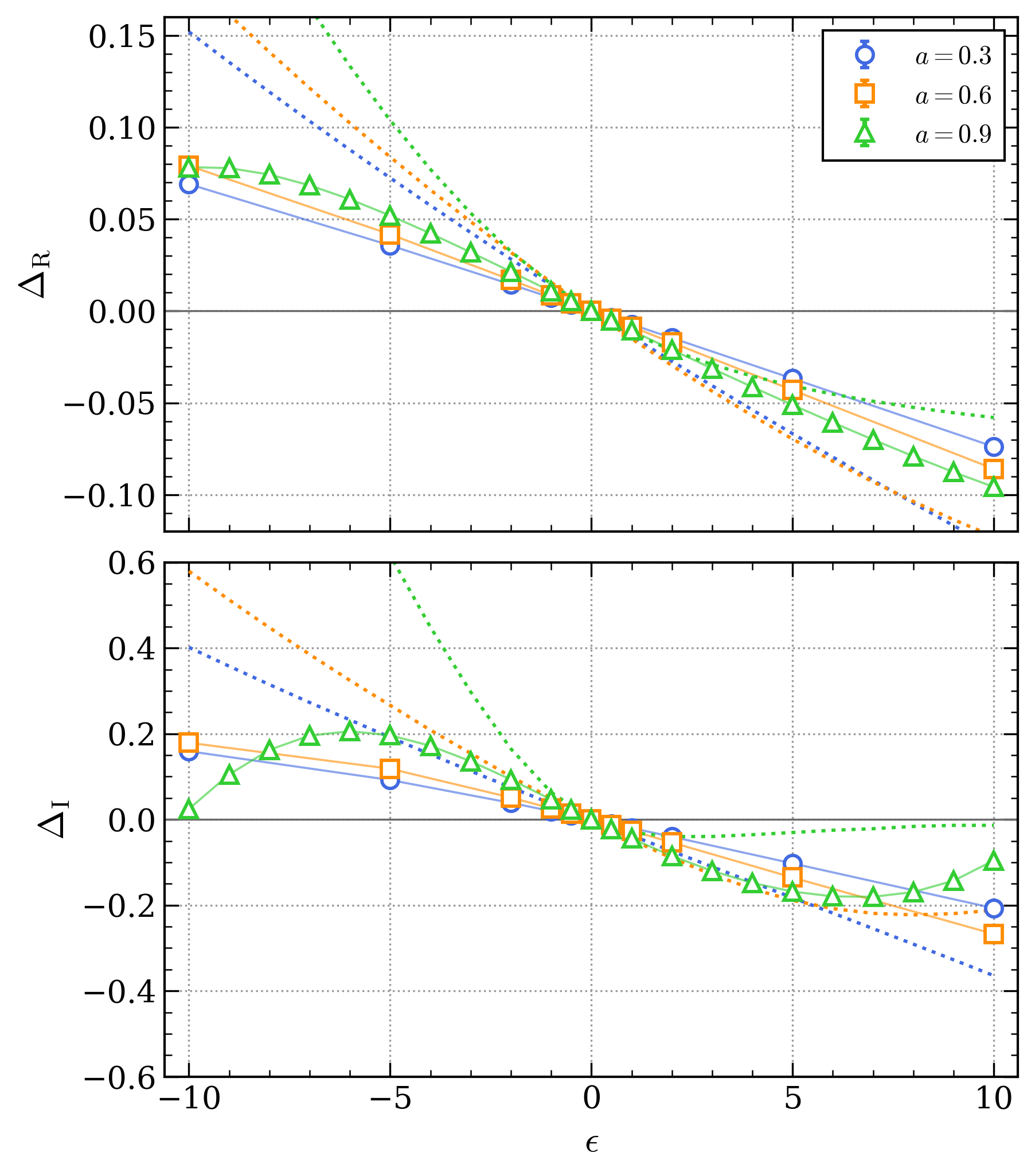}
    \caption{Relative shifts $\Delta_{\rm R}$ (top) and $\Delta_{\rm I}$ (bottom) of the $\ell=m=2$ fundamental mode of the Kerr-quadrupole metric for $a=0.3$, $0.6$, and $0.9$. Markers: values extracted from the $(2+1)$ evolutions, connected by thin guiding lines. Dotted lines of the same color: eikonal estimate.}
    \label{fig:kerrquad}
\end{figure}

At finite $\ep$, the behavior is no longer linear (\ref{tab:kerrquad} and \ref{fig:kerrquad}). $\Re(\omega)$ still decreases almost linearly with $\ep$ at all spins. For $a=0.9$, however, the damping rate is not monotonic in $\ep$. It increases by up to $21\%$, reaching a maximum near $\ep\approx-6$, and decreases by up to $18\%$, reaching a minimum near $\ep\approx+6.5$, before turning back. The dense sampling shows that this is a smooth turnover of a single mode, not a jump between mode branches. The eikonal estimate reproduces the slopes at small $|\ep|$ but not this turnover. Neither the turnover nor the magnitude of the shifts at $|\ep|\gtrsim5$ is accessible to a linear-in-$\ep$ calculation.

\begin{table}[t]
    \centering
    \small
    \setlength{\tabcolsep}{3pt}
    \resizebox{\columnwidth}{!}{%
    \begin{tabular}{rrcllrr}
    \toprule
    $a/M$ & $\ep$ & $P$ & $M\Re(\omega)$ & $-M\Im(\omega)$ & $\Delta_{\rm R}$ & $\Delta_{\rm I}$\\
    \midrule
    0.3 & $-10$ & 8 & 0.574067 & 0.111098 & $+6.9\%$ & $+15.9\%$\\
        & $-5$  & 6 & 0.556149 & 0.104667 & $+3.6\%$ & $+9.2\%$\\
        & $5$   & 6 & 0.517216 & 0.086015 & $-3.7\%$ & $-10.2\%$\\
        & $10$  & 6 & 0.497312 & 0.076007 & $-7.4\%$ & $-20.7\%$\\
    \midrule
    0.6 & $-10$ & 8 & 0.666178 & 0.107577 & $+7.9\%$ & $+17.9\%$\\
        & $-5$  & 6 & 0.643119 & 0.102049 & $+4.2\%$ & $+11.8\%$\\
        & $5$   & 6 & 0.590759 & 0.078888 & $-4.3\%$ & $-13.5\%$\\
        & $10$  & 4 & 0.564290 & 0.066863 & $-8.6\%$ & $-26.7\%$\\
    \midrule
    0.9 & $-10$ & 6 & 0.842837 & 0.070990 & $+7.8\%$ & $+2.5\%$\\
        & $-6$  & 6 & 0.829166 & 0.083555 & $+6.1\%$ & $+20.6\%$\\
        & $-3$  & 4 & 0.806633 & 0.078712 & $+3.2\%$ & $+13.6\%$\\
        & $3$   & 6 & 0.757159 & 0.060979 & $-3.1\%$ & $-12.0\%$\\
        & $7$   & 6 & 0.726883 & 0.056791 & $-7.0\%$ & $-18.0\%$\\
        & $10$  & 8 & 0.706776 & 0.062671 & $-9.6\%$ & $-9.6\%$\\
    \bottomrule
    \end{tabular}}
    \caption{Selected $\ell=m=2$ fundamental modes of the Kerr-quadrupole metric \ref{eq:kerrquad}, with relative shifts \ref{eq:rel_shift} from Kerr at the same spin. The Kerr references (Leaver) are $M\omega^{\rm ref}=0.5369792-0.0958385\,I$, $0.6173637-0.0912454\,I$, and $0.7816383-0.0692893\,I$ for $a=0.3$, $0.6$, and $0.9$. The extraction uncertainties are below $1.3\times10^{-5}$ for all entries. For $a=0.9$ the damping rate turns over near $\ep\approx-6$ and $\ep\approx+6.5$.}
    \label{tab:kerrquad}
\end{table}

\emph{(v) Discretization error:}~The extraction uncertainties above do not include the discretization error. We estimate it by repeating the most extreme cases with $N_\theta=32$ and with $\delta\rs=M/8$ (\ref{tab:budget}). Halving $\delta\rs$ changes the frequencies by $\lesssim10^{-7}$, so the spread comes almost entirely from $N_\theta$. It is $\lesssim2\times10^{-6}$ in $\Re(\omega)$ for $|m|=2$ and up to $1.8\times10^{-5}$ in $\Im(\omega)$ for the strongly deformed $m=0$ case. This is comparable to, or larger than, the extraction uncertainty, and it is still three to four orders of magnitude below the shifts of the cases quoted in \ref{tab:schwquad} and \ref{tab:kerrquad}.

\begin{table}[t]
    \centering
    \small
    \setlength{\tabcolsep}{4pt}
    \resizebox{\columnwidth}{!}{%
    \begin{tabular}{lcccc}
    \toprule
    Case & $10^6M\,{\rm sp}(\Re\,\omega)$ & $10^6M\,{\rm sp}(\Im\,\omega)$ & $10^6M\delta(\Re\,\omega)$ & $10^6M\delta(\Im\,\omega)$\\
    \midrule
    SQ, $\ep=+20$, $m=2$ & 1.9 & 1.3 & 1.1 & 3.8\\
    SQ, $\ep=-20$, $m=2$ & 0.3 & 4.4 & 2.4 & 1.7\\
    SQ, $\ep=+20$, $m=0$ & 1.4 & 17.7 & 0.2 & 0.1\\
    KQ, $a=0.9$, $\ep=+10$ & 1.2 & 2.3 & 0.4 & 0.4\\
    KQ, $a=0.9$, $\ep=-10$ & 8.2 & 10.3 & 4.9 & 5.5\\
    \bottomrule
    \end{tabular}}
    \caption{Discretization error compared with the extraction uncertainty, at the largest deformations. For each case the same mode is computed in three evolutions that differ only in resolution: the default grid ($N_\theta=24$, $\delta\rs=M/4$), a finer angular grid ($N_\theta=32$), and a finer radial grid ($\delta\rs=M/8$). ${\rm sp}(\Re\,\omega)\equiv\max\Re(\omega)-\min\Re(\omega)$ over these three runs, and likewise ${\rm sp}(\Im\,\omega)$; it estimates the discretization error. $\delta(\Re\,\omega)$ and $\delta(\Im\,\omega)$ are the reference-free extraction uncertainties of Sec.~\ref{sec:extraction_details}~(vi) for the default run. All four quantities are absolute, made dimensionless with $M$, and multiplied by $10^6$. SQ: Schwarzschild-quadrupole ($\ell=2$); KQ: Kerr-quadrupole ($\ell=m=2$).}
    \label{tab:budget}
\end{table}
\subsubsection{The first overtone}
\label{sec:res_overtone}
The same evolutions also contain the first overtone ($n=1$), which decays much faster than the fundamental mode. We extract it without a reference, with the following modifications of the procedure of Sec.~\ref{sec:extraction_details}:
\begin{itemize}
\item \emph{Mode selection:} in each fit, the overtone is the most energetic remaining physical mode with $|\Im(\omega)|>1.5\,|\Im(\omega_0)|$. This damping cut is a heuristic. It exploits the fact that, near the eikonal limit (Appendix-\ref{app:d}), the first overtone is about three times more damped than the fundamental mode ($\Im\omega\propto (n+1/2)$; 3.0--3.1 for Kerr), while the fundamental modes of the admixed $\ell\pm2$ families are damped at a similar rate as $\omega_0$ (ratios $0.7$--$1.0$ in our runs). Varying the cut between $1.2$ and $2.5$ leaves the extracted overtone unchanged for all Kerr runs and for all deformed cases in which the calibrated uncertainty is below a few per cent. It changes the result only where we already regard the overtone as unreliable, e.g., the Schwarzschild-quadrupole metric with $m=2$ at $\ep=-20$.
\item \emph{Window starts:} the plateau is sought over earlier starts, $t_0\in[205M,271M]$, as a too late start will lose the overtone due to its high damping.
\item \emph{Number of modes:} $P\in\{10,12,14\}$, because the overtone carries only a small fraction of the energy and is otherwise absorbed into neighbouring components.
\end{itemize}
Unlike the fundamental mode, the overtone estimates do not converge in $P$ to within $\varepsilon_{\rm tol}$. The overtone carries little energy, and each added pair of poles absorbs part of the remaining signal near it, so its plateau value still shifts between $P=10$, 12 and 14. For each $P$ we determine the plateau as in Sec.~\ref{sec:extraction_details}, i.e., the $W=8$ consecutive starts over which the overtone scatters least, and record its mean $\hat\omega_{1,P}$ and its spread, the standard deviation over those starts. We adopt the value at the largest model order, $\hat\omega_1=\hat\omega_{1,14}$, which uses the most complete model of the signal. For Kerr it is closer to Leaver's value than the $P=10$ estimate in 38 of the 50 runs. Its uncertainty is the larger of two terms, evaluated separately for the real and imaginary parts: the plateau spread at $P=14$, which measures the sensitivity to the window start, and the full range of $\hat\omega_{1,P}$ over $P\in\{10,12,14\}$, which measures the sensitivity to the model order. Both terms reflect the same unmodelled signal content, so we take the larger rather than adding them. The second term dominates in 40 of the 50 Kerr runs; for $a=0.9$, $m=2$, for example, the plateau spread at $P=14$ is $\sim5\times10^{-6}$, while the estimates vary by $1.2\times10^{-4}$ in $\Re(\omega_1)$ across $P$.

\begin{figure}[t]
    \centering
    \includegraphics[width=\columnwidth]{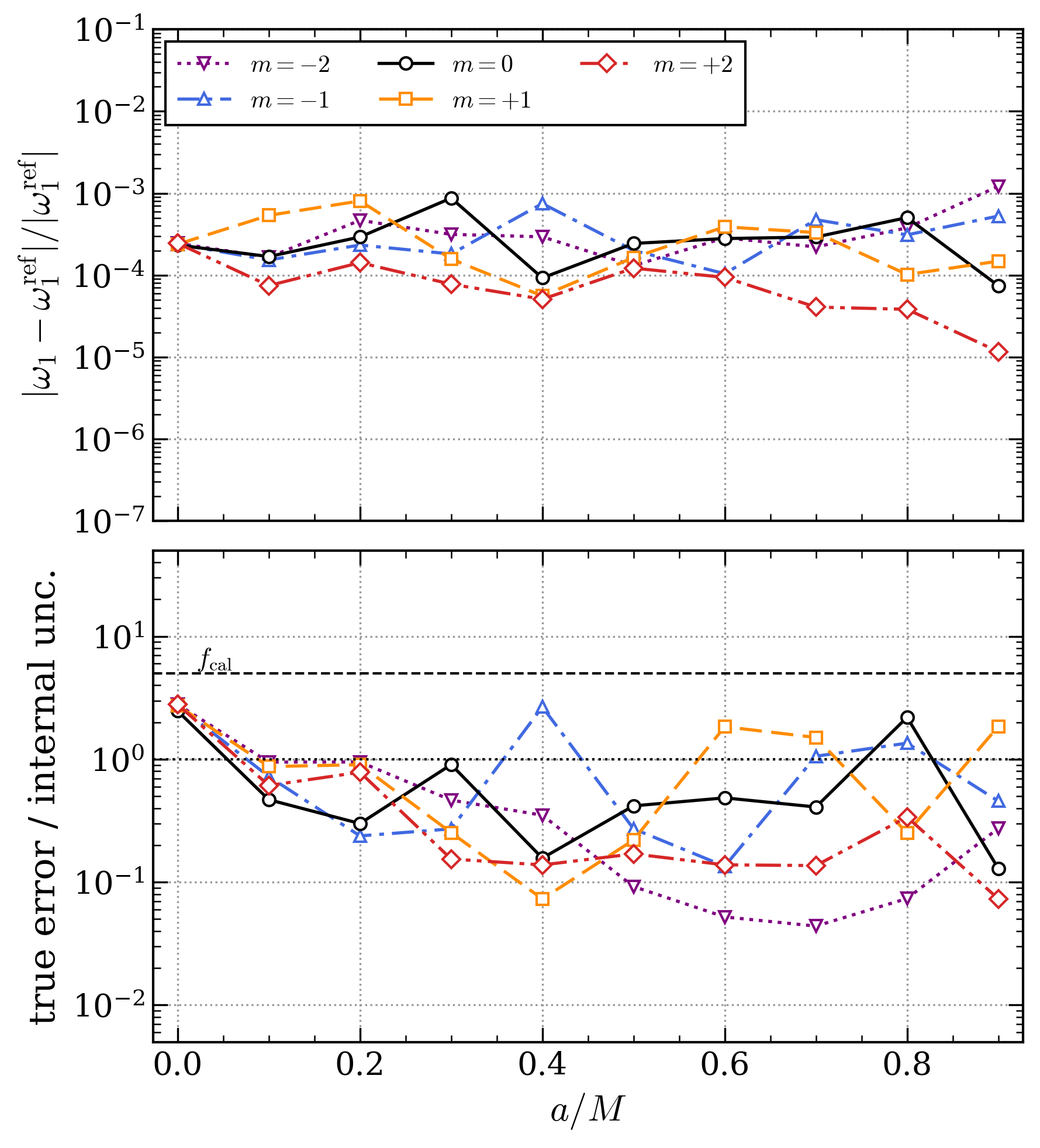}
    \caption{First overtone ($n=1$) of Kerr, $\ell=2$, for $a/M=0$--$0.9$ and all $m$. At $a=0$ the five values of $m$ describe the same Schwarzschild mode and coincide. \emph{Top:} relative error with respect to Leaver's value. It ranges from $4\times10^{-6}$ (co-rotating mode at $a=0.9$, $m=2$) to $1.2\times10^{-3}$, with a median of $2.3\times10^{-4}$. \emph{Bottom:} ratio of this true error, obtained from Leaver's value, to the internal relative uncertainty. A ratio below one (dotted line) means that the internal uncertainty covers the true error. A ratio above one means that it underestimates the error, by the factor shown. The ratio has a median of $0.43$ and is below one in 38 of the 50 runs. It exceeds two in seven runs, including the Schwarzschild case ($\approx2.5$--$2.8$), where the plateau is flat but biased as a whole, and reaches at most $4.1$ ($a=0.8$, $m=0$). The calibration factor $f_{\rm cal}=5$ shown in dashed black line marks the smallest round number above all points. The internal uncertainty is multiplied by this factor for the deformed metrics.}
    \label{fig:overtone_kerr}
\end{figure}

\begin{table*}[t]
    \centering
    \small
    \setlength{\tabcolsep}{8pt}
    \begin{tabular}{rrll|llcc}
    \toprule
     & & \multicolumn{2}{c|}{extracted} & \multicolumn{2}{c}{Leaver} & & \\
    $a/M$ & $m$ & $M\Re(\omega_1)$ & $-M\Im(\omega_1)$ & $M\Re(\omega_1^{\rm ref})$ & $-M\Im(\omega_1^{\rm ref})$ & rel.\ error & err./unc.\\
    \midrule
    0.0 & $0$  & 0.46389 & 0.29573 & 0.46385 & 0.29560 & $2.3\times10^{-4}$ & 2.5\\
    0.3 & $2$  & 0.52123 & 0.29144 & 0.52118 & 0.29145 & $7.7\times10^{-5}$ & 0.15\\
    0.6 & $-1$ & 0.42930 & 0.28947 & 0.42927 & 0.28950 & $1.0\times10^{-4}$ & 0.13\\
    0.6 & $2$  & 0.60673 & 0.27596 & 0.60667 & 0.27599 & $9.1\times10^{-5}$ & 0.13\\
    0.8 & $0$  & 0.49031 & 0.27222 & 0.49060 & 0.27224 & $5.2\times10^{-4}$ & 4.1\\
    0.9 & $-2$ & 0.35927 & 0.28987 & 0.35971 & 0.28956 & $1.2\times10^{-3}$ & 0.27\\
    0.9 & $0$  & 0.49757 & 0.26181 & 0.49759 & 0.26177 & $7.0\times10^{-5}$ & 0.12\\
    0.9 & $2$  & 0.77768 & 0.20801 & 0.77768 & 0.20801 & $3.6\times10^{-6}$ & 0.02\\
    \midrule
    \multicolumn{6}{l}{All 50 runs: median / max} & $2.3\times10^{-4}$ / $1.2\times10^{-3}$ & 0.43 / 4.1\\
    \bottomrule
    \end{tabular}
    \caption{First overtone ($n=1$) of Kerr, $\ell=2$. Of the 50 runs ($a/M=0,0.1,\ldots,0.9$; $m=0,\pm1,\pm2$), we list a selection. It covers the Schwarzschild case ($a=0$, where all $m$ coincide), co-rotating ($m>0$), counter-rotating ($m<0$) and axisymmetric modes from low to high spin, and the extreme cases: the smallest relative error ($a=0.9$, $m=2$), the largest relative error ($a=0.9$, $m=-2$), and the largest ratio of true error to uncertainty ($a=0.8$, $m=0$), which sets the calibration factor $f_{\rm cal}$. All 50 runs are shown in \ref{fig:overtone_kerr}, and the last row gives the median and maximum over them. Columns 3--4 give the frequencies extracted without a reference, and columns 5--6 Leaver's values. ``rel.\ error'' is $|\omega_1-\omega_1^{\rm ref}|/|\omega_1^{\rm ref}|$. ``err./unc.'' is the ratio of this error to the internal relative uncertainty, before calibration. A value above unity means that the internal uncertainty underestimates the true error (Sec.~\ref{sec:results}~(ii)).}
    \label{tab:overtone}
\end{table*}

For Kerr, the 50 runs of Sec.~\ref{sec:res_kerr} give the overtone with a median relative error of $2.3\times10^{-4}$ and a maximum of $1.2\times10^{-3}$, compared with Leaver's values (\ref{tab:overtone} and \ref{fig:overtone_kerr}). This is about $10$--$100$ times less accurate than the fundamental mode, in line with the scaling $\|\mathbf E\|_2/\varsigma_P$ of Appendix~\ref{app:c}: the overtone carries a much smaller singular value. The most accurate case is the co-rotating mode at high spin ($a=0.9$, $m=2$: $4\times10^{-6}$). Its overtone is the least damped, so it stays above the noise floor longest and forms a genuine plateau.

The internal uncertainty of the overtone is not always conservative. It measures how much the estimate changes with the window start (plateau spread) and with the model order (range over $P$), but not a bias of the plateau as a whole. Such a bias arises because the overtone is visible only for $t_0\simeq220$--$255M$, between the prompt response and the noise floor. Within this interval the estimate wanders at the $10^{-4}$ level instead of settling, and the selected plateau is merely its locally flattest part, the same for all three model orders. For Schwarzschild, for example, the plateau is very flat and the three model orders agree, yet $\Im(\omega_1)$ differs from Leaver's value by $1.2\times10^{-4}$. This difference is unchanged under angular ($N_\theta=24$--$48$) and radial refinement, so it is a property of the extraction, not of the evolution.

\begin{figure*}[t]
    \centering
    \includegraphics[width=\textwidth]{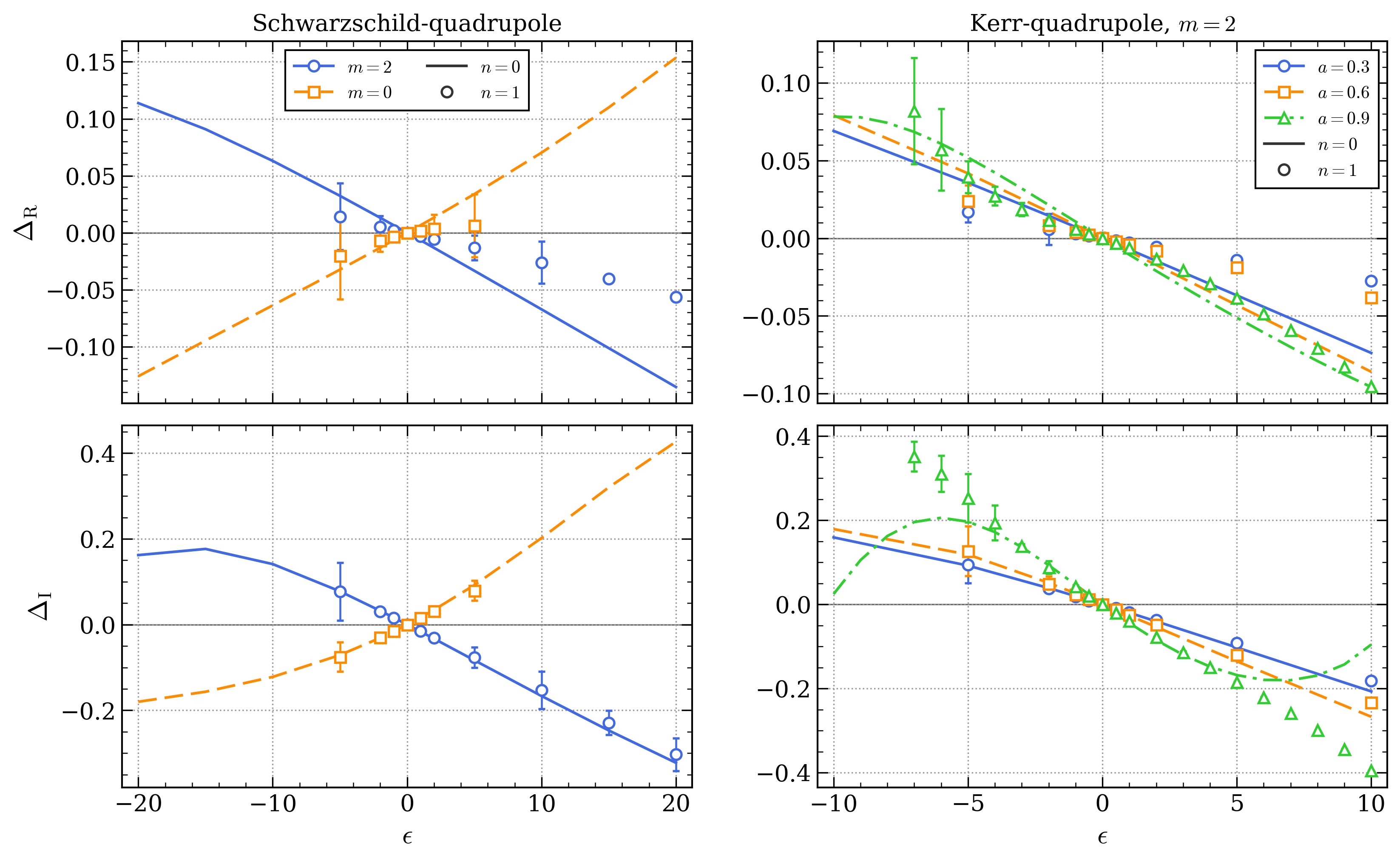}
    \caption{Relative shifts $\Delta_{\rm R}$ (top) and $\Delta_{\rm I}$ (bottom) using \ref{eq:rel_shift}, of the first overtone ($n=1$, markers with calibrated error bars) and of the fundamental mode ($n=0$, lines of the same colour), for the Schwarzschild-quadrupole metric (left; $m=2$ and $0$) and the Kerr-quadrupole metric (right; $\ell=m=2$, $a=0.3$, $0.6$, $0.9$). All values are extracted from the $(2+1)$ evolutions; the references are the Schwarzschild or Kerr values at the same spin. Only overtones with a calibrated relative uncertainty below $5\%$ are shown. This excludes $m=2$ at $\ep\le-10$ and $m=0$ at $|\ep|\ge10$ for the Schwarzschild-quadrupole metric, and $\ep=-10$ for $a=0.3$ and $0.6$ and $\ep\le-8$ for $a=0.9$ for the Kerr-quadrupole metric. The overtone follows the fundamental mode in $\Delta_{\rm I}$, while its $\Delta_{\rm R}$ is smaller by a factor of $0.3$–$0.5$; for $a=0.9$ the two differ in $\Delta_{\rm I}$.}
    \label{fig:overtone_deformed}
\end{figure*}

To quantify this, we use the Kerr runs as a calibration set and apply the reliability test of Sec.~\ref{sec:results}~(ii). Here it is meaningful, because the discretization error of the overtone is small compared with its extraction error: the Schwarzschild offset above does not change under refinement. For each run we compute the ratio of the true error, obtained from Leaver's value, to the internal relative uncertainty (last column of \ref{tab:overtone}, and bottom panel of \ref{fig:overtone_kerr}). The ratio has a median of $0.43$. It exceeds unity in 12 of the 50 runs, exceeds $2$ in seven, including all five Schwarzschild runs ($2.5$--$2.8$), and reaches at most $4.1$ ($a=0.8$, $m=0$). We therefore define the \emph{calibrated uncertainty} of the overtone as the internal uncertainty multiplied by a factor $f_{\rm cal}=5$, the smallest round number that covers all Kerr runs. In relative terms,
\begin{equation}\label{eq:unc_cal}
    \delta_1^{\rm cal}\equiv f_{\rm cal}\,\delta_1,\qquad
    \delta_1\equiv\frac{\big[\delta(\Re\,\omega_1)^2+\delta(\Im\,\omega_1)^2\big]^{1/2}}{|\hat\omega_1|},
\end{equation}
where $\delta(\Re\,\omega_1)$ and $\delta(\Im\,\omega_1)$ are the internal uncertainties of the real and imaginary parts defined above, and $\hat\omega_1$ is the extracted overtone. The internal relative uncertainty $\delta_1$ is the quantity used in the ratio ``err./unc.'' of \ref{tab:overtone}. The calibrated relative uncertainty $\delta_1^{\rm cal}$, quoted in per cent, is the quantity used for the $5\%$ reliability threshold below. Leaver's values enter only this one-time determination of $f_{\rm cal}$. For the deformed metrics, the calibrated uncertainty is $f_{\rm cal}$ times the internal uncertainty of each run, and no reference value is used. The underlying assumption, that the internal uncertainty underestimates the true error by no more than for Kerr, is plausible because the overtone is extracted in the same way and over the same window starts.

For the deformed metrics (\ref{fig:overtone_deformed}), the overtone at $\ep=0$ reproduces Leaver's values to between $4\times10^{-6}$ and $1.4\times10^{-4}$. At leading eikonal order, $\omega\simeq\ell\Omega_{\rm LR}-I(n+1/2)\lambda$ ($\Omega_{\rm LR}$ and $\lambda$ are the light-ring angular frequency and Lyapunov exponent, see Appendix-\ref{app:d}), so the relative shifts $\Delta_{\rm R}$ and $\Delta_{\rm I}$ would be the same for all $n$. This holds for the damping rate but not for the oscillation frequency. For the Schwarzschild-quadrupole metric (both $m$) and for the Kerr-quadrupole metric with $a=0.3$ and $0.6$, $\Delta_{\rm I}$ of the overtone agrees with that of the fundamental mode to within $\sim15\%$ of the shift, while $\Delta_{\rm R}$ is consistently smaller, by a factor of $0.3$--$0.5$. For example, for the Schwarzschild-quadrupole metric with $m=2$ at $\ep=+20$, the overtone has $\Delta_{\rm I}=-30\%$ against $-32\%$ for the fundamental mode, but $\Delta_{\rm R}=-5.6\%$ against $-13.5\%$. The rapidly rotating case $a=0.9$ behaves differently: here $\Delta_{\rm R}$ is similar for both modes, but $\Delta_{\rm I}$ is not. At $\ep=-7$ the overtone damping rate increases by $35\%$, against $20\%$ for the fundamental mode. At $\ep=+10$ it decreases by $40\%$, against $10\%$. The overtone does not show the turnover of the damping rate found for the fundamental mode at $\ep>0$ of the Kerr-quadrupole metric.

The extraction degrades where the overtone becomes strongly damped. The calibrated uncertainty exceeds $5\%$ for the Schwarzschild-quadrupole metric with $m=0$ at $|\ep|\ge10$ and with $m=2$ at $\ep\le-10$, and for the Kerr-quadrupole metric at $\ep=-10$ for $a=0.3$ and $0.6$ and at $\ep\le-8$ for $a=0.9$. For $m=2$ at $\ep\le-10$ and for $a=0.9$ at $\ep\le-8$, the selected mode is moreover no longer continuously connected to the Kerr overtone. We therefore regard overtone frequencies as reliable only where their calibrated uncertainty is below $5\%$, and show only those in \ref{fig:overtone_deformed}.


\subsection{Late-time tails} \label{sec:res_tails}
At late times the ringdown gives way to a power-law tail\footnote{Here, we write $t$ instead of $\ts$ to simplify the notation. This is unambiguous for the illustrative examples considered below, which all have $F_t=0$ and hence $\ts=t$. In general, $t$ should be replaced by $\ts$. At a fixed probe the two differ only by the constant $F_t(\rs^{\rm p},\thetas)$, which does not affect the QNM frequencies or the asymptotic tail exponents, but does affect finite-time quantities such as $u$ and $v$ below.\label{fn:tstar}}, $|\Phi_\ell|\propto t^{-p_\infty}$. For Schwarzschild, compact initial data in a single $Y_{\ell m}$ give Price's law, $p_\infty=2\ell+3$~\cite{Price:1971fb,Gundlach:1993tp}. In Kerr, rotation couples multipoles of the same $m$ and parity, and an initial multipole $\ell'$ excites all $\ell$. The asymptotic exponents then follow~\cite{Hod:1999rx,Burko:2010zj,Zenginoglu:2012us}:
\begin{itemize}
\item $p_\infty=\ell'+\ell+1$ for $\ell<\ell'$;
\item $p_\infty=\ell'+\ell+3$ for $\ell\ge\ell'$.
\end{itemize}
For $\ell\ge\ell'>\ell_{\min}$, where $\ell_{\min}$ is the lowest multipole allowed by $m$ and parity, there is a second route to excite $\ell$. The initial multipole first excites $\ell_{\min}$, which has the slowest tail, and this component in turn feeds $\ell$ through the same coupling. Zengino\u{g}lu, Khanna, and Burko (ZKB)~\cite{Zenginoglu:2012us} showed that this channel, $\ell'\to\ell_{\min}\to\ell$, gives the slower decay $p_\infty=\ell'+\ell+1$, whereas the direct route gives $\ell'+\ell+3$, the earlier rule. For $\ell'=\ell=2$, $m=0$ ($\ell_{\min}=0$), the channel is $2\to0\to2$, which gives $t^{-5}$ (ZKB) instead of $t^{-7}$ (earlier rule).

The asymptotic tail is not reached at the probe used for the QNMs. At late times, the field at fixed $\rs$ depends separately on the retarded and advanced times, $u=t-\rs$ and $v=t+\rs$. For Schwarzschild, where each multipole decays independently, it follows the intermediate form $\Phi_\ell\propto u^{-(\ell+2)}v^{-(\ell+1)}$~\cite{Gundlach:1993tp}, whose local index,
\begin{equation}\label{eq:local_index}
    p(t)\equiv-\frac{\dd\ln|\Phi_\ell|}{\dd\ln t}=\frac{(\ell+2)\,t}{t-\rs}+\frac{(\ell+1)\,t}{t+\rs},
\end{equation}
approaches Price's value $2\ell+3$ only for $t\gg\rs$, with corrections of $\mathcal O(\rs/t)$. With mode coupling (Kerr and the quadrupolar metrics), the exponents of $u$ and $v$ are no longer $\ell+2$ and $\ell+1$, and for the quadrupolar metrics they are not known. We therefore assume only the structure $\Phi_\ell\propto u^{-\alpha}v^{-\beta}$, which gives
\begin{equation}\label{eq:local_index_fit}
    p(t)=\frac{\alpha\,t}{t-\rs}+\frac{\beta\,t}{t+\rs} \implies p_\infty=\alpha+\beta .
\end{equation}
We define the asymptotic exponent as $p_\infty\equiv\lim_{t\to\infty}p(t)$ at fixed $\rs$. For $\ell=2$ in Schwarzschild at the QNM probe, $\rs^{\rm p}=200M$, \ref{eq:local_index} gives $p=9.7$ at $t=420M$ and $8.3$ at $t=600M$. A global power-law fit over this interval returns an exponent of $8.56$ instead of $7$. This bias is purely kinematic and decreases only slowly with $t$: even at $t=1000M$, \ref{eq:local_index} gives $p=7.5$. We therefore make three changes for the tail runs:
\begin{itemize}
\item \emph{Probes close to the BH.} We record the field at $\rs=30M$ and $100M$. At $t=600M$, \ref{eq:local_index} then gives $p=7.07$ and $7.37$ for $\ell=2$, respectively.
\item \emph{Longer, coarser evolutions.} We evolve to $T=1000M$. Since the grid must grow with $T$ to keep the boundaries causally disconnected from the probes, we compensate by using $\delta\rs=M/2$. The tail is a low-frequency signal and is insensitive to this coarsening: $p_\infty$ changes by $2\times10^{-3}$.
\item \emph{Fit of the local index.} We fit the numerical $p(t)$ with \ref{eq:local_index_fit}, with $\alpha$ and $\beta$ as free parameters, and report $p_\infty=\alpha+\beta$. This removes the leading $\mathcal O(\rs/t)$ corrections without assuming the values of the individual exponents. For the coupled cases, \ref{eq:local_index_fit} is an assumption. It is supported by the quality of the fits and by the agreement of $p_\infty$ between the two probes, whose values of $\rs/t$ differ by a factor of three. The uncertainty is the spread of $p_\infty$ over fit windows.
\end{itemize}
Finally, the tails require a different way of separating the multipoles than the QNMs. Different multipoles decay at very different rates: for Kerr with $\ell'=2$, $m=0$, the ratio of the $\ell=0$ ($t^{-3}$) to the $\ell=2$ ($t^{-7}$) component grows as $t^{4}$. At $a=0.9$ and $\rs=30M$ it reaches $|\Phi_0|/|\Phi_2|\approx2\times10^3$ at $t=1000M$ and $2\times10^4$ at $t=1800M$. The quadrature projection used for the QNMs is not exactly orthogonal on the uniform $\theta$ grid: with $N_\theta=24$, Simpson's rule leaks a fraction $3.7\times10^{-5}$ of $Y_{00}$ into the $Y_{20}$ projection. This is negligible during the ringdown, but multiplied by the growing ratio it contaminates $\Phi_2$ by $6.5\%$ at $t=1000M$ and $65\%$ at $t=1800M$. Since the contamination decays as $t^{-3}$, it mimics a slower tail: the local index of $\ell=2$ drifts from $7.04$ at $t=600M$ to $5.49$ at $t=1800M$, which would be indistinguishable from the onset of the ZKB channel.

We therefore determine all multipoles at once, by fitting the angular profile at the probe with $\sum_{\ell=|m|}^{\ell_{\max}}c_\ell(t)\,Y_{\ell m}(\theta)$, with $\ell_{\max}=\min(N_\theta/2,12)$. The coefficients minimize the squared residual summed over the grid points with weight $\sin\theta_i$. This weight accounts for the area each point represents on the sphere, so that the sum approximates the integral $\int|\text{residual}|^2\,\dd\Omega$. A quadrature computes each coefficient separately, as an inner product with $Y_{\ell m}$. On the grid, this inner product overlaps slightly with the other harmonics, so $c_2$ picks up a fraction of $c_0$. The least-squares fit determines all coefficients simultaneously and accounts for this overlap: a profile that consists of $\ell\le\ell_{\max}$ components is decomposed exactly, irrespective of their relative size. With this fit, the local index of $\ell=2$ remains at $7.04$--$7.10$ over the same interval. The only residual error is aliasing from multipoles above $\ell_{\max}$, which decay much faster than those of interest and are negligible in the tail.

\begin{table*}[t]
    \centering
    \small
    \setlength{\tabcolsep}{9pt}
    \begin{tabular}{lccccc}
    \toprule
    Background, initial data & $\ell$ & $p_\infty$ ($30M$) & $p_\infty$ ($100M$) & ZKB & earlier rule\\
    \midrule
    Schwarzschild, $\ell'=0$ & 0 & $2.990(3)$ & $2.963(10)$ & 3 & 3\\
    Schwarzschild, $\ell'=1$ & 1 & $4.997(1)$ & $4.979(6)$ & 5 & 5\\
    Schwarzschild, $\ell'=2$ & 2 & $7.014(3)$ & $7.000(6)$ & 7 & 7\\
    \midrule
    Kerr $a=0.6$, $\ell'=2$, $m=0$ & 0 & $3.014(2)$ & $2.981(7)$ & 3 & 3\\
                                   & 2 & $7.012(1)$ & $7.002(5)$ & 5 & 7\\
    Kerr $a=0.9$, $\ell'=2$, $m=0$$^\dagger$ & 0 & $3.006(1)$ & $3.000(1)$ & 3 & 3\\
                                   & 2 & $6.984(26)$ & $7.026(1)$ & 5 & 7\\
    Kerr $a=0.6$, $\ell'=2$, $m=2$ & 2 & $6.997(1)$ & $6.986(4)$ & 7 & 7\\
    Kerr $a=0.6$, $\ell'=0$, $m=0$ & 0 & $2.990(2)$ & $2.964(10)$ & 3 & 3\\
                                   & 2 & $4.993(17)$ & $4.880(32)$ & 5 & 5\\
    \midrule
    SQ $\ep=10$, $\ell'=2$, $m=0$ & 0 & $3.010(2)$ & $3.004(3)$ & --- & ---\\
                                  & 2 & $6.952(8)$ & $6.998(6)$ & --- & ---\\
    SQ $\ep=10$, $\ell'=2$, $m=2$ & 2 & $6.997(1)$ & $6.984(4)$ & --- & ---\\
    KQ $a=0.6$, $\ep=5$, $\ell'=2$, $m=0$ & 0 & $3.006(2)$ & $2.998(1)$ & --- & ---\\
                                  & 2 & $6.999(1)$ & $7.001(5)$ & --- & ---\\
    \bottomrule
    \end{tabular}
    \caption{Late-time tail exponents $p_\infty$, extracted from the local index fit \ref{eq:local_index_fit} at the probes $\rs=30M$ and $100M$. The number in parentheses is the uncertainty in the last digits: the spread of $p_\infty$ over fit windows. Each block lists the initial data (background, initial multipole $\ell'$, and $m$) and, in the second column, the multipoles $\ell$ onto which the field is projected. With mode coupling, an initial $\ell'$ also excites other $\ell$ of the same $m$ and parity. All runs are evolved to $T=1000M$. The run marked $^\dagger$ is evolved to $T=2000M$. For $\ell=2$ at $\rs=30M$ in this run, the fit windows approach the round-off floor, which limits the accuracy. The last two columns give the predictions of ZKB~\cite{Zenginoglu:2012us} and of the earlier rule~\cite{Hod:1999rx,Burko:2010zj}. They differ only for $\ell'=\ell=2$, $m=0$ in Kerr, where the measured exponents follow the earlier rule (see the text). No analytic prediction is available for the quadrupolar metrics (SQ: Schwarzschild-quadrupole; KQ: Kerr-quadrupole).}
    \label{tab:tails}
\end{table*}

\begin{figure*}[t]
    \centering
    \includegraphics[width=\textwidth]{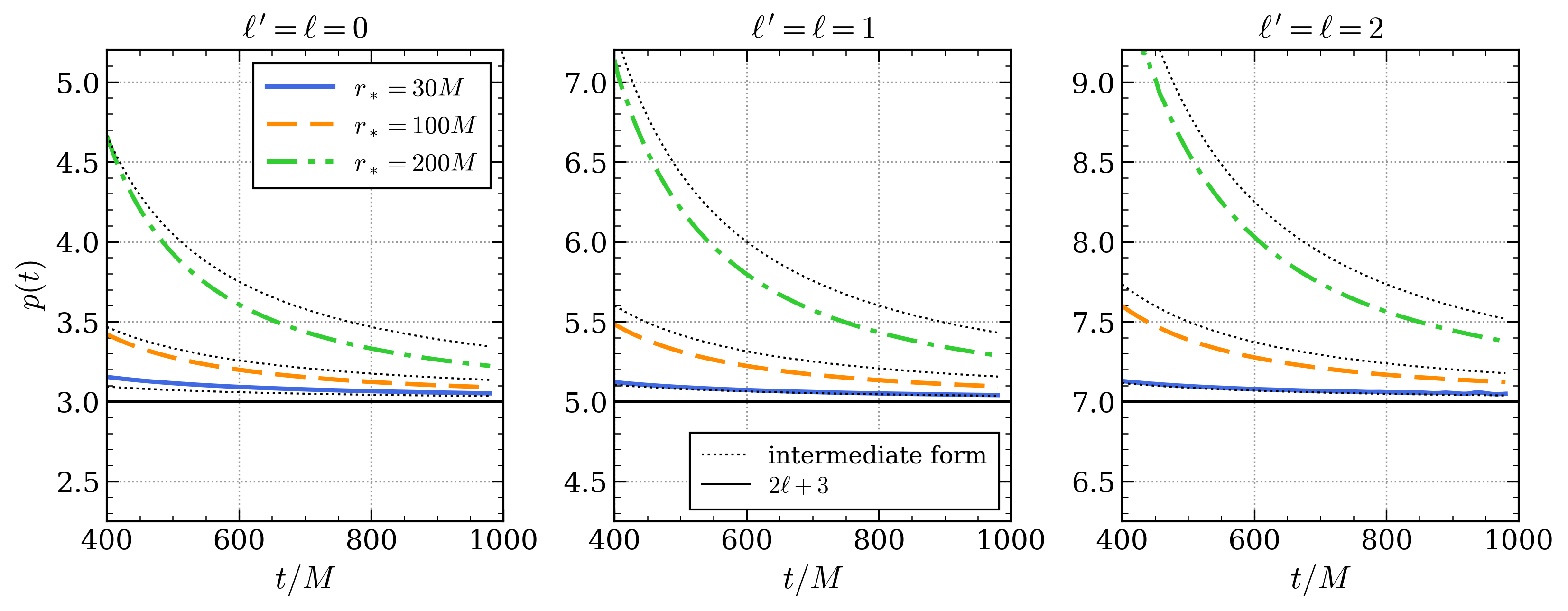}
    \caption{Local index $p(t)$ for Schwarzschild, one panel per multipole, $\ell'=\ell=0$, $1$, $2$ (left to right). In each panel the three curves are the probes at $\rs=30$, $100$, and $200M$; the thin black dotted curves are the corresponding intermediate-time forms, and the thin black horizontal line is Price's value $2\ell+3$. Times before $400M$, where the outer probes are still dominated by the ringdown, are not shown.}
    \label{fig:tails_schw}
\end{figure*}

\begin{figure}[t]
    \centering
    \includegraphics[width=\columnwidth]{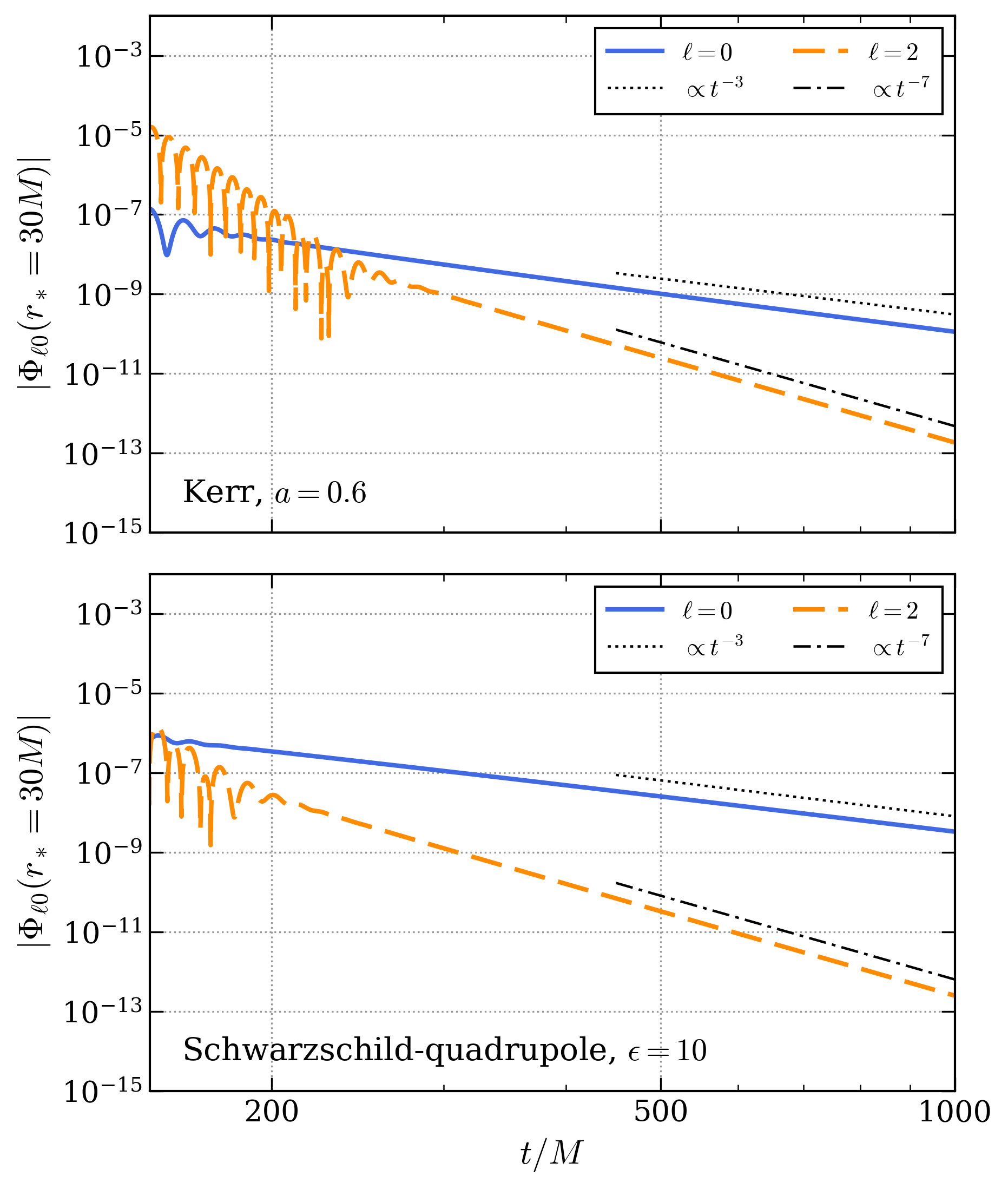}
    \caption{Mode-coupling tails at $\rs=30M$ for an initial $\ell'=2$, $m=0$ pulse: projections onto $\ell=0$ (solid) and $\ell=2$ (dashed) for Kerr with $a=0.6$ (top) and the Schwarzschild-quadrupole metric with $\ep=10$ (bottom). The thin black lines are the slopes $t^{-3}$ (dotted) and $t^{-7}$ (dash-dotted), drawn just above the curves they describe.}
    \label{fig:tails_coupling}
\end{figure}

\begin{figure}[t]
    \centering
    \includegraphics[width=\columnwidth]{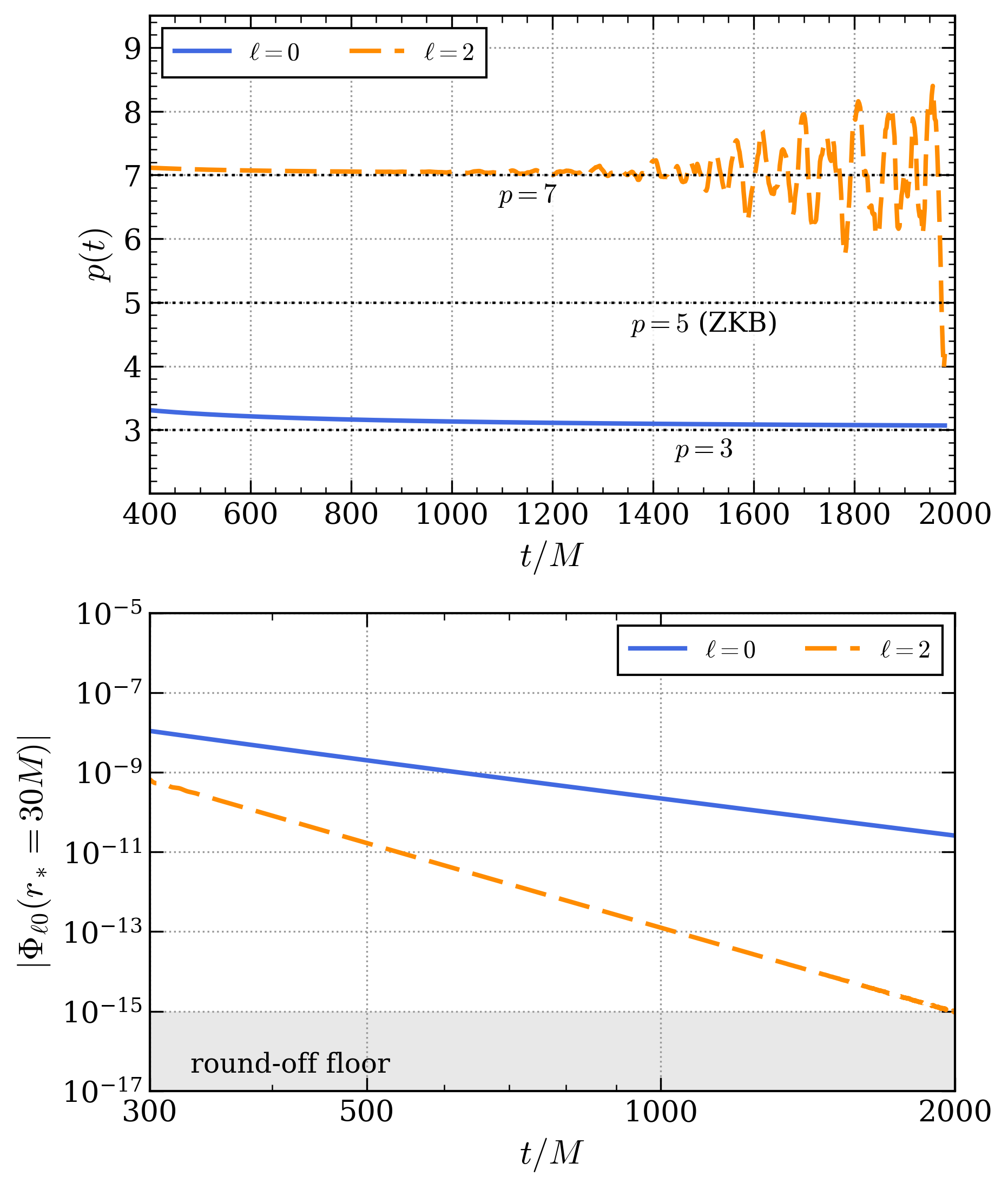}
    \caption{Kerr with $a=0.9$, $\ell'=2$, $m=0$, evolved to $T=2000M$, at $\rs=30M$. \emph{Top:} local index $p(t)$ of the $\ell=0$ and $\ell=2$ projections, from $t=400M$. The dotted lines mark $p=3$, $5$ (ZKB), and $7$. \emph{Bottom:} the amplitudes. The grey band is the round-off floor, $|\Phi|\lesssim10^{-15}$, below which the accumulated rounding errors of the double-precision evolution dominate (see text). The index of $\ell=2$ stays at $p\simeq7$ until $t\approx1400M$ and becomes noisy beyond that, as its amplitude approaches this floor.}
    \label{fig:tails_zkb}
\end{figure}

\ref{tab:tails} summarizes the results:
\begin{itemize}
\item \emph{Schwarzschild:} at $\rs=30M$ the extracted exponents are $2.990$, $4.997$, and $7.014$ for $\ell=0$, $1$, $2$, in agreement with Price's law to $0.3\%$. At $100M$ they agree to $1.2\%$. \ref{fig:tails_schw} shows that at $200M$ the raw local index is still well above $2\ell+3$ at $t=1000M$, and that at all three probes it follows the intermediate-time form, \ref{eq:local_index}. The residual deviation is therefore a finite-$t/\rs$ effect, not a numerical one.
\item \emph{Kerr, mode coupling:} an $\ell'=2$, $m=0$ pulse generates an $\ell=0$ component through rotation. This component dominates at late times and decays as $t^{-3.01}$ (\ref{fig:tails_coupling}). An $\ell'=0$ pulse generates $\ell=2$, which decays as $t^{-4.99}$ at $30M$, consistent with $\ell'+\ell+3=5$. At $100M$ we find $4.88(3)$; this coupling-generated component is weak, and we attribute the difference to its slower approach to the asymptotic regime at the outer probe. An $\ell'=2$, $m=2$ pulse gives $t^{-7.00}$ for $\ell=2$.
\item \emph{Kerr, $\ell'=\ell=2$, $m=0$:} the measured exponent is $7.01$ at $a=0.6$, matching the earlier rule rather than the asymptotic $t^{-5}$ of ZKB. To test whether this is a matter of time, we repeat the evolution to $T=2000M$ at $a=0.9$, where the $\mathcal{O}(a^4)$ channel responsible for the $t^{-5}$ decay is about five times stronger (\ref{fig:tails_zkb}). We find $p_\infty=6.98(3)$ at $30M$ and $7.03$ at $100M$. The local index of $\ell=2$ shows no drift towards 5 up to $t\approx1400M$. Beyond that it becomes noisy, as the $\ell=2$ amplitude approaches the round-off floor discussed below. If the $t^{-5}$ channel is present for these initial data, its amplitude lies below what our double-precision evolutions resolve within this time range, and the accessible time-domain signal follows $t^{-7}$.
\item \emph{Quadrupolar metrics:} the coupling structure is the same as in Kerr, although its origin is different: the static quadrupolar deformation rather than rotation (\ref{fig:tails_coupling}). The coupling-induced $\ell=0$ component decays as $t^{-3.01}$, and $\ell=2$ as $t^{-7.0}$ to within $0.7\%$, for both the Schwarzschild-quadrupole ($\ep=10$) and the Kerr-quadrupole ($a=0.6$, $\ep=5$) metrics. These are the exponents of the earlier Kerr rule. As in Kerr, there is no sign of a $t^{-5}$ decay of $\ell=2$ through the channel $2\to0\to2$ within $T=1000M$.
\end{itemize}

The time range over which a multipole can be measured is limited by round-off. Double-precision arithmetic has a relative precision of $2.2\times10^{-16}$, and the rounding errors of the evolution leave a noise level of $\sim10^{-17}$--$10^{-15}$ in the projected multipoles, relative to an initial field of order unity (grey band in \ref{fig:tails_zkb}). The local index, being a logarithmic derivative, becomes noisy already about one order of magnitude above this level. Multipoles that decay faster than $\ell=2$ reach it early: the $\ell=4$ component of the $\ell'=2$, $m=0$ Kerr runs is at $\sim3\times10^{-16}$ by $t\approx500M$, so its tail cannot be measured with the present set-up.

\subsection{Ringdown-to-tail transition spirals} \label{sec:res_spirals}
The transition from the ringdown to the tail has a simple geometric signature. At late times, when the overtones have decayed and no counter-rotating mode is excited, we write the signal as a single QNM plus a tail (see footnote\footref{fn:tstar}),
\begin{equation} \label{eq:qnm_tail}
    h(t)=\underbrace{A_q\,e^{-I\omega t}}_{q(t)}+\underbrace{A_p\,t^{-k}}_{p(t)},\quad z(t)\equiv\frac{|q(t)|}{|p(t)|}=\frac{|A_q|}{|A_p|}\,t^{k}e^{-\gamma t},
\end{equation}
with $\gamma\equiv-\Im(\omega)>0$. Geometrically, $h$ is the sum of two complex numbers: $q$ rotates at rate $\Omega\equiv\Re(\omega)$ while shrinking exponentially, whereas $p$ has a fixed phase and shrinks only as a power law. Since $\dd\ln(1/z)/\dd t=\gamma-k/t\equiv\Lambda$ is positive for $t>k/\gamma$, the tail always takes over eventually. We define the phase $\varphi(t)$ through $h(t)=|h(t)|\,e^{-I\varphi(t)}$, and compute the instantaneous frequency and its rate,
\begin{equation}\label{eq:phase_derivs}
    \dot\varphi=-\Im\!\left(\frac{\dot h}{h}\right),\qquad
    \ddot\varphi=-\Im\!\left(\frac{\ddot h}{h}-\frac{\dot h^2}{h^2}\right),
\end{equation}
directly from $h$ and its time derivatives, which avoids unwrapping the phase where $|h|$ is small.

The cycle-averaged frequency follows from factoring out the dominant component. While the QNM dominates, we write $h=q\,(1+p/q)$, so that
\begin{equation}\label{eq:phase_split}
    \varphi(t)=\Omega t+\text{const}-\arg\!\big(1+p/q\big).
\end{equation}
Since $|p/q|=1/z<1$, the number $1+p/q$ lies in a disk of radius less than one centred at $1$. It cannot encircle the origin, so its argument stays in $(-\pi/2,\pi/2)$. The last term of \ref{eq:phase_split} only oscillates once per QNM period, and $\varphi$ advances on average at the rate $\Omega$: $\langle\dot\varphi\rangle\simeq\Omega$ (see Appendix-\ref{app:e}), where generally we have $\langle\dot\varphi\rangle(t)=[\varphi(t+T/2)-\varphi(t-T/2)]/T$ with $T=2\pi/\Omega$. Once the tail dominates, $h=p\,(1+q/p)$. The phase of $p=A_pt^{-k}$ is constant, so $\varphi$ involves a bounded oscillating term plus a constant, and $\langle\dot\varphi\rangle\simeq0$. The averaged frequency therefore drops from $\Omega$ to $0$ at $z\simeq1$. There, $q$ and $p$ have nearly equal magnitude, so they nearly cancel once per cycle. As a result, $|h|$ passes close to zero, and $\dot\varphi$ and $\ddot\varphi$ make large excursions.

The shape of the curve $(\dot\varphi,\ddot\varphi)$ away from $z\simeq1$ follows from expanding \ref{eq:phase_derivs} in the small amplitude ratio, $1/z$ while the QNM dominates and $z$ once the tail dominates. Treating $z$ and $\Lambda$ as constant over one QNM period (we neglect $\dot\Lambda=k/t^2$), we find (Appendix-\ref{app:e})
\begin{equation}\label{eq:spiral_qnm}
    (\dot\varphi-\Omega)^2+\frac{\big[\ddot\varphi-\Lambda(\dot\varphi-\Omega)\big]^2}{\Omega^2}=\frac{\Omega^2+\Lambda^2}{z^2}+\mathcal O(z^{-3})
\end{equation}
for $z\gg1$, and
\begin{equation}\label{eq:spiral_tail}
    \dot\varphi^{\,2}+\frac{\big(\ddot\varphi+\Lambda\,\dot\varphi\big)^2}{\Omega^2}=(\Omega^2+\Lambda^2)\,z^2+\mathcal O(z^3)
\end{equation}
for $z\ll1$. Over each QNM period, the curve therefore traces an ellipse. It is a circle in
the relative phase $\Theta=\Omega t+\arg(A_p/A_q)$ of the two components,
$p/q=e^{I\Theta}/z$, which advances at the rate $\Omega$ because the tail has a
fixed phase. The terms in $\Lambda$, which arise from the change of $z$ during
the period, shear this circle into an ellipse. 

For $z\gg1$, the ellipse is centred at $(\Omega,0)$, the point of a pure QNM, and extends to $|\dot\varphi-\Omega|=\sqrt{\Omega^2+\Lambda^2}/z\simeq\Omega/z$ and $|\ddot\varphi|=(\Omega^2+\Lambda^2)/z\simeq\Omega^2/z$ (for $\Lambda\ll\Omega$). Since $1/z$ grows for $t>k/\gamma$, consecutive loops grow by a factor $\simeq e^{2\pi\Lambda/\Omega}$ per period, and the curve spirals outwards: the QNM point acts as a \emph{repulsor}. For $z\ll1$, the ellipses are centred at $(0,0)$, the point of the tail alone, which has a constant phase. Their extents are $z\sqrt{\Omega^2+\Lambda^2}$ and $z(\Omega^2+\Lambda^2)$, and they shrink by $\simeq e^{-2\pi\Lambda/\Omega}$ per period: the tail acts as an \emph{attractor}. Here \emph{repulsor} and \emph{attractor} describe the trajectory parametrized by $t$, which moves away from $(\Omega,0)$ and towards $(0,0)$ as $t$ increases. Since $\ddot\varphi=\dd\dot\varphi/\dd t$, the plane $(\dot\varphi,\ddot\varphi)$ is the phase plane of $\dot\varphi$, and both spirals are traversed clockwise. The two spirals are joined through the excursions near $z\simeq1$.

This double spiral was recently identified in NR simulations of binary BH mergers (focusing on the head-on collisions exciting the $\ell=2$, $m=0$ multipole~\cite{Scheel:2025jct}), and was proposed as a universal geometric signature of the ringdown-to-tail transition~\cite{Rao:2026aps}. The derivation above clarifies the origin of this universality: the double spiral is a kinematic consequence of the decomposition \ref{eq:qnm_tail}, i.e., of a single damped oscillation superposed on a non-oscillating power law. It does not depend on how either component is produced. The structure should therefore appear whenever this decomposition holds, and its form is fixed by $\omega$ and $k$ alone: the centers $(\Re\omega,0)$ and $(0,0)$, the growth and decay rates of the loops, and the transition at $z\simeq1$. Our setting complements the NR observation by providing:
\begin{itemize}
\item \emph{A controlled test of the ingredients.} Because we choose the initial data, we can switch individual ingredients on and off, and test their consequences. 
\item \emph{A quantitative check.} We extract $\omega$ and $k$ independently from the same signal, so the two-component model makes a prediction with no free parameters beyond the amplitudes. The transition time read off directly from the data agrees with the time at which the fitted amplitudes are equal (\ref{tab:spirals}).
\item \emph{Beyond Kerr results.} The Kerr-quadrupole background is nonseparable and not a solution of GR, yet it produces the same structure, with the repulsor at the deformed QNM frequency. The double spiral therefore requires neither separability nor the Kerr geometry, as the kinematic origin above implies.
\end{itemize}

\begin{figure*}[ht!]
    \centering
    \includegraphics[width=0.85\textwidth]{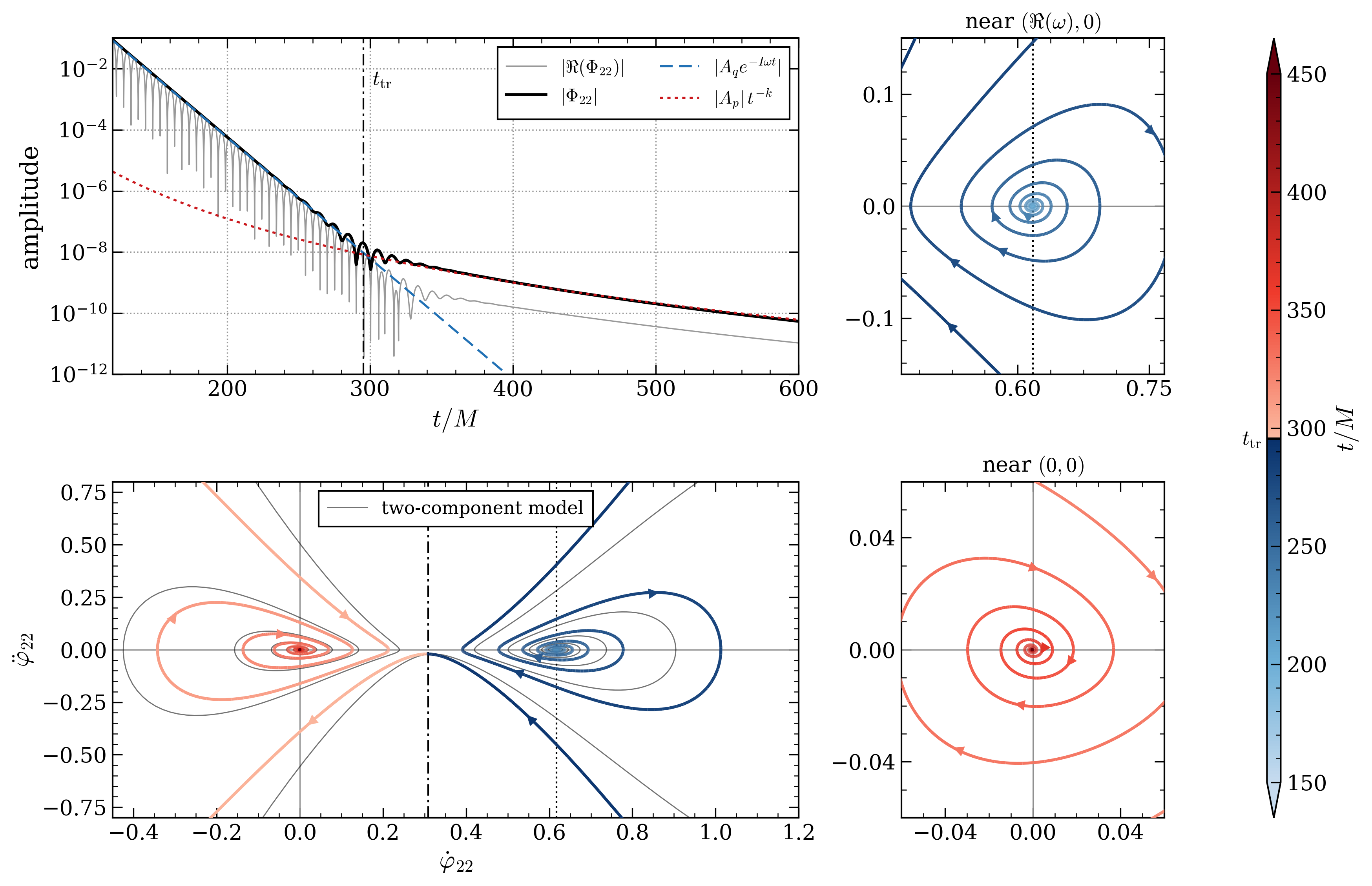}
    \caption{Ringdown-to-tail transition for Kerr with $a=0.6$, $\ell=m=2$, at $\rs=50M$. \emph{Top left:} $|\Phi_{22}|$ (thick black) and $|\Re(\Phi_{22})|$ (thin grey), with the two components of the fit \ref{eq:qnm_tail}, $|A_qe^{-I\omega t}|$ (blue dashed) and $|A_p|\,t^{-k}$ (red dotted). The dash-dotted vertical line marks the transition time $t_{\rm tr}$, where the two components are nearly equal ($z\simeq1$). \emph{Bottom left:} phase portrait $(\dot\varphi_{22},\ddot\varphi_{22})$ (in $M=1$ unit), colored by time: blues for $t<t_{\rm tr}$ and reds for $t>t_{\rm tr}$, darkening with $t$ (color bar). The curve spirals out of the repulsor $(\Re(\omega),0)$ (dotted vertical line), crosses over near $\dot\varphi=\Re(\omega)/2$ (dash-dotted line), and spirals into the attractor $(0,0)$. Arrows indicate the direction of motion, and the thin grey curve is the two-component model \ref{eq:qnm_tail}. \emph{Right:} enlargements near the repulsor (top) and the attractor (bottom).}
    \label{fig:spiral}
\end{figure*}

\begin{table}[ht!]
    \centering
    \small
    \setlength{\tabcolsep}{3.5pt}
    \resizebox{\columnwidth}{!}{%
    \begin{tabular}{lcccc}
    \toprule
    Background & $M\omega_0$ & $k$ & $t_{\rm tr}/M$ & $t_{z=1}/M$\\
    \midrule
    Schwarzschild & $0.48364-0.09676\,I$ & 6.941 & 285.2 & 284.2\\
    Kerr, $a=0.6$ & $0.61736-0.09125\,I$ & 6.944 & 295.4 & 297.3\\
    SQ, $\ep=5$ & $0.46750-0.08871\,I$ & 6.940 & 291.9 & 299.2\\
    KQ, $a=0.6$, $\ep=5$ & $0.59076-0.07889\,I$ & 6.943 & 326.0 & 331.4\\
    \bottomrule
    \end{tabular}}
    \caption{Ringdown-to-tail transition for $\ell=m=2$ at $\rs=50M$: extracted QNM frequency from the matrix-pencil extraction of the same signal, tail index $k$, the time $t_{\rm tr}$ at which the cycle-averaged frequency crosses $\Re(\omega)/2$, and the time $t_{z=1}$ at which the fitted QNM and tail amplitudes are equal. SQ: Schwarzschild-quadrupole; KQ: Kerr-quadrupole.}
    \label{tab:spirals}
\end{table}

A clean spiral requires a complex signal dominated by a single QNM. For each $m$, the spectrum contains a co-rotating mode ($\Re\omega>0$) and its mirror ($\Re\omega<0$), each excited roughly in proportion to the spectral content of the initial data near its frequency. A real Gaussian pulse has a spectrum symmetric in $\pm\omega$ and excites both modes. For Schwarzschild, the equation for each $m$ has real coefficients, so real data yield a real signal: the two modes have equal amplitudes and the phase $\varphi$ is not even defined. In Kerr, the terms proportional to $Im\Omega_H$ break this symmetry, but the amplitudes remain comparable. In either case, the beat between two rotating components of similar size masks the repulsor. We therefore modulate the pulse with a carrier,
\begin{equation}\label{eq:carrier_pulse}
    \Phi_m(0,\xs^a)=Y_{\ell m}(\thetas)\,e^{-(\rs-\rs^0)^2/(2\sigma^2)}\,e^{-I\Omega_c(\rs-\rs^0)},
\end{equation}
with $\Omega_c=\sqrt{V_{\max}}$ (Appendix-\ref{app:b}) and $\Pi_m=\partial_{\rs}\Phi_m$. Its spectrum is then a Gaussian of width $1/\sigma$ centred at $+\Omega_c$, close to the co-rotating frequency, while the mirror mode, near $-\Omega_c$, lies in a region suppressed by roughly $e^{-2\sigma^2\Omega_c^2}$. We record the $\ell=m=2$ signal at $\rs=50M$ up to $T=600M$, with $\rs^0=40M$ and $\sigma=6M$. Since the packet travels inwards from $\rs^0$, the probe records only the scattered signal. With this set-up, the spiral also serves as a model-independent check of the evolution: a clean repulsor indicates that the late ringdown is dominated by a single mode, and a clean attractor that the tail is a genuine power law. Departures from either point to a residual second mode or to a non-power-law late-time signal.

\ref{fig:spiral} shows the result for Kerr with $a=0.6$, and \ref{tab:spirals} collects the fitted quantities. The pencil finds no counter-rotating mode. The fundamental mode extracted from the same signal agrees with Leaver's value to $\sim10^{-4}$, and the tail index at $\rs=50M$ is $k\simeq6.94$, close to $7$ at this finite radius. We locate the transition in two independent ways:

\begin{figure*}[t]
    \centering
    \includegraphics[width=\textwidth]{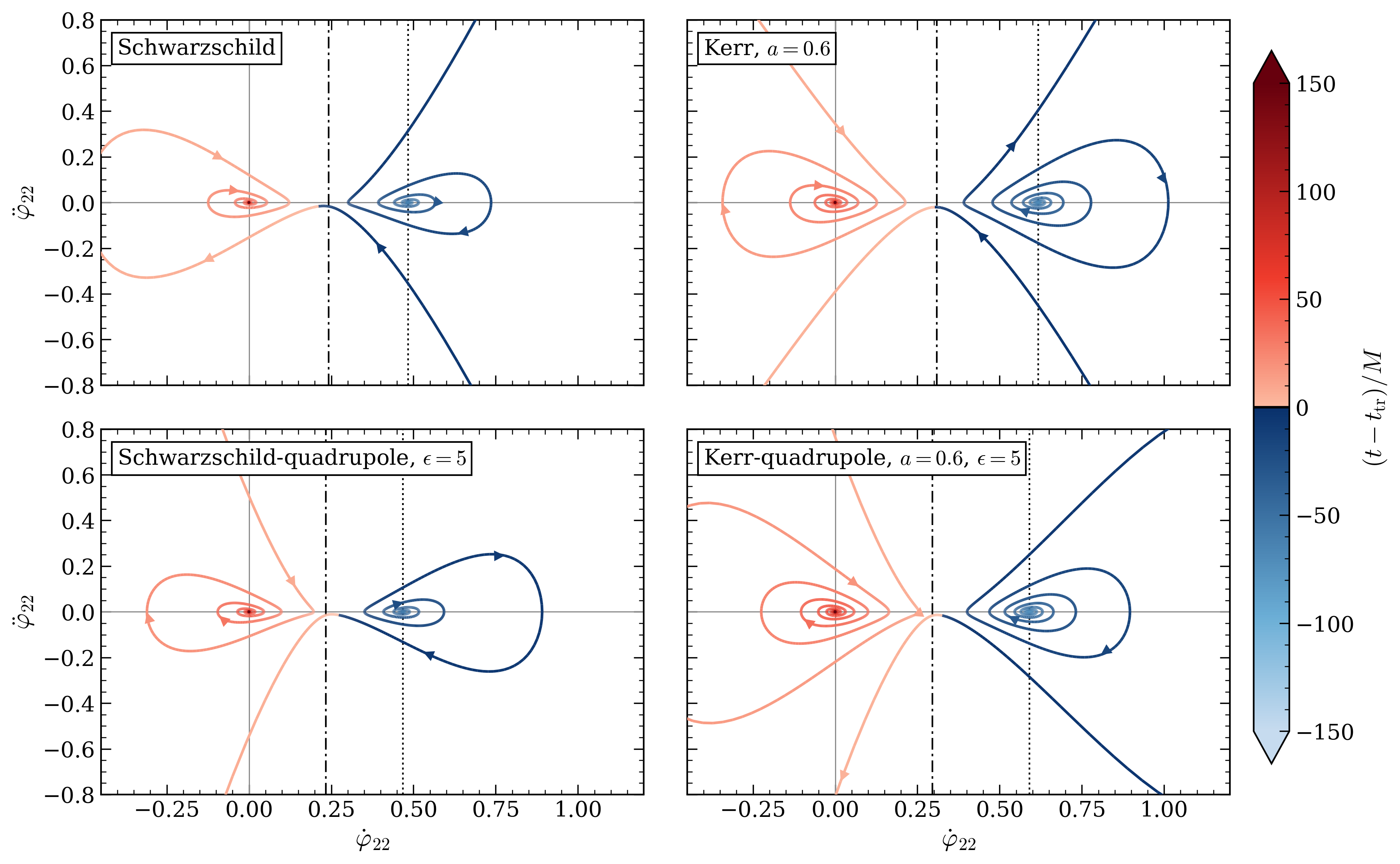}
    \caption{Phase portraits $(\dot\varphi_{22},\ddot\varphi_{22})$ at $\rs=50M$ for initial data with a carrier, \ref{eq:carrier_pulse}: Schwarzschild, Kerr with $a=0.6$, the Schwarzschild-quadrupole metric with $\ep=5$, and the Kerr-quadrupole metric with $a=0.6$, $\ep=5$. The color gives the time relative to the transition of each run, $t-t_{\rm tr}$, with blues before and reds after it (values of $t_{\rm tr}$ in \ref{tab:spirals}). Arrows indicate the direction of motion. Dotted vertical lines mark $\Re(\omega)$, and dash-dotted lines $\Re(\omega)/2$. Since $t_{\rm tr}$ is defined by the frequency averaged over one QNM period, the color change need not lie on the dash-dotted line: at $t_{\rm tr}$ the instantaneous frequency is $\Re(\omega)\,z/(1+z)$, which equals $\Re(\omega)/2$ only if the QNM and tail amplitudes are exactly equal at that instant, and lies between $0.38\,\Re(\omega)$ and $0.62\,\Re(\omega)$ for these runs (Appendix-\ref{app:e}). All four backgrounds show the same repulsor-attractor structure, including the two nonseparable ones.}
    \label{fig:spiral_compare}
\end{figure*}

\begin{figure}[t]
    \centering
    \includegraphics[width=\columnwidth]{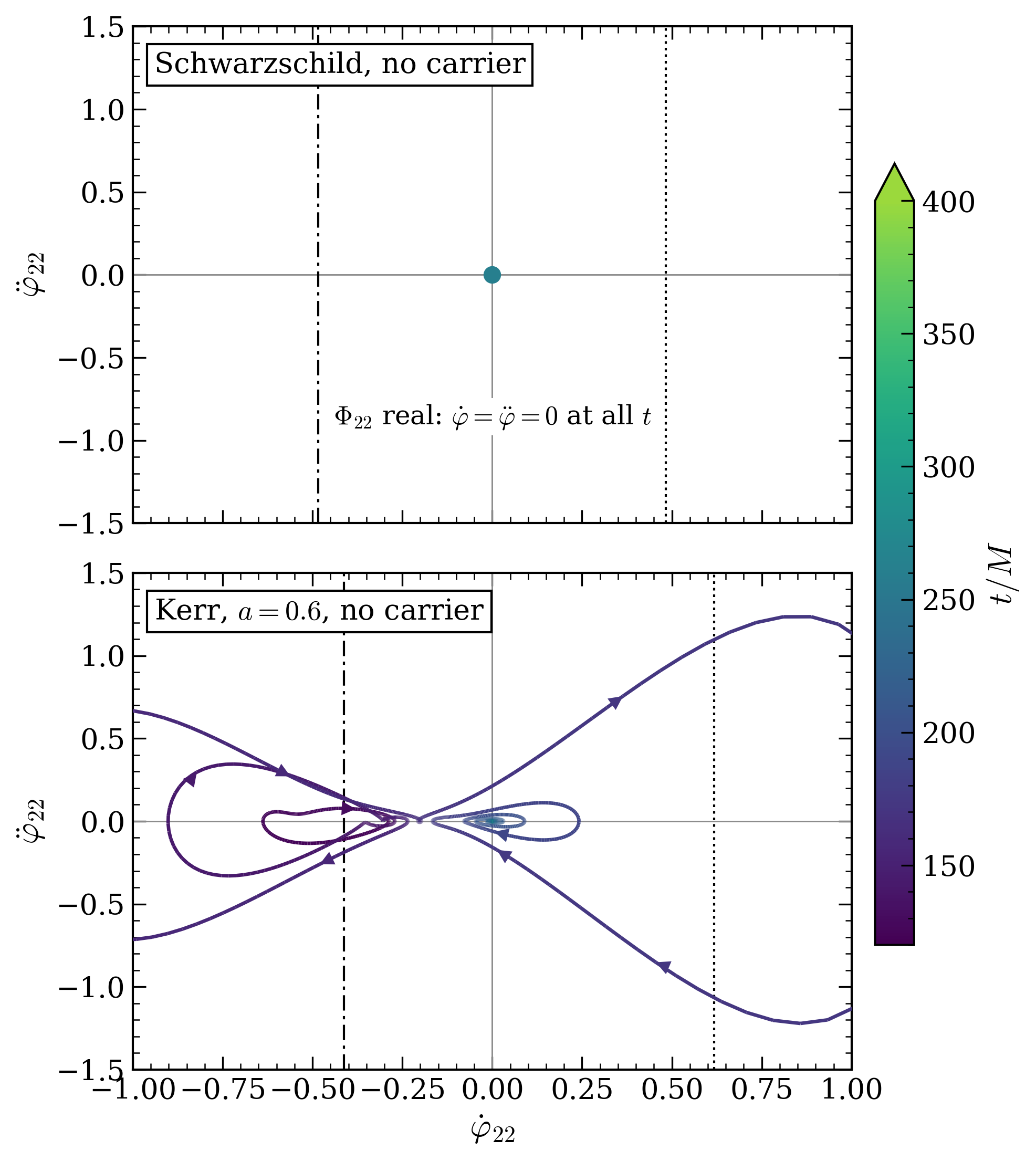}
    \caption{Phase portraits for a Gaussian pulse without carrier, with the same set-up as in \ref{fig:spiral_compare}. Dotted and dash-dotted vertical lines mark the co-rotating frequency $\Re(\omega)$ and the mirror frequency, respectively. \emph{Top:} Schwarzschild. The signal is real, so $\dot\varphi=\ddot\varphi=0$ at all times, and the portrait reduces to a point. \emph{Bottom:} Kerr with $a=0.6$. Both the co-rotating mode and its mirror are excited, and their beat produces an irregular curve between the two frequencies, which falls into the origin without circling $(\Re(\omega),0)$.}
    \label{fig:spiral_nocarrier}
\end{figure}

\begin{itemize}
\item as the time $t_{\rm tr}$ at which the frequency averaged over one QNM period crosses $\Re(\omega)/2$, read off directly from the data;
\item as the time $t_{z=1}$ at which the fitted QNM and tail amplitudes are equal.
\end{itemize}
The two-component model reproduces both spirals and departs from the data only during the excursions through $z\simeq1$. There, $|h|$ nearly vanishes, and $\dot\varphi$ and $\ddot\varphi$ are sensitive to small residual modes.

The same structure appears for all four backgrounds excited with a carrier: Schwarzschild, Kerr, and the two nonseparable metrics, Schwarzschild-quadrupole (e.g., with $\ep=5$) and Kerr-quadrupole (e.g., with $a=0.6$, $\ep=5$). See \ref{fig:spiral_compare}. In each case the repulsor sits at the fundamental frequency extracted from the same signal. For the deformed metrics, these are $0.46750-0.08871\,I$ and $0.59076-0.07889\,I$, respectively, for which no frequency-domain value is available. The transition times $t_{\rm tr}$ range from $285M$ (Schwarzschild) to $326M$ (Kerr-quadrupole). They are not ordered by the damping rate alone: by \ref{eq:qnm_tail}, $z(t)$ depends on both $\gamma$ and the amplitude ratio $|A_q/A_p|$, which differs between backgrounds. In all four cases $t_{\rm tr}$ and $t_{z=1}$ agree to within about half a QNM
period ($\le7.3M$, i.e.\ $\le0.54\,T$ with $T=2\pi/\Re(\omega)$). This is the
resolution of the cycle-averaged criterion: $\varphi$ advances by $2\pi$ per
winding of $h$ around the origin, and which cycle carries the last winding
depends on the relative phase of $q$ and $p$ when $z\simeq1$. Applying the same
criterion to the fitted two-component signal, which contains no further
components, gives offsets from $t_{z=1}$ of the same size ($0.06$--$0.49\,T$).

\ref{fig:spiral_nocarrier} shows the same evolutions for a Gaussian pulse without carrier. For Schwarzschild the signal is real, so $\dot\varphi=\ddot\varphi=0$ at all times and the portrait reduces to a point. For Kerr the signal is complex, but the co-rotating mode ($0.6165-0.0911\,I$) and its mirror ($-0.4131-0.0952\,I$) are both excited. Their beat produces an irregular curve between the two frequencies, which falls into the origin without ever circling $(\Re(\omega),0)$. No repulsor appears, which explains why the spiral is not seen with symmetric initial data.

These results sharpen the interpretation of the NR finding of Ref.~\cite{Rao:2026aps} in three ways.
\begin{itemize}
\item \emph{The outer spiral reads out the dominant mode.} Its centre is the fundamental frequency of the background, deformed or not: in all four cases the trajectory passes within $\sim10^{-3}\,\Re(\omega)$ of $(\Re(\omega),0)$ at
$t\simeq150M$, where the cycle-averaged frequency agrees with the
matrix-pencil value to better than $10^{-4}$. The damping rate enters only through the growth of the loops, together with the tail term $k/t$.
\item \emph{A single dominant mode is necessary.} The no-carrier runs show that the mirror mode destroys the repulsor. In NR, the dominant mode of a quasicircular binary is expected to be excited mainly on the co-rotating branch, which would explain why the spiral is clean there. Our results suggest that it will be degraded in modes or configurations where mirror modes, or several overtones of comparable amplitude, are excited, for example in remnants whose spin is misaligned with the orbital angular momentum.
\item \emph{The crossover is an operational transition time.} The time at which the frequency averaged over one QNM period crosses
$\Re(\omega)/2$ requires no fit, and it agrees with the equal-amplitude time of the two-component model to within half a QNM period in all four backgrounds, as expected from \ref{eq:ttr_offset}. It can therefore serve as a model-independent definition of the ringdown-to-tail transition time. The point where the two spirals meet in the phase portrait lies near $\dot\varphi=\Re(\omega)/2$ only to $O(\Lambda/\Omega)$: at $z=1$,
$\dot\varphi=\Omega/2-(\Lambda/2)\tan(\Theta/2)$, so the local shape of the crossing depends on the phase of the two components when $z$ passes through unity and differs between runs even for a pure QNM-plus-tail signal.
\end{itemize}
\section{Discussion and conclusion}
\label{sec:discussion}

We have presented a robust time-domain framework for computing QNMs of linear perturbations of general stationary, axisymmetric, and asymptotically flat BH spacetimes, without assuming separability, circularity, or a small deviation from Kerr. The framework has two parts.
\begin{itemize}
\item \emph{Evolution:} a $(2+1)$-dimensional evolution scheme whose operator is constructed directly from $g_{\mu\nu}(r,\theta)$ and a coordinate map. Its fourth-order discretization is consistent throughout: all spatial derivatives, including the mixed one, use the same stencils; the poles are handled with exact parity ghosts; the near-horizon coefficients are continued with their exact asymptotic form (avoiding floating-point cancellation); and the radial boundaries are placed outside the domain of dependence of the waveform.
\item \emph{Extraction:} a matrix-pencil extraction combined with internal diagnostics (scree plots, energy fractions, stability of the frequency under the window start, and convergence in the number of modes). Together these return a frequency, the number of modes the signal supports, and an uncertainty, all without an external frequency-domain reference.
\end{itemize}

For Schwarzschild and Kerr, where Leaver's method provides exact values, the pipeline recovers the $\ell=2$ fundamental modes for all $m$ and $a/M\le0.9$ with relative errors of $10^{-6}$--$10^{-4}$. Three lessons from this validation apply to any time-domain QNM calculation:
\begin{itemize}
\item \emph{Reproducible extraction.} A fit with a hand-chosen window and number of modes can be biased without any visible sign. With too few modes, the frequency never settles and wanders at the $10^{-3}$ level even for Schwarzschild (\ref{fig:stability}). Selecting the window by plateau stability and the number of modes by convergence in $P$ removes this bias and makes the extraction reproducible.
\item \emph{Two independent error sources.} The extraction uncertainty and the discretization error are independent, and the internal diagnostics measure only the former. At our default resolution, the discretization error, dominated by the angular grid for $m=0$, is in fact the larger of the two. Grid refinement is therefore an essential, not optional, part of the error budget.
\item \emph{Calibrated uncertainties.} An internal uncertainty is useful only if it covers the true error. Where a reference exists, this can be tested by the ratio of the two. For the first overtone (unlike the fundamental mode), it underestimates the true error by up to a factor of four, because the overtone is visible only over a short interval in which its estimate never truly settles. A calibration on Kerr then fixes the factor by which it must be enlarged for backgrounds without a reference.
\end{itemize}

The quadrupolar deformations of Schwarzschild and Kerr show what the framework adds in the nonseparable regime.
\begin{itemize}
\item \emph{Small deformations:} the time-domain slopes $\dd\omega/\dd\ep$ agree with the independent linearized calculation of Ref.~\cite{Ghosh:2023etd} to $10^{-5}$, and the difference at finite $\ep$ grows as $\ep^2$, as expected.
\item \emph{Large deformations:} the full results depart strongly from the linear extrapolation. For the Schwarzschild-quadrupole metric with $m=2$ and $\ep=-20$, the damping rate changes by $16\%$, whereas the linearized equation predicts $48\%$. For the Kerr-quadrupole metric at $a=0.9$, the damping rate turns over as a function of $\ep$, near $\ep\approx-6$ and $+6.5$. Neither feature is accessible to a linear-in-$\ep$ treatment, and the eikonal estimate captures only the direction of the shifts.
\item \emph{Nonseparability in the data:} the $\ell=2$ projection acquires modes of the $\ell=4$ family, which decay even more slowly than the fundamental mode at large $|\ep|$. They do not cause a drift with the fitting window. They are detected only by the convergence criterion in the number of modes, which then selects $P=6$--$10$ instead of $4$. This is precisely the situation in which an extraction validated only on separable problems can fail silently.
\end{itemize}

The same evolutions give access to the full response beyond the fundamental mode.
\begin{itemize}
\item \emph{First overtone:} it can be extracted with relative errors of $10^{-4}$--$10^{-3}$ for Kerr, with an internal uncertainty that must be calibrated by a factor $f_{\rm cal}=5$. For the deformed metrics, its damping rate shifts by nearly the same fraction as that of the fundamental mode, as the eikonal limit suggests, whereas its oscillation frequency shifts by only $0.3$--$0.5$ times as much. The rapidly rotating case $a=0.9$ is an exception: there the overtone damping rate departs strongly from that of the fundamental mode and shows no turnover. The extraction becomes unreliable where the overtone is strongly damped.
\item \emph{Late-time tails:} measured at probes close to the BH, corrected for the finite ratio $\rs/t$, and separated into multipoles by a simultaneous least-squares fit, they reproduce Price's law to $0.3\%$ and the expected mode-coupling exponents in Kerr. The quadrupolar deformations produce the same coupling structure, with the exponents of the earlier Kerr rule. For an $\ell'=\ell=2$, $m=0$ initial pulse, the measured decay is $t^{-7}$ up to $t\approx1400M$, even at $a=0.9$, rather than the asymptotic $t^{-5}$ predicted in Ref.~\cite{Zenginoglu:2012us}. If present, that channel lies below the round-off floor of double-precision evolutions within this time range. We also find that a quadrature projection onto spherical harmonics, standard for the ringdown, would fake the onset of this channel.
\item \emph{Phase-space portraits:} the $(\dot\varphi,\ddot\varphi)$ portraits of the waveform show a repulsor at the QNM frequency and an attractor at the origin, the double spiral recently found in NR waveforms~\cite{Rao:2026aps}. We show that it follows from the decomposition of the late-time signal into a single damped oscillation and a power-law tail alone, and we find it for a linear test field on Schwarzschild, Kerr, and two nonseparable, non-Kerr backgrounds. It requires a single dominant mode: initial data that excite the mirror mode as well destroy the repulsor. The time at which the averaged frequency crosses $\Re(\omega)/2$ agrees with the time at which the two components have equal amplitude to within half a QNM period, and thus provides a model-independent definition of the ringdown-to-tail transition time.
\end{itemize}

More broadly, our results show that a convergent, nonperturbative evolution, combined with an extraction whose reliability can be assessed internally, removes the need for an independent frequency-domain benchmark. Each element of the extraction proved necessary in the present work. The plateau in the window start removed the bias of the early prompt response. The convergence criterion in the number of modes detected the admixed $\ell=4$ family at large deformation, which no drift in the window revealed, and raised $P$ from $4$ to $10$. The resolution study separated the angular truncation error, which no diagnostic of a single waveform can see. The calibration on Kerr, finally, showed by how much the internal uncertainty of a weak mode must be enlarged. The nonseparable regime, where no frequency-domain benchmark is available, is precisely the regime that matters for ringdown tests of GR beyond the perturbative paradigm, and our framework provides frequencies there with error bars that can be trusted.

Our current analysis encourages several important extensions, which we defer for future studies:
\begin{itemize}
\item \emph{Field content.} We considered a massless test scalar field. Gravitational perturbations in theories beyond GR involve coupled systems for the metric and additional fields. The extraction is unchanged for such systems, and the evolution generalizes to any linear second-order hyperbolic system. Constructing the corresponding principal part and constraint handling for a given theory is the main step towards observationally relevant gravitational QNMs.
\item \emph{Backgrounds.} We applied the framework to phenomenological deformations. BH solutions of specific theories, such as scalar-Gauss-Bonnet or dynamical Chern-Simons gravity, which are generally known only numerically, can be used directly once $g_{\mu\nu}(r,\theta)$ is tabulated.
\item \emph{Overtones and mode families.} A dedicated multi-mode tracker, which follows the identity of every mode across window starts and model orders, and a joint fit of several $\ell$ projections, which would label each mode by its dominant multipole, would make the overtones and the admixed mode families as robust as the fundamental mode.
\item \emph{Tails.} Hyperboloidal compactification would remove the quadratic growth of the cost with the evolution time and allow the waveform to be read at future null infinity. Combined with higher-precision arithmetic, it would allow the asymptotic tail regime, including the $t^{-5}$ channel, to be tested directly.
\end{itemize}

The extraction itself does not depend on how the signal was produced. It applies to any uniformly sampled time series that, over some window, is well described by a sum of damped sinusoids plus a slowly varying background, and the diagnostics developed here address questions that arise wherever such fits are performed. The most immediate application is to NR waveforms (see e.g. the recent work \cite{Watarai:2026sqp}). There, the number of QNMs present in the ringdown, the start time from which a QNM description holds, and the significance of overtones and of nonlinear or mode-mixing contributions are actively debated~\cite{Baibhav:2023clw}. Scree plots, energy fractions, the stability of the frequencies under the window start, and the convergence in the number of modes provide reference-free answers to these questions, and the calibration procedure of Sec.~\ref{sec:res_overtone} shows how to assess the error bars of weak components. The phase-space portraits of Sec.~\ref{sec:res_spirals} offer a complementary, model-independent check of whether a single mode dominates the late ringdown. The same tools apply to waveforms from other perturbative or nonlinear evolution codes, e.g., time-domain Teukolsky solvers or evolutions of BHs in theories beyond GR, and more generally to the response of any open system whose late-time signal is governed by damped resonances, such as stellar oscillations or analogue-gravity experiments. For detector data, the deterministic noise term of~\ref{eq:waveformAnsatz} must be replaced by a statistical description of the instrumental noise, so the diagnostics would complement rather than replace the established Bayesian ringdown analyses~\cite{Isi:2019aib,Isi:2021iql}. Even there, they can help to fix the number of modes and the start time before a full parameter estimation.

\section{Acknowledgments}
R.G. thanks Emanuele Berti, Nicholas Loutrel and Nishkal Rao for valuable discussions. 
The authors also thank the Astrophysical Relativity group at ICTS-TIFR, Bengaluru for many fruitful discussions during the initial stages of this project.
A. R. is thankful to BITS Pilani and the Visiting Student position at ICTS-TIFR.
R.G. is supported by the Fulbright-Nehru Postdoctoral Research Fellowship (Award No.3174/FNPDR/2025) from the United States-India Educational Foundation. R.G. is also supported by NSF Grants No.~AST-2606672, No.~PHY-2513337, No.~PHY-090003, and No.~PHY-20043, by the Simons Foundation [MPS-SIP-00001698, E.B.], and by the Simons Foundation International [SFI-MPS-BH-00012593-02]. This project has received funding from the European Union’s Horizon Europe research and innovation programme under the Marie Skłodowska-Curie Staﬀ Exchanges grant agreement No.~101299389 (STRONG). This work was supported in part by a grant of access to OpenAI models through the ChatGPT for Academic Researchers program. 
S. M. is thankful to the Inspire Faculty Grant (DST/INSPIRE/04/2020/001332) from DST, Govt. of India, Prime Minister Early Career Research Grant (ANRF/ECRG/2024/004108/PMS) by ANRF, Govt. of India, and the New Faculty Seed Grant (NFSG/PIL/2023/P3794) provided by BITS Pilani (Pilani), India, for financial support. S.M. is also grateful to the Visiting Associateship Program at IUCAA, Pune, for academic visits where a part of this work was carried out. 
P.K. acknowledges the
support by the Ashok and Gita Vaish Early Career Faculty Fellowship at ICTS.
Part of this work was carried out at the Advanced Research Computing at Hopkins (ARCH) core facility (\url{https://www.arch.jhu.edu/}), which is supported by the NSF Grant No. OAC-1920103.
ChatGPT (OpenAI) was used to improve readability and presentation of the draft, as well as to assist with the literature scan and code checking. 
The authors also acknowledge the $33^{rd}$ meeting of the Indian Association for General Relativity and Gravitation (IAGRG), held at BITS Pilani (Pilani), where this project was initiated, and \textit{The Future of Gravitational-Wave Astronomy 2025} (code: ICTS/FGWA2025/10), organized by the International Centre for Theoretical Sciences (ICTS), where part of this work was carried out.

\onecolumngrid
\appendix
\section{General metric inversion}
\label{app:a}
Under the transformation in \ref{eq:gen_tortoise}, one can straightforwardly compute the ten independent components of the inverse metric $g_*^{\mu \nu}$ as follows:
\begin{equation} \label{eq:trans_met_inv}
    \begin{aligned}
        &g_*^{\ts\ts}=g^{tt}+2F_{t,r}\,g^{tr}+2F_{t,\theta}\,g^{t\theta}+F_{t,r}^2\,g^{rr}+2F_{t,r}F_{t,\theta}\,g^{r\theta}+F_{t,\theta}^2\,g^{\theta\theta},\\
        &g_*^{\ts\rs}=\rs{}_{,r}\big(g^{tr}+F_{t,r}\,g^{rr}+F_{t,\theta}\,g^{r\theta}\big)+\rs{}_{,\theta}\big(g^{t\theta}+F_{t,r}\,g^{r\theta}+F_{t,\theta}\,g^{\theta\theta}\big),\\
        &g_*^{\ts\thetas}=g^{t\theta}+F_{t,r}\,g^{r\theta}+F_{t,\theta}\,g^{\theta\theta},\\
        &g_*^{\ts\phis}=g^{t\phi}+F_{t,r}\,g^{r\phi}+F_{t,\theta}\,g^{\theta\phi}+F_{\phi,r}\big(g^{tr}+F_{t,r}\,g^{rr}+F_{t,\theta}\,g^{r\theta}\big)+F_{\phi,\theta}\big(g^{t\theta}+F_{t,r}\,g^{r\theta}+F_{t,\theta}\,g^{\theta\theta}\big),\\
        &g_*^{\rs\rs}=\rs{}_{,r}^2\,g^{rr}+2\,\rs{}_{,r}\rs{}_{,\theta}\,g^{r\theta}+\rs{}_{,\theta}^2\,g^{\theta\theta},\\
        &g_*^{\rs\thetas}=\rs{}_{,r}\,g^{r\theta}+\rs{}_{,\theta}\,g^{\theta\theta},\\
        &g_*^{\rs\phis}=\rs{}_{,r}\big(g^{r\phi}+F_{\phi,r}\,g^{rr}+F_{\phi,\theta}\,g^{r\theta}\big)+\rs{}_{,\theta}\big(g^{\theta\phi}+F_{\phi,r}\,g^{r\theta}+F_{\phi,\theta}\,g^{\theta\theta}\big),\\
        &g_*^{\thetas\thetas}=g^{\theta\theta},\\
        &g_*^{\thetas\phis}=g^{\theta\phi}+F_{\phi,r}\,g^{r\theta}+F_{\phi,\theta}\,g^{\theta\theta},\\
        &g_*^{\phis\phis}=g^{\phi\phi}+2F_{\phi,r}\,g^{r\phi}+2F_{\phi,\theta}\,g^{\theta\phi}+F_{\phi,r}^2\,g^{rr}+2F_{\phi,r}F_{\phi,\theta}\,g^{r\theta}+F_{\phi,\theta}^2\,g^{\theta\theta}.
    \end{aligned}
\end{equation}
Here, partial derivatives are denoted by a comma, i.e., $X_{,y} \equiv \partial_y X$ for any $\{X,y\}$. We also have the transformed metric determinant as
\begin{equation} \label{trans_met_det}
    \det g^*_{\mu\nu}=\frac{\det g_{\mu\nu}}{(\rs{}_{,r})^2},\qquad \sqrt{-g_*}=\frac{\sqrt{-g}}{|\rs{}_{,r}|}.
\end{equation}
Hence, the transformation is invertible only if $\rs{}_{,r}\neq0$ in the domain of interest. Geometrically, this condition ensures that on each line of fixed $\thetas=\theta$, the map $r \to \rs(r, \theta)$ is one-to-one in $r$.

\section{Estimate of the initial pulse width}
\label{app:b}
In this appendix, we motivate the choice $\sigma\simeq1/\sqrt{V_{\max}}$ of the initial pulse width in \ref{eq:initial_data} and derive the estimate
\begin{equation} \label{eq:Vmax_app}
    V_{\max} \approx \max_r\, \ell(\ell+1)\, C_5(r,\pi/2), \qquad C_5 = \frac{\gs^{\thetas\thetas}}{-\gs^{\ts\ts}}.
\end{equation}
The estimate only sets the frequency content of the initial data. The extracted QNM frequencies do not depend on $\sigma$; only the mode amplitudes, and the size of the prompt response relative to the ringdown, do.

\emph{(a) Why the pulse width should match the QNM frequency.}~A Gaussian of width $\sigma$ in $\rs$ has a wavenumber spectrum $\propto e^{-k^2\sigma^2/2}$. In the nearly flat region where the pulse starts, this corresponds to frequencies $|\omega|\simeq|k|\lesssim1/\sigma$. Components with $\omega\gg \Re(\omega_0)$, where $\omega_0$ is the fundamental QNM frequency, pass over the potential barrier with little scattering and feed the prompt response. Components with $\omega\ll\Re(\omega_0)$ are mostly reflected before reaching it. The ringdown is therefore excited most efficiently, relative to the rest of the signal, for $\sigma\sim1/\Re(\omega_0)$. Since $\omega_0$ is not known in advance, we need an a priori estimate.

\emph{(b) Spherically symmetric backgrounds.}~Consider $ds^2=-f(r)\,dt^2+f(r)^{-1}dr^2+r^2d\Omega^2$, with $\rs{}_{,r}=1/f$ and $F_t=F_\phi=0$. From Appendix~\ref{app:a} and \ref{eq:b_def}, $-\gs^{\ts\ts}=1/f$, $\gs^{\rs\rs}=1/f$, $\gs^{\thetas\thetas}=1/r^2$, $\gs^{\phis\phis}=1/(r^2\sin^2\theta)$, and $\sqrt{-\gs}=f\,r^2\sin\theta$. The nonzero coefficients of \ref{tab:evol} are then
\begin{equation}
\begin{aligned}
    &C_4=1,\qquad C_2=\frac{2f}{r},\qquad C_5=\frac{f}{r^2},\\
    &C_3=\frac{f}{r^2}\cot\theta,\qquad C_1=-\frac{f}{r^2}\frac{m^2}{\sin^2\theta},
\end{aligned}
\end{equation}
and \ref{eq:sch_eval} reads
\begin{equation}
    \partial_{\ts}^2\Phi_m = \partial_{\rs}^2\Phi_m + \frac{2f}{r}\,\partial_{\rs}\Phi_m + C_5\left[\partial_\theta^2+\cot\theta\,\partial_\theta-\frac{m^2}{\sin^2\theta}\right]\Phi_m .
\end{equation}
The bracket is the angular Laplacian, so for $\Phi_m=\Phi(\ts,\rs)\,Y_{\ell m}(\theta)$ the angular terms reduce exactly to $-\ell(\ell+1)\,C_5\,\Phi$. Writing $\Phi=\psi/r$ removes the first-derivative term and gives the familiar wave equation
\begin{equation} \label{eq:RW_app}
    \partial_{\ts}^2\psi-\partial_{\rs}^2\psi+V(r)\,\psi=0,\qquad
    V=\ell(\ell+1)\,C_5+\frac{f\,f_{,r}}{r}=f\left[\frac{\ell(\ell+1)}{r^2}+\frac{f_{,r}}{r}\right].
\end{equation}
For Schwarzschild, $f \to f_S=1-2M/r$, this is the familiar potential $V \to V_S=f_S[\ell(\ell+1)/r^2+2M/r^3]$. The centrifugal part $\ell(\ell+1)C_5$ is $\mathcal{O}(\ell^2)$, while the remainder $f f_{,r}/r$ is $\mathcal{O}(\ell^0)$ and is dropped in \ref{eq:Vmax_app}.

\emph{(c) Relation to the QNM frequency.}~For a single-peaked barrier, the WKB approximation~\cite{Schutz:1985km} gives
\begin{equation}
    \omega_n^2 \simeq V_{\max} - I\left(n+\tfrac12\right)\sqrt{-2\,\partial_{\rs}^2V\big|_{\max}},
\end{equation}
so that $\Re(\omega_0)\simeq\sqrt{V_{\max}}$ to leading order in $\ell$. Combined with (a), this motivates $\sigma\simeq1/\sqrt{V_{\max}}$.

\emph{(d) General stationary, axisymmetric backgrounds.}~Without separability, there is no radial potential. The same estimate nevertheless follows from the geometric-optics (eikonal) limit of \ref{eq:KG_m}. For a locally plane-wave solution $\Phi_m\propto\exp[I(k_{\rs}\rs+k_{\thetas}\thetas-\omega\ts)]$ with $\omega$, $k_{\rs}$, $k_{\thetas}$, and $m$ all of order $\ell\gg1$, the leading terms of \ref{eq:KG_m} are those quadratic in these quantities. They give the dispersion relation $\gs^{\mu\nu}k_\mu k_\nu=0$, with $k_\mu=(-\omega,k_{\rs},k_{\thetas},m)$. A wave of frequency $\omega$ is reflected where its radial wavenumber vanishes, $k_{\rs}=0$, so the barrier is the curve $\omega^2(r)$ at $k_{\rs}=0$, and its top sets $\Re\,\omega_0$. We now evaluate it under three approximations:
\begin{itemize}
\item[(i)] we neglect the frame-dragging terms $\propto m\,\gs^{\ts\phis}$ and the cross terms $\gs^{\ts\thetas}$, which shift the frequencies of co- and counter-rotating modes by $\mathcal{O}(m\Omega)$ in opposite directions;
\item[(ii)] we replace the angular wavenumber by its WKB value for the initial profile. For $Y_{\ell m}$, $k_\theta^2\simeq(\ell+\tfrac12)^2-(m^2-\tfrac14)/\sin^2\theta$, which is largest on the equator, where $k_\theta^2\simeq\ell(\ell+1)$ for $m=0$;
\item[(iii)] we evaluate on the equator, where the barrier is highest.
\end{itemize}
The dispersion relation then reduces to $\omega^2\simeq\ell(\ell+1)\,\gs^{\thetas\thetas}/(-\gs^{\ts\ts})=\ell(\ell+1)\,C_5$, whose maximum over $r$ is \ref{eq:Vmax_app}. For spherically symmetric metrics this agrees with the exact centrifugal term of \ref{eq:RW_app}. In general, it uses the same coefficient $C_5$ that multiplies $\partial_\theta^2\Phi_m$ in the evolution equation.

\emph{(e) Accuracy.}~For Kerr in the coordinates of \ref{eq:kerr_tortoise}, $C_5(r,\pi/2)=\Delta/[(r^2+a^2)^2-a^2\Delta]$. For $\ell=2$, \ref{eq:Vmax_app} gives $\sqrt{V_{\max}}=0.4714$, $0.4851$, and $0.5068$ for $a/M=0$, $0.6$, and $0.9$, compared with $M\,\Re(\omega_0)=0.4836$, $0.4959$, and $0.5148$ for $m=0$. These agree to within $3\%$. For $m=\pm2$, the neglected frame-dragging terms split the frequencies to $0.6174$ and $0.4131$ ($a=0.6M$), and to $0.7816$ and $0.3878$ ($a=0.9M$). For the purpose of setting $\sigma$, this level of accuracy is sufficient: the resulting width $\sigma=1/\sqrt{V_{\max}}$ ($\approx2.1M$ for Schwarzschild, $\ell=2$) lies within a factor of order unity of the optimum, and the extracted frequencies are independent of it.

\section{Details of the matrix-pencil method}
\label{app:c}
This appendix collects the derivations behind Sec.~\ref{sec:extraction_details}. We use the notation of \ref{eq:waveformAnsatz}--\ref{eq:omega_from_z}.

\emph{(a) Vandermonde factorization and rank.}~With $\epsilon_n=0$, $(\mathbf{H}_0)_{ij}=s_{i+j}=\sum_k A_k z_k^{\,i} z_k^{\,j}$, which is the $(i,j)$ element of $\mathbf{Z}_L\mathbf{A}\mathbf{Z}_R^T$. Likewise, $(\mathbf{H}_1)_{ij}=\sum_k A_k z_k^{\,i}\,z_k\,z_k^{\,j}$, which gives \ref{eq:vandermonde_fact}. A Vandermonde matrix with $P$ distinct nodes $z_k$ and at least $P$ rows has full column rank, because its leading $P\times P$ block has determinant $\prod_{j<k}(z_k-z_j)\neq0$. If moreover $A_k\neq0$ for all $k$, then
\begin{equation}
    {\rm rank}\,\mathbf{H}_0=P,\qquad {\rm range}\,\mathbf{H}_0={\rm range}\,\mathbf{Z}_L,\qquad {\rm range}\,\mathbf{H}_0^\dagger={\rm range}\,\bar{\mathbf{Z}}_R .
\end{equation}
Equivalently, $s_n$ satisfies the linear recurrence $\sum_{q=0}^{P}c_q\,s_{n+q}=0$, where $c_q$ are the coefficients of the polynomial $\prod_k(x-z_k)=\sum_qc_qx^q$. This is the statement that each column of $\mathbf{H}_0$ beyond the $P$-th is a fixed combination of the preceding $P$.

\emph{(b) Reduction of the pencil.}~Write the rank-$P$ SVD as $\mathbf{H}_0=\mathbf{U}_P\mathbf{\Sigma}_P\mathbf{V}_P^\dagger$. Since $\mathbf{V}_P$ and $\bar{\mathbf{Z}}_R$ span the same $P$-dimensional space, there is an invertible $P\times P$ matrix $\mathbf{C}$ with $\mathbf{Z}_R^T=\mathbf{C}\,\mathbf{V}_P^\dagger$. Then $\mathbf{H}_0=\mathbf{Z}_L\mathbf{A}\mathbf{C}\mathbf{V}_P^\dagger$, and comparing with the SVD gives
\begin{equation}
    \mathbf{Z}_L\,\mathbf{A}\,\mathbf{C}=\mathbf{U}_P\,\mathbf{\Sigma}_P .
\end{equation}
Using $\mathbf{V}_P^\dagger\mathbf{V}_P=\bf{1}$,
\begin{equation}
    \mathbf{H}_1\mathbf{V}_P=\mathbf{Z}_L\mathbf{A}\mathbf{\Lambda}\mathbf{C}
    =\big(\mathbf{Z}_L\mathbf{A}\mathbf{C}\big)\,\mathbf{C}^{-1}\mathbf{\Lambda}\mathbf{C}
    =\mathbf{U}_P\mathbf{\Sigma}_P\,\mathbf{C}^{-1}\mathbf{\Lambda}\mathbf{C},
\end{equation}
and therefore, with $\mathbf{U}_P^\dagger\mathbf{U}_P=\bf{1}$,
\begin{equation}
    \hat{\mathbf{Z}}=\mathbf{\Sigma}_P^{-1}\mathbf{U}_P^\dagger\mathbf{H}_1\mathbf{V}_P=\mathbf{C}^{-1}\mathbf{\Lambda}\,\mathbf{C}.
\end{equation}
The matrix $\hat{\mathbf{Z}}$ is similar to $\mathbf{\Lambda}$, so its eigenvalues are exactly the $z_k$, which is \ref{eq:reduced_pencil}. The construction never requires the amplitudes; it uses only the dominant subspaces of $\mathbf{H}_0$, which is what makes it robust.

\emph{(c) Noise, the singular-value floor, and accuracy.}~Write $\mathbf{H}_0=\mathbf{H}_0^{\rm (s)}+\mathbf{E}$, where $\mathbf{H}_0^{\rm (s)}$ is the exact rank-$P$ signal matrix and $\mathbf{E}$ is the Hankel matrix built from $\epsilon_n$. Weyl's inequality bounds the change of every singular value, $|\varsigma_j(\mathbf{H}_0)-\varsigma_j(\mathbf{H}_0^{\rm (s)})|\leq\|\mathbf{E}\|_2$. Hence:
\begin{itemize}
\item the singular values with $j>P$, which vanish for the pure signal, are at most of order $\|\mathbf{E}\|_2$. This is the noise floor of the scree plot;
\item a component whose singular value lies below $\|\mathbf{E}\|_2$ cannot be distinguished from noise. Such modes are not recoverable at the given resolution, whatever $P$ is chosen;
\item to first order, the error of the extracted $z_k$ scales as $\|\mathbf{E}\|_2/\varsigma_P$, up to a condition factor of the eigenvalue problem. Weak components, such as overtones, are therefore determined less accurately than the fundamental mode. Raising $P$ beyond the number of resolvable components adds eigenvalues that track the noise but leaves the resolved ones essentially unchanged. This is the basis of the convergence criterion in $P$.
\end{itemize}
The truncated SVD $\mathbf{U}_P\mathbf{\Sigma}_P\mathbf{V}_P^\dagger$ is the rank-$P$ matrix closest to $\mathbf{H}_0$ in both the spectral and the Frobenius norm (Eckart-Young theorem~\cite{eckart1936}), which is why the pencil is restricted to this subspace.

\emph{(d) Choice of the sampling interval and of the matrix shape.}~Two considerations fix $\Delta \ts$:
\begin{itemize}
\item \emph{Aliasing.} The map $\omega\mapsto z=e^{-I\omega\Delta \ts}$ is one-to-one only for $|\Re(\omega)|\Delta \ts<\pi$. Faster oscillations alias onto slower ones, and the principal branch of the logarithm in \ref{eq:omega_from_z} returns the wrong $\Re(\omega)$.
\item \emph{Separation of the nodes.} For a fixed window length $T_w=(N-1)\Delta \ts$, two modes are separated in the $z$-plane by $|z_j-z_k|\simeq|\omega_j-\omega_k|\,\Delta \ts$ when $\Delta \ts$ is small. Oversampling crowds all nodes near $z=1$ and makes the Vandermonde matrices nearly singular, which amplifies noise. It also enlarges $\mathbf{H}_0$ without adding information.
\end{itemize}

\emph{(e) Energy of a damped mode.}~For $\Phi_k(t)=A_ke^{-I\omega_k t_*}$ with $\omega_k=\Re(\omega_k)+I\,\Im(\omega_k)$ and $\Im(\omega_k)<0$, $|\partial_{\ts}\Phi_k|^2=|A_k|^2|\omega_k|^2e^{2\Im(\omega_k) \ts}$. Integrating over $[0,T_w]$ gives \ref{eq:energy}. For $|\Im(\omega_k)|T_w\gg1$ the result tends to the total radiated energy $|A_k|^2|\omega_k|^2/(2|\Im(\omega_k)|)$. For $|\Im(\omega_k)|\to0$ it tends to $|A_k|^2|\omega_k|^2T_w$ and remains finite.

\section{Eikonal (light-ring) estimate}
\label{app:d}
In this appendix we describe the eikonal estimate of the QNM frequencies used for comparison in \ref{fig:schwquad} and \ref{fig:kerrquad}, and the light-ring analysis quoted in Sec.~\ref{sec:res_qmetric}. In the eikonal limit $\ell\gg1$, the QNMs of a stationary BH are associated with the unstable circular null geodesics (light rings): the real part of the frequency is set by the orbital frequency of the ring, and the imaginary part by the instability (Lyapunov) exponent of nearby orbits~\cite{Schutz:1985km,Cardoso:2008bp}. Unlike the QNMs themselves, these quantities require only the geodesics of the background, so they are available for any metric, separable or not.

\emph{(a) Equatorial circular null orbits.} We consider metrics of the form \ref{eq:metric} that are circular and reflection symmetric about the equator, as both quadrupolar metrics are. Then $\partial_\theta g_{\mu\nu}=0$ at $\theta=\pi/2$, and the equatorial plane is totally geodesic. For an equatorial null geodesic, the conserved energy and angular momentum are
\begin{equation}
    E=-\big(g_{tt}\,\dot t+g_{t\phi}\,\dot\phi\big),\qquad L=g_{t\phi}\,\dot t+g_{\phi\phi}\,\dot\phi,
\end{equation}
where a dot denotes the derivative with respect to an affine parameter. With the impact parameter $b\equiv L/E$, we set $E=1$ and write $\mathcal{D}\equiv g_{t\phi}^2-g_{tt}g_{\phi\phi}>0$. The null condition then gives
\begin{equation} \label{eq:geod_radial}
\begin{aligned}
    &\dot t=\frac{g_{\phi\phi}+b\,g_{t\phi}}{\mathcal{D}},\qquad \dot\phi=-\frac{g_{t\phi}+b\,g_{tt}}{\mathcal{D}},\\
    &g_{rr}\,\dot r^2=\mathcal{R}(r)\equiv\frac{g_{\phi\phi}+2b\,g_{t\phi}+b^2g_{tt}}{\mathcal{D}},
\end{aligned}
\end{equation}
with all metric components evaluated at $\theta=\pi/2$. A circular orbit requires $\mathcal{R}=\mathcal{R}'=0$.

An equivalent condition is more convenient numerically. On a circular null orbit, the angular velocity $\mathcal {W}\equiv\dot{\phi}/\dot{t}$ satisfies the null condition
\begin{equation} \label{eq:W_null}
    g_{tt}+2g_{t\phi}\mathcal {W}+g_{\phi\phi}\mathcal {W}^2=0
    \quad\Longrightarrow\quad
    \mathcal {W}_\pm(r)=\frac{-g_{t\phi}\pm\sqrt{\mathcal{D}}}{g_{\phi\phi}},
\end{equation}
where $\mathcal {W}_+$ ($\mathcal {W}_-$) corresponds to prograde (retrograde) motion. The geodesic (force-balance) condition is $\partial_rg_{tt}+2\mathcal {W}\partial_rg_{t\phi}+\mathcal {W}^2\partial_rg_{\phi\phi}=0$. Differentiating \ref{eq:W_null} with respect to $r$ gives
\begin{equation}
    \big(\partial_rg_{tt}+2\mathcal {W}\partial_rg_{t\phi}+\mathcal {W}^2\partial_rg_{\phi\phi}\big)+2\big(g_{t\phi}+\mathcal {W}g_{\phi\phi}\big)\,\mathcal {W}'=0 .
\end{equation}
Since $g_{t\phi}+\mathcal {W}_\pm g_{\phi\phi}=\pm\sqrt{\mathcal{D}}\neq0$ outside the horizon, the force-balance condition is equivalent to
\begin{equation} \label{eq:LR_condition}
    \mathcal {W}_\pm'(r_{\rm LR})=0 .
\end{equation}
Light rings are therefore the extrema of $\mathcal {W}_\pm(r)$, and their orbital frequency is $\Omega_{\rm LR}=\mathcal {W}_\pm(r_{\rm LR})=1/b$. A maximum of $|\mathcal {W}_\pm|$ is an unstable ring and a minimum a stable one.

\emph{(b) Lyapunov exponent.} A null orbit displaced slightly from an unstable ring diverges from it exponentially in coordinate time, $\delta r\propto e^{\lambda t}$, with~\cite{Cardoso:2008bp}
\begin{equation} \label{eq:lyapunov}
    \lambda=\sqrt{\frac{\mathcal{R}''(r_{\rm LR})}{2\,g_{rr}\,\dot t^{\,2}}}\,\Bigg|_{r=r_{\rm LR},\;b=1/\Omega_{\rm LR}},
\end{equation}
which follows from linearizing \ref{eq:geod_radial} about the ring and converting the affine parameter to $t$.

\emph{(c) Eikonal QNM frequencies.} The eikonal correspondence then gives
\begin{equation} \label{eq:eikonal_qnm}
    \omega_{\ell n}\simeq\ell\,|\Omega_{\rm LR}|-I\left(n+\tfrac12\right)\lambda .
\end{equation}
For equatorial rings, this describes the modes with $|m|=\ell$: the prograde ring corresponds to the co-rotating modes and the retrograde ring to the counter-rotating ones. For Schwarzschild, $r_{\rm LR}=3M$ and $\Omega_{\rm LR}=\lambda=1/(3\sqrt3M)$. \ref{eq:eikonal_qnm} then gives $M\omega\simeq0.385-0.0962\,I$ for $\ell=2$, compared with the exact $0.4836-0.0968\,I$. For Kerr with $a=0.9M$, the prograde ring at $r_{\rm LR}=1.558M$ gives $M\omega\simeq0.703-0.0680\,I$ for $\ell=m=2$, compared with $0.7816-0.0693\,I$. The damping rate is reproduced to $1$--$2\%$, while $\Re(\omega)$ is low by $10$--$20\%$, the expected $\mathcal{O}(1/\ell)$ error at $\ell=2$. Replacing $\ell$ by $\ell+1/2$ would reduce this error for Schwarzschild.

\emph{(d) Use in this work.} We use \ref{eq:eikonal_qnm} only through the relative shifts \ref{eq:rel_shift}, each normalized to its own value at $\ep=0$:
\begin{equation}
    \Delta_{\rm R}^{\rm eik}=\frac{\Omega_{\rm LR}(\ep)}{\Omega_{\rm LR}(0)}-1,\qquad
    \Delta_{\rm I}^{\rm eik}=\frac{\lambda(\ep)}{\lambda(0)}-1 .
\end{equation}
These do not depend on $\ell$ or $n$, so the ambiguity between $\ell$ and $\ell+1/2$, and the $\mathcal{O}(1/\ell)$ offset in (c), drop out. $\Delta_{\rm R}^{\rm eik}$ measures how the deformation changes the orbital frequency of the light ring, and $\Delta_{\rm I}^{\rm eik}$ how it changes the instability of nearby orbits. Since the equatorial ring is used, the comparison is meaningful for $\ell=|m|=2$, as in \ref{fig:schwquad} and \ref{fig:kerrquad}. For $m=0$, the relevant orbits are not equatorial, and we do not show an eikonal estimate.

For the Schwarzschild-quadrupole metric, the ring moves inwards for $\ep<0$ and outwards for $\ep>0$: $r_{\rm LR}=2.85M$ and $3.53M$ for $\ep=-20$ and $+20$. Correspondingly, $\Delta_{\rm R}^{\rm eik}=+30\%$ and $-21\%$, and $\Delta_{\rm I}^{\rm eik}=+73\%$ and $-35\%$. The full $\ell=m=2$ results are $\Delta_{\rm R}=+11\%$, $-14\%$ and $\Delta_{\rm I}=+16\%$, $-32\%$ (\ref{tab:schwquad}). The eikonal estimate thus captures the direction of the shifts, but at $\ell=2$ it is not quantitatively reliable, especially for $\ep<0$. This is not surprising: the correspondence holds only at leading order in $1/\ell$~\cite{Cardoso:2008bp}, and it can fail when the deformation varies on scales comparable to the wavelength~\cite{Konoplya:2017wot}.

\section{Phase-space spirals: derivation}
\label{app:e}
In this appendix we derive \ref{eq:spiral_qnm} and \ref{eq:spiral_tail}, together with the centres and extents of the resulting ellipses, for the two-component signal \ref{eq:qnm_tail},
\begin{equation}
    h=q+p,\qquad q=A_q\,e^{-I\omega t},\qquad p=A_p\,t^{-k},\qquad \omega=\Omega-I\gamma,
\end{equation}
with $\Omega,\gamma>0$. The two components satisfy
\begin{equation}\label{eq:app_qp_dot}
    \frac{\dot q}{q}=-I\omega=-I\Omega-\gamma,\qquad \frac{\dot p}{p}=-\frac{k}{t},
\end{equation}
and their amplitude ratio $z=|q|/|p|$ obeys $\dd\ln(1/z)/\dd t=\gamma-k/t\equiv\Lambda$.

\emph{(i)Phase derivatives.}
With $h=|h|\,e^{-I\varphi}$, we have $\ln h=\ln|h|-I\varphi$, and hence
\begin{equation}\label{eq:app_phidot}
    \dot\varphi=-\Im\!\left(\frac{\dot h}{h}\right),\qquad
    \ddot\varphi=-\Im\,\frac{\dd}{\dd t}\!\left(\frac{\dot h}{h}\right)=-\Im\!\left(\frac{\ddot h}{h}-\frac{\dot h^2}{h^2}\right),
\end{equation}
which is \ref{eq:phase_derivs}. In particular, $\ddot\varphi$ is exactly the time derivative of $\dot\varphi$, so it may be obtained by differentiating any expression for $\dot\varphi$.

\emph{(ii) QNM-dominated regime ($z\gg1$).}
We factor out the dominant component, $h=q\,(1+\varepsilon)$, with
\begin{equation}\label{eq:app_eps}
    \varepsilon\equiv\frac{p}{q}=\frac{A_p}{A_q}\,t^{-k}e^{I\omega t}
    =\frac{|A_p|}{|A_q|}\,t^{-k}e^{\gamma t}\,e^{I\Theta}=\frac{e^{I\Theta}}{z},\qquad
    \Theta\equiv\Omega t+\arg\frac{A_p}{A_q},
\end{equation}
where we used $e^{I\omega t}=e^{\gamma t}e^{I\Omega t}$. From \ref{eq:app_qp_dot},
\begin{equation}\label{eq:app_epsdot}
    \frac{\dot\varepsilon}{\varepsilon}=\frac{\dot p}{p}-\frac{\dot q}{q}=\gamma-\frac{k}{t}+I\Omega=\Lambda+I\Omega,
\end{equation}
so that $\dot\Theta=\Omega$ and $\dd z^{-1}/\dd t=\Lambda z^{-1}$. Since the logarithmic derivative of a product is the sum of the logarithmic derivatives,
\begin{equation}\label{eq:app_logderiv}
    \frac{\dot h}{h}=\frac{\dot q}{q}+\frac{\dot\varepsilon}{1+\varepsilon}
    =-I\omega+(\Lambda+I\Omega)\,\frac{\varepsilon}{1+\varepsilon}.
\end{equation}
This expression is exact. We now expand in $|\varepsilon|=1/z\ll1$: $\varepsilon/(1+\varepsilon)=\varepsilon+\mathcal O(z^{-2})$. With $\varepsilon=z^{-1}(\cos\Theta+I\sin\Theta)$,
\begin{equation}
    \Im\big[(\Lambda+I\Omega)\,\varepsilon\big]=\frac{\Omega\cos\Theta+\Lambda\sin\Theta}{z},
\end{equation}
and \ref{eq:app_phidot} gives, with $\Im(-I\omega)=-\Omega$,
\begin{equation}\label{eq:app_X}
    X\equiv\dot\varphi-\Omega=-\frac{\Omega\cos\Theta+\Lambda\sin\Theta}{z}+\mathcal O(z^{-2}).
\end{equation}
We differentiate \ref{eq:app_X} in time, using $\dot\Theta=\Omega$ and $\dd z^{-1}/\dd t=\Lambda z^{-1}$. We neglect $\dot\Lambda=k/t^2$, which is small compared with $\Omega^2$ for the times of interest (e.g., $k/(\Omega t)^2\sim10^{-4}$ at $t=250M$). This gives
\begin{align}
    \ddot\varphi=-\Lambda\,\frac{\Omega\cos\Theta+\Lambda\sin\Theta}{z}-\frac{-\Omega^2\sin\Theta+\Lambda\Omega\cos\Theta}{z}\nonumber=\Lambda X+\Omega\,\frac{\Omega\sin\Theta-\Lambda\cos\Theta}{z}+\mathcal O(z^{-2}).\label{eq:app_phiddot}
\end{align}
We therefore define
\begin{equation}\label{eq:app_Y}
    Y\equiv\frac{\ddot\varphi-\Lambda X}{\Omega}=\frac{\Omega\sin\Theta-\Lambda\cos\Theta}{z}+\mathcal O(z^{-2}).
\end{equation}
Squaring \ref{eq:app_X} and \ref{eq:app_Y} and adding them, the cross terms $\pm2\Omega\Lambda\sin\Theta\cos\Theta$ cancel:
\begin{equation}
    X^2+Y^2=\frac{(\Omega\cos\Theta+\Lambda\sin\Theta)^2+(\Omega\sin\Theta-\Lambda\cos\Theta)^2}{z^2}+\mathcal O(z^{-3})
    =\frac{\Omega^2+\Lambda^2}{z^2}+\mathcal O(z^{-3}),
\end{equation}
where the remainder is $2X\cdot\mathcal O(z^{-2})=\mathcal O(z^{-3})$. Returning to $\dot\varphi$ and $\ddot\varphi$, this is \ref{eq:spiral_qnm}.

\emph{(iii) Tail-dominated regime ($z\ll1$).}
We now factor out the tail, $h=p\,(1+\eta)$, with
\begin{equation}
    \eta\equiv\frac{q}{p}=\frac1\varepsilon=z\,e^{-I\Theta},\qquad
    \frac{\dot\eta}{\eta}=-(\Lambda+I\Omega),\qquad \dot z=-\Lambda z.
\end{equation}
As before,
\begin{equation}\label{eq:app_logderiv_tail}
    \frac{\dot h}{h}=\frac{\dot p}{p}+\frac{\dot\eta}{1+\eta}=-\frac{k}{t}-(\Lambda+I\Omega)\,\frac{\eta}{1+\eta},
\end{equation}
exactly. The first term is real, which reflects the constant phase of the tail. To first order in $z$, with $\eta=z(\cos\Theta-I\sin\Theta)$,
\begin{equation}\label{eq:app_Xt}
    \dot\varphi=\Im\big[(\Lambda+I\Omega)\,\eta\big]+\mathcal O(z^2)=z\,(\Omega\cos\Theta-\Lambda\sin\Theta)+\mathcal O(z^2).
\end{equation}
Differentiating, again with $\dot\Theta=\Omega$ and neglecting $\dot\Lambda$, gives
\begin{equation}\label{eq:app_phiddot_t}
    \ddot\varphi=-\Lambda\dot\varphi-\Omega z\,(\Omega\sin\Theta+\Lambda\cos\Theta)+\mathcal O(z^2),
\end{equation}
so that
\begin{equation}\label{eq:app_Yt}
    \frac{\ddot\varphi+\Lambda\dot\varphi}{\Omega}=-z\,(\Omega\sin\Theta+\Lambda\cos\Theta)+\mathcal O(z^2).
\end{equation}
Squaring and adding \ref{eq:app_Xt} and \ref{eq:app_Yt}, the cross terms again cancel, and we obtain \ref{eq:spiral_tail}:
\begin{equation}
    \dot\varphi^{\,2}+\frac{(\ddot\varphi+\Lambda\dot\varphi)^2}{\Omega^2}=(\Omega^2+\Lambda^2)\,z^2+\mathcal O(z^3).
\end{equation}

\emph{(iv) Centers and extents of the ellipses.}
Consider first the QNM-dominated regime. Written in the physical variables, \ref{eq:spiral_qnm} is a quadratic form in $X=\dot\varphi-\Omega$ and $\ddot\varphi$:
\begin{equation}\label{eq:app_quadform}
    \Big(1+\frac{\Lambda^2}{\Omega^2}\Big)X^2-\frac{2\Lambda}{\Omega^2}\,X\ddot\varphi+\frac{1}{\Omega^2}\,\ddot\varphi^{\,2}=R^2,
    \qquad R\equiv\frac{\sqrt{\Omega^2+\Lambda^2}}{z},
\end{equation}
where $z$ and $\Lambda$ are treated as constant over one period. The coefficients $a=1+\Lambda^2/\Omega^2$, $b=-\Lambda/\Omega^2$, and $c=1/\Omega^2$ satisfy $ac-b^2=1/\Omega^2>0$, so \ref{eq:app_quadform} describes an ellipse.

\emph{Centre.} \ref{eq:app_quadform} contains no linear terms, so it is invariant under $(X,\ddot\varphi)\to(-X,-\ddot\varphi)$. The ellipse is therefore centred at $X=0$, $\ddot\varphi=0$, i.e., at $(\dot\varphi,\ddot\varphi)=(\Omega,0)$. This is the point of the QNM alone, whose frequency is constant, so $\ddot\varphi=0$.

\emph{Extents.} For an ellipse $ax^2+2bxy+cy^2=R^2$ centred at the origin, the largest values of $|x|$ and $|y|$ on the curve are $R\sqrt{c/(ac-b^2)}$ and $R\sqrt{a/(ac-b^2)}$. These follow from requiring the tangent to be vertical (or horizontal). For \ref{eq:app_quadform} this gives
\begin{equation}\label{eq:app_extent_qnm}
    |\dot\varphi-\Omega|_{\max}=R=\frac{\sqrt{\Omega^2+\Lambda^2}}{z},\qquad
    |\ddot\varphi|_{\max}=R\sqrt{\Omega^2+\Lambda^2}=\frac{\Omega^2+\Lambda^2}{z}.
\end{equation}
The same results follow directly from the parametric form. \ref{eq:app_X} can be written as $X=-R\cos(\Theta-\delta)$ with $\tan\delta=\Lambda/\Omega$, so $|X|_{\max}=R$. Combining \ref{eq:app_X} and \ref{eq:app_Y},
\begin{equation}
    \ddot\varphi=\Omega Y+\Lambda X=\frac{(\Omega^2-\Lambda^2)\sin\Theta-2\Omega\Lambda\cos\Theta}{z},
\end{equation}
whose amplitude is $z^{-1}\sqrt{(\Omega^2-\Lambda^2)^2+4\Omega^2\Lambda^2}=(\Omega^2+\Lambda^2)/z$. The ratio of the two extents is $\sqrt{\Omega^2+\Lambda^2}$, since $\ddot\varphi$ is the time derivative of an oscillation of frequency $\Omega$ whose amplitude changes at the rate $\Lambda$. For $\Lambda\ll\Omega$, the extents reduce to $\Omega/z$ and $\Omega^2/z$. Since $1/z$ grows as $\exp\!\int\Lambda\,\dd t$, consecutive loops are larger by a factor $\simeq e^{2\pi\Lambda/\Omega}$ per period. This is $\sim2$ for the cases studied here ($\Lambda\simeq0.07/M$, $\Omega\simeq0.5$--$0.6/M$).

\emph{Tail-dominated regime.} \ref{eq:spiral_tail} has the same structure with $X\to\dot\varphi$, $\Lambda\to-\Lambda$, and $z^{-1}\to z$:
\begin{equation}
    \Big(1+\frac{\Lambda^2}{\Omega^2}\Big)\dot\varphi^{\,2}+\frac{2\Lambda}{\Omega^2}\,\dot\varphi\ddot\varphi+\frac{1}{\Omega^2}\,\ddot\varphi^{\,2}=R_t^2,
    \qquad R_t\equiv z\sqrt{\Omega^2+\Lambda^2}.
\end{equation}
By the same arguments, it is centred at $(\dot\varphi,\ddot\varphi)=(0,0)$, the point of the tail alone, which has a constant phase. Its extents are
\begin{equation}\label{eq:app_extent_tail}
    |\dot\varphi|_{\max}=z\sqrt{\Omega^2+\Lambda^2},\qquad |\ddot\varphi|_{\max}=z\,(\Omega^2+\Lambda^2),
\end{equation}
as also follows from the amplitudes of \ref{eq:app_Xt} and of $\ddot\varphi=-z\big[(\Omega^2-\Lambda^2)\sin\Theta+2\Omega\Lambda\cos\Theta\big]$, obtained by combining \ref{eq:app_Xt} and \ref{eq:app_phiddot_t}. Since $z$ decreases as $\exp\!\big(-\!\int\Lambda\,\dd t\big)$, consecutive loops shrink by a factor $\simeq e^{-2\pi\Lambda/\Omega}$ per period.

\emph{(v) Interpretation and validity.}
In both regimes, the pair $(X,Y)$, respectively $(\dot\varphi,(\ddot\varphi+\Lambda\dot\varphi)/\Omega)$, traces a circle once per QNM period as $\Theta$ advances by $2\pi$. The map back to $(\dot\varphi,\ddot\varphi)$ is linear: a stretch by $\Omega$ along $\ddot\varphi$, and a shear proportional to $\Lambda$ that arises from the change of the radius during each revolution. It turns the circle into the tilted ellipse described above. The sign of the $\dot\varphi\ddot\varphi$ term tilts the QNM ellipse towards positive slope ($b<0$) and the tail ellipse towards negative slope; the tilt vanishes for $\Lambda\to0$. Because $\dot\varphi$ and $\ddot\varphi$ have different dimensions, the principal axes and the tilt angle depend on the units, and we quote only the extents along the coordinate axes, which do not. Both curves are traversed clockwise: $\ddot\varphi=\dd\dot\varphi/\dd t$ is positive in the upper half-plane, where $\dot\varphi$ therefore increases.

The derivation assumes $z\gg1$ (respectively $z\ll1$) and $|\dot\Lambda|\ll\Omega^2$. It also assumes that the signal contains no further components, such as overtones or a counter-rotating mode, which would add further terms to $\varepsilon$ and $\eta$. Near $z\simeq1$, the expansion fails and the situation is treated below.

(vi) \emph{The transition region, $z\simeq1$.} The expansions of (ii) and (iii) fail near $z=1$, but the exact \ref{eq:app_logderiv_tail} gives $\dot\varphi$ in closed form. With $\eta=z\,e^{-I\Theta}$,
\begin{equation}
    \frac{\eta}{1+\eta}=\frac{z^2+z\,e^{-I\Theta}}{1+2z\cos\Theta+z^2},
\end{equation}
and hence
\begin{equation}
    \dot\varphi=\frac{\Omega\,z\,(z+\cos\Theta)-\Lambda\,z\sin\Theta}{1+2z\cos\Theta+z^2}.
\label{eq:phidot_exact}
\end{equation}
It reduces to \ref{eq:app_X} for $z\gg1$ and to \ref{eq:app_Xt} for $z\ll1$. The denominator is
$|1+\eta|^2=|h|^2/|p|^2$, which vanishes only for $z=1$ and $\Theta\equiv\pi$, i.e.\
when $h=0$.

\emph{Averaged frequency at fixed $z$.} Averaging \ref{eq:phidot_exact} over one period at fixed $z$, the $\Lambda$ term is odd in $\Theta$ and drops out, and the
Poisson-kernel integral gives
\begin{equation}
    \frac{1}{2\pi}\int_0^{2\pi}\frac{z(z+\cos\Theta)}{1+2z\cos\Theta+z^2}\,\mathrm{d}\Theta
    =\begin{cases}1, & z>1,\\ 0, & z<1.\end{cases}
\end{equation}
At fixed $z$, the averaged frequency is therefore $\Omega$ or $0$: $1+\eta$ encircles the origin once per period if $z>1$ and not at all if $z<1$.

\emph{The transition time.} At the antiphase instants, $\Theta\equiv\pi$, the number $1+\eta=1-z$ is real, with argument $0$ for $z<1$ and $\pi$ for $z>1$. Between two consecutive antiphase instants $t_a$ and $t_a+T$, $T=2\pi/\Omega$, the phase $\varphi=\text{const}-\arg(1+\eta)$ therefore advances by exactly $2\pi$ if $z>1$ at both, by $0$ if $z<1$ at both, and by $\pi$ if $z(t_a)>1>z(t_a+T)$. The averaged frequency used to define $t_{\rm tr}$, $\langle\dot\varphi\rangle(t)=[\varphi(t+T/2)-\varphi(t-T/2)]/T$, is thus exactly $\Omega/2$ at the in-phase instant $\hat{t}$ ($\Theta\equiv0$) midway between the two antiphase instants that bracket $z=1$. For the two-component signal, therefore, $t_{\rm tr}=\hat{t}$. Since $z$ decreases by a factor $e^{\Lambda T}$ per period, $\hat{z}\equiv z(\hat{t})$ lies between $e^{-\Lambda T/2}$ and $e^{\Lambda T/2}$, and
\begin{equation}
    t_{\rm tr}-t_{z=1}=-\frac{\ln \hat{z}}{\Lambda},\qquad |t_{\rm tr}-t_{z=1}|<\frac{T}{2}=\frac{\pi}{\Omega}.
\label{eq:ttr_offset}
\end{equation}
The cycle-averaged criterion thus locates the transition to within half a QNM period. The precise location of $t_{\rm tr}$ within this interval is determined by the relative phase, $\arg(A_p/A_q)$, of the two components, which is not universal.

\emph{The crossing point.} At an in-phase instant, \ref{eq:phidot_exact} gives
$\dot\varphi=\Omega z/(1+z)$. Differentiating, with $\dot\Theta=\Omega$, $\dot z=-\Lambda z$
and $\partial_\Theta\dot\varphi|_{\Theta=0}=-\Lambda z/(1+z)^2$, gives $\ddot\varphi=-2\Lambda\Omega z/(1+z)^2$. At $t_{\rm tr}$ the trajectory is therefore at
\begin{equation}
    \dot\varphi_{\rm tr}=\Omega\,\frac{\hat{z}}{1+\hat{z}},\qquad
    \ddot\varphi_{\rm tr}=-2\Lambda\,\dot\varphi_{\rm tr}\Big(1-\frac{\dot\varphi_{\rm tr}}{\Omega}\Big),
\label{eq:crossing_point}
\end{equation}
on a parabola slightly below the axis, with $1/(1+e^{\Lambda T/2})<\dot\varphi_{\rm tr}/\Omega<e^{\Lambda T/2}/(1+e^{\Lambda T/2})$. For the runs of \ref{fig:spiral_compare}, $2\pi\Lambda/\Omega=0.6$--$0.95$, so the crossing lies between $0.38\,\Re\omega$ and $0.62\,\Re\omega$; the data give $0.44$, $0.49$, $0.58$, and $0.55$. In particular, at $z=1$ \ref{eq:phidot_exact}
reduces to
\begin{equation}
    \dot\varphi\big|_{z=1}=\frac{\Omega}{2}-\frac{\Lambda}{2}\tan\frac{\Theta}{2},
\end{equation}
which passes through $\Omega/2$ only if the two components happen to be in phase at $z=1$. The crossing point, and the shape of the branches through it, therefore vary between signals even for a pure QNM plus tail. They do not indicate further components.

\emph{Excursions and sensitivity.} At the antiphase instant closest to $t_{z=1}$, $|h|=|p|\,|1-z|$ is smallest and $\dot\varphi=\Omega z/(z-1)$ is large: positive and beyond
$\Omega$ for $z>1$, negative for $z<1$. These are the long branches of the portraits; their extent scales as $1/|1-z|$ and differs between runs. If $z$ at that instant is close to unity, a small additional component $\delta h$ with
$|\delta h|\gtrsim|p|\,|1-z|$ can decide whether $h$ encircles the origin in that cycle, and shifts $t_{\rm tr}$ by a full period. This is the case for the two nonseparable
runs of \ref{tab:spirals}, where $z=1.04$ and $1.01$ at the antiphase instant nearest $z=1$.

\twocolumngrid
\bibliography{references}

\end{document}